\documentclass{article} 
\usepackage{iclr2026_conference,times}

\usepackage{amsmath,amsfonts,bm}

\def\eqref#1{equation~\ref{#1}}

\def\1{\bm{1}}

\DeclareMathAlphabet{\mathsfit}{\encodingdefault}{\sfdefault}{m}{sl}
\SetMathAlphabet{\mathsfit}{bold}{\encodingdefault}{\sfdefault}{bx}{n}

\usepackage{hyperref}
\usepackage{url}
\usepackage{graphicx}
\usepackage{booktabs}
\usepackage{amsmath,amssymb}
\usepackage{multirow}
\usepackage{wrapfig}
\usepackage{subcaption}
\usepackage{flafter}
\usepackage{placeins}
\usepackage{xcolor}

\newcommand{\flare}{\textsc{FLaRE}}\newcommand{\ybase}{\ensuremath{\mathbf{y}^{\text{base}}}}
\newcommand{\ymsg}{\ensuremath{\mathbf{y}^{\text{msg}}}}
\newcommand{\rev}[1]{#1}
\makeatletter
\newcommand{\blfootnote}[1]{%
  \begingroup\renewcommand{\thefootnote}{}\renewcommand{\@makefnmark}{}%
  \footnotetext{#1}\endgroup}
\makeatother
\title{Fidelity Where You Look, Realism Everywhere: Attention-Guided Additive Fidelity Allocation for Generative Image Compression}

\author{%
  Jooyoung Lee$^{1*}$,\;
  Yeongwoong Kim$^{2*}$,\;
  Hui Yong Kim$^{2}$,\;
  Seong-Jun Bae$^{1}$,\;
  Jungwon Kang$^{1}$ \\[0.8ex]
  {\normalfont $^{1}$Electronics and Telecommunications Research Institute, Republic of Korea} \\
  {\normalfont $^{2}$Kyung Hee University, Republic of Korea} \\[0.4ex]
  {\normalfont\small $^{1}$\texttt{\{leejy1003, sjbae, jungwon\}@etri.re.kr},\;
   $^{2}$\texttt{\{duddnd7575, hykim.v\}@khu.ac.kr}}
}

\iclrfinalcopy 

\makeatletter
\def\section{\@startsection{section}{1}{\z@}{-1.5ex plus -0.4ex minus -.2ex}%
  {0.4ex plus 0.1ex minus 0.1ex}{\large\sc\raggedright}}
\def\subsection{\@startsection{subsection}{2}{\z@}{-1.3ex plus -0.4ex minus -.2ex}%
  {0.15ex plus .1ex}{\normalsize\sc\raggedright}}
\makeatother

\begin{document}

\maketitle
\lhead{Accepted as a conference paper at ICLR 2027}
\blfootnote{$^{*}$Equal contribution.}

\vspace{-0.5cm}
\begin{abstract}
\vspace{-0.2cm}
Generative image codecs produce realistic reconstructions, but spatially uniform distortion
pricing cannot distinguish a harmless plausible substitution from the loss of source-specific
detail in a face or a word. We introduce \flare{}, a one-step generative codec that adds
fidelity on top of a realism floor according to a continuous spatial fidelity-need field.
\flare{} spatially extends rate--distortion--perception (RDP) optimization and decomposes its
objective into the baseline realism-codec objective and an excess-fidelity allocation problem. A
training-only auxiliary decoder makes a dedicated message latent carry the requested source
evidence without imposing strong local regression on the delivered reconstruction.
Field-conditioned latent gating and scaling control where and how much message rate is spent;
no field is transmitted, and the one-step decoding path does not vary with the field. Because
the floor objective is retained from the realism codec, \flare{} at zero excess remains
competitive with it. Experiments show that \rev{message rate is spatially allocated
where the field points,} grows monotonically with its magnitude, and improves fidelity in the requested region
without harming the background. For perceived quality, we instantiate the field with
off-the-shelf predicted attention, motivated by fixation analysis showing that attention
concentrates on faces, text, and other information-bearing content. In a subjective
quality assessment with $37$ observers, \flare{} improves MOS by $0.29$--$0.57$ over OneDC and
AEIC-ME, and at least $35$ observers rated it higher on average than either competitor. Code and model weights will be released at \url{https://github.com/JooyoungLeeETRI/FLaRE}.
\end{abstract}
\vspace{-0.25cm}

\begin{figure}[t]
  \centering
  \includegraphics[width=0.83\linewidth]{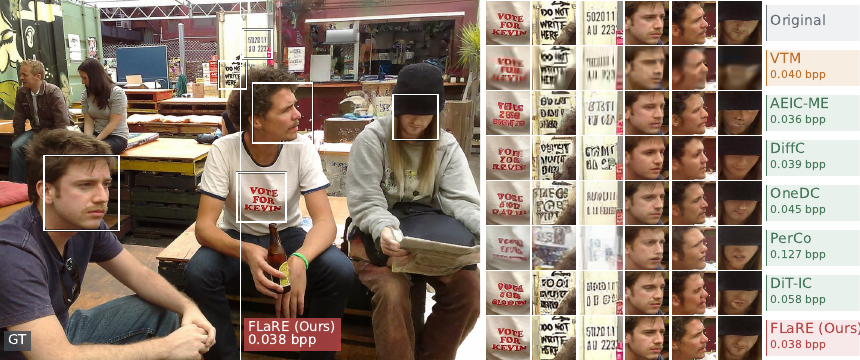}
  \vspace{-0.25cm}
  \caption{\textbf{Qualitative comparison} \rev{against VTM~\citep{bross2021vvc},
  DiffC~\citep{vonderfecht2025diffc}, PerCo (SD)~\citep{careil2024perco} in its public SD-based
  reimplementation, OneDC~\citep{onedc}, DiT-IC~\citep{shi2026ditic} and
  AEIC-ME~\citep{zhang2026aeic}}. \flare{} preserves information-bearing regions such as faces and
  text far better, where the others blur or fabricate them. White boxes mark the displayed crops in
  the left-hand GT/\flare{} split; each row reports bpp.}
  \vspace{-0.5cm}
  \label{fig:teaser}
\end{figure}

\section{Introduction}
\label{sec:intro}

Generative image codecs produce convincing reconstructions at rates where conventional codecs blur
away fine detail~\citep{mentzer2020hific,careil2024perco,onedc,zhang2026aeic}. Their realism,
however, is distributional: a reconstruction can look natural while depicting a different face,
word, or object instance. Such plausible substitutions conceal the loss of source-specific
information and can be more consequential than visibly blurred but faithful detail
(Fig.~\ref{fig:teaser}, \rev{which compares the VVC intra anchor VTM~\citep{bross2021vvc}, the
diffusion codecs DiffC~\citep{theis2022diffc,vonderfecht2025diffc} and
PerCo~\citep{careil2024perco}, and the one-step codecs OneDC~\citep{onedc},
DiT-IC~\citep{shi2026ditic} and AEIC-ME~\citep{zhang2026aeic}}). Realism and source fidelity are therefore complementary obligations.
The standard rate--distortion--perception (RDP)
objective~\citep{blau2018perception,blau2019rethinking} underlying conventional realism codecs
balances source-paired distortion against a distribution-level perception divergence. Because the
perception term provides no source-paired spatial error signal, the distortion term provides the natural basis for spatial fidelity allocation. The RDP objectives, however,
price this distortion uniformly across the image. A single global distortion weight cannot express
that source fidelity has unequal value across the image. It may under-allocate rate where an error changes the readout a viewer takes
from a region, yet over-allocate it where a comparable error causes relatively lower perceived degradation
(Fig.~\ref{fig:rate-allocation-mismatch}). This
motivates a method that allocates fidelity according to spatially varying needs arising
from region-specific content, while maintaining realism across the complete image.

To realize this allocation, we introduce \flare{}
(\emph{\underline{F}idelity where you
\underline{L}ook \underline{a}nd \underline{R}ealism \underline{E}verywhere}), a codec built on a
one-step diffusion prior. 
We extend RDP with a spatially varying fidelity need and decompose the resulting weighted
distortion into a spatially uniform fidelity-need floor and an excess fidelity-need field.
This decomposition provides a clear separation between the conventional realism-codec objective and the additional objective of spatially targeted fidelity, allowing us to 
focus our design on the source-specific information required by the excess field.
Given a source image $\mathbf{x}$ and a continuous-domain excess fidelity-need field
$\breve{\mathfrak{n}}$, \flare{} allocates source-specific information to
the corresponding spatial locations in the encoded latent representation $\mathbf{\hat{y}}$. Specifically, $\breve{\mathfrak{n}}$ controls spatial gating and scaling of
the latent representations, regulating the amount of source-specific information at each location.
We emphasize that \flare{} focuses on \rev{where and how much rate is allocated for source
fidelity};
it does not adaptively modify the one-step generative decoding procedure, introduce separate decoding branches, or transmit an explicit spatial map or mask to the decoder.
Thereby, we can retain the structural simplicity of the underlying codec.
Experiments confirm that \flare{} allocates rate as specified by $\breve{\mathfrak{n}}$ while
preserving a competitive realism floor at zero excess.
Although \flare{} is agnostic to how $\breve{\mathfrak{n}}$ is generated, its perceived-quality
benefit needs a field flagging where lost fidelity most impairs a viewer's readout.

Human attention is a strong candidate for this role: in human-attention data
(MIT1003~\citep{judd2009mit1003}), attended regions are markedly enriched in faces, facial
landmarks, text, and animals relative to randomly sampled regions (Sec.~\ref{sec:field-design}),
which makes attention a practical indicator of fidelity-critical content. We therefore instantiate
$\breve{\mathfrak{n}}$ with maps from the off-the-shelf predictor DeepGaze~\citep{kummerer2025msdb}.
This is one instantiation; better attention or fidelity-need predictors can be substituted without
changing the interface. With it, \flare{} outperforms AEIC-ME~\citep{zhang2026aeic} and
OneDC~\citep{onedc} in a matched-rate
subjective study, raising mean opinion score and winning the large majority of pairwise
preferences. The same interface accepts application-specific fields (Sec.~\ref{sec:field-design}),
e.g.\ a detector marking faces, plates, or logos whose identity must be retained, without
retraining the codec or decoder. Our contributions are:
\vspace{-0.2cm}
\begingroup\color{black}
\begin{itemize}\setlength{\itemsep}{0pt}\setlength{\parsep}{1pt}
  \item a spatial RDP formulation whose weighted distortion splits into a uniform realism floor and
        an excess fidelity-need field, leaving only the excess as a spatial-allocation problem;
  \vspace{-0.05cm}
  \item training-only auxiliary-decoder supervision for that excess, which keeps perceptual quality
        improving with rate as the realism codec does, where direct reconstruction supervision turns that
        trend around;
  \vspace{-0.05cm}
  \item \flare{}, which allocates the excess by field-conditioned latent gating and scaling behind a
        fixed one-step decoding path; a controlled comparison attributes the targeting to the
        channel split and its gate;
  \vspace{-0.05cm}
  \item a matched-rate study in which $37$ observers prefer \flare{} over AEIC-ME and OneDC,
        improving MOS by $0.29$--$0.57$.
\end{itemize}
\endgroup

\section{Related Work}
\label{sec:related}

\textbf{Rate--distortion--perception and generative compression.}
The perception--distortion tradeoff separates distributional plausibility from instance
fidelity~\citep{blau2018perception,blau2019rethinking}. GAN, diffusion, and generative-latent codecs
instantiate this tradeoff to maintain realism at extreme compression
rates~\citep{agustsson2019extreme,mentzer2020hific,theis2022diffc,vonderfecht2025diffc,yang2023cdc,careil2024perco,
onedc,zhang2025stablecodec,zhang2026aeic}. Recent one-step codecs raise this uniform floor further: SODEC~\citep{chen2026sodec} through
fidelity-guided decoding, DiT-IC~\citep{shi2026ditic} through an aligned transformer backbone, and
CADC~\citep{sheng2026cadc} through content-adaptive quantization with an auxiliary decoder that
concentrates information into the channels the diffusion decoder consumes. None of them exposes a spatial
fidelity interface, and CADC's auxiliary decoder is content-driven and retained at inference,
whereas ours supervises a field-gated message group and is discarded after training. Their distortion terms, however, are generally aggregated
uniformly across image locations.

\textbf{Foveated and region-adaptive coding.}
\rev{Foveated, ROI, and learned importance-aware codecs have long allocated rate non-uniformly,
using continuous importance or saliency maps to vary local code length and to weight reconstruction
error~\citep{geisler1998foveated,wang2001foveation,christopoulos2000roi,li2018contentweighted,
prakash2017semantic,patel2021saliency}. Recent learned ROI codecs keep that encoder-side mask and
differ in how the bits follow it: TV-ROI~\citep{kao2023tvroi} makes the mask and a rate parameter
two inputs of a variable-rate transformer, so no mask is transmitted;
C-ROI~\citep{jin2025croi} lets a text prompt define the region and a scalar set the quality
traded between inside and outside; and implicit bit allocation~\citep{hu2025iba} replaces the
hand-set weighting with a soft-mask attention and a foreground--background decoder pair. All three
are trained for squared error.} Within generative compression, selective
schemes mask pixelwise distortion to preserved regions or combine ROI-restricted reconstruction
losses with adversarial or perceptual
training~\citep{agustsson2019extreme,lohdefink2020focussing,ma2021variableroi}. AGDL~\citep{zhang2021agdl}
refines a conventional base layer with a second stream and decoding stage, guided by attention
inferred from the decoded base. \flare{} instead takes the field as input and decodes a single latent in
one pass. These works establish
spatially varying rate and distortion, but do not connect a generic fidelity-need field
within RDP to a dedicated source-message representation.

\rev{\textbf{Spatially varying fidelity and realism.}
Wasserstein distortion~\citep{qiu2023wasserstein} turns this requirement into a measure: a
per-location pooling width interpolates between pixel fidelity and realism, so a single loss can
ask for exact reconstruction in some places and plausible texture elsewhere. It has been used as
the training loss of overfitted codecs that fit a small network to each image and transmit
it~\citep{balle2025goodcheapfast,wu2026re2ic}, which have no shared encoder and operate above our
rate range. We take such a spatially weighted objective as our starting point rather than as a
contribution. What we add is a decomposition of that objective, and of the rate, into a uniform
floor and an excess field, and a mechanism that spends the excess where an untransmitted field
points.}

\textbf{Region-adaptive generative codecs.}
\rev{MRIDC~\citep{xu2025mridc} and \citet{relic2026region} extend region-adaptive generative
compression to the rate--distortion--perception setting.} \rev{MRIDC's} training-free masking module
retains VQ tokens in the ROI and masks non-ROI tokens, which are predicted before iterative diffusion
decoding. \rev{Relic et al.} instead transmit a spatial timestep map and use it for
quantization, entropy coding, and iterative denoising. Their method provides arbitrary-map spatial
control without an RDP formulation. Both methods realize spatial control by changing how the
decoder executes---masked tokens or a transmitted timestep map steer an iterative sampler (MRIDC: 20
steps; Relic et al.: up to 50 steps). \flare{} instead changes what is encoded: the excess
fidelity-need field controls a dedicated, explicitly supervised latent message, and the fixed
one-step decoder is left unchanged (Sec.~\ref{sec:latent-roles}).

\section{Spatial RDP and Floor--Excess Decomposition}
\label{sec:objective}

\begin{figure}[t]
  \centering
  \includegraphics[width=0.75\linewidth]{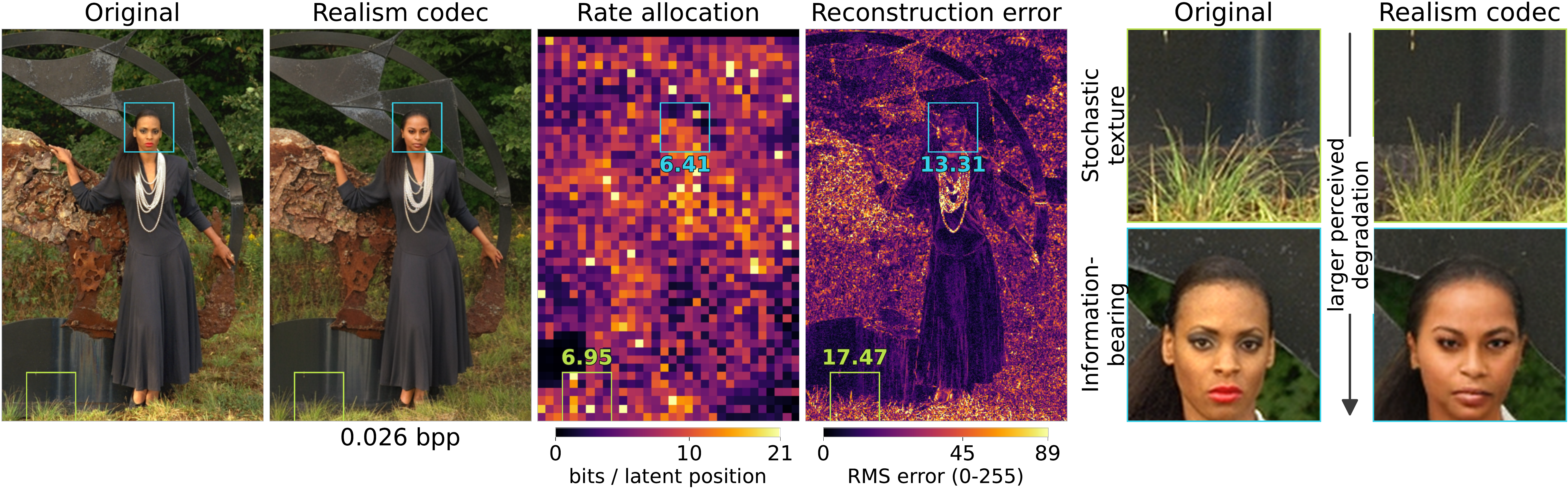}
  \vspace{-0.3cm}
  \caption{\textbf{Similar local rate allocation does not ensure similar perceptual fidelity.}
  A codec spends comparable local rate on a stochastic texture and on an information-bearing
  face, and the texture even incurs \emph{higher} pixel error, yet the face suffers far larger
  perceived degradation---neither rate nor pixel error captures the unequal perceptual
  consequences of local reconstruction errors.}
  \vspace{-0.3cm}
  \label{fig:rate-allocation-mismatch}
\end{figure}

This section extends standard RDP with a spatial fidelity-need field to account for spatially
varying demands on source fidelity, and decomposes the resulting objective into a
fidelity-need-independent floor and an excess fidelity-need field.
This separation retains established realism-codec objectives and training principles for the floor
while isolating the excess-fidelity allocation problem.

Let $\mathbf{x}\sim p_{\mathbf{x}}$ be a source image and $\hat{\mathbf{x}}$ its reconstruction under
a codec with parameters $\theta$. The Lagrangian form of the standard RDP
objective~\citep{blau2018perception,blau2019rethinking} is
\begin{equation}
  \min_{\theta}\;
  \mathbb{E}_{\mathbf{x}}\!\left[
    R+\lambda_{\mathrm{D}}\Delta(\mathbf{x},\hat{\mathbf{x}})
  \right]
  +\lambda_{\mathrm{P}}\rho
    \bigl(p_{\mathbf{x}},p_{\hat{\mathbf{x}}}\bigr),
  \label{eq:standard-rdp}
\end{equation}
where $R=R_{\theta}(\mathbf{x})$ is the expected code length for $\mathbf{x}$,
$\Delta$ is a full-reference distortion, and $\lambda_{\mathrm{D}},\lambda_{\mathrm{P}}\ge0$ set the
rate--distortion--perception operating point. In RDP terminology, \emph{perception} denotes
distributional realism: $\rho$ compares the distributions of source and reconstructed images,
rather than measuring pairwise similarity between $\mathbf{x}$ and $\hat{\mathbf{x}}$. 

\subsection{Spatial Extension of the RDP with a Fidelity-Need Field}
\label{sec:spatial-rdp}

Let $\Omega$ be the continuous image domain. We separate the full-reference distortion into a
non-spatial component and a pointwise-decomposable component:
\begin{equation}
  \Delta(\mathbf{x},\hat{\mathbf{x}})
  =
  \Delta_{\mathrm{G}}(\mathbf{x},\hat{\mathbf{x}})
  +
  \int_{\Omega}\mathfrak{d}(u)\,\mathrm{d}u.
  \label{eq:distortion-decomposition}
\end{equation}
Here $\Delta_{\mathrm{G}}\ge0$ is a paired distortion evaluated globally (or without a canonical
pointwise decomposition) and $\mathfrak{d}(u)\ge0$ a pointwise distortion; both are source-paired
and distinct from the distributional term $\rho$, and either may combine several distortions with
their coefficients absorbed.
We introduce a total \emph{fidelity-need field} $\mathfrak{n}:\Omega\rightarrow\mathbb{R}_{+}$
that weights the pointwise distortion at each location; for brevity we write $\mathfrak{d}(u)$
for $\mathfrak{d}(u,\mathbf{x},\hat{\mathbf{x}})$ and $\mathfrak{n}(u)$ for
$\mathfrak{n}(u,\mathbf{x})$. Applying the field to the pointwise component only, with
$\lambda_{\mathrm{D}}$ setting the overall distortion scale, gives
\begin{equation}
  \min_{\theta}\;
  \mathbb{E}_{\mathbf{x}}\!\left[
    R+\lambda_{\mathrm{D}}\!\left(
      \Delta_{\mathrm{G}}(\mathbf{x},\hat{\mathbf{x}})
      +\int_{\Omega}\mathfrak{n}(u)\mathfrak{d}(u)\,\mathrm{d}u
    \right)
  \right]
  +\lambda_{\mathrm{P}}\rho
    \bigl(p_{\mathbf{x}},p_{\hat{\mathbf{x}}}\bigr).
  \label{eq:spatial-rdp}
\end{equation}


\subsection{Floor--excess decomposition}
\label{sec:need-split}

To retain established realism-codec objectives and training principles while isolating the
excess-fidelity allocation problem, we decompose the fidelity-need field into a uniform
fidelity-need floor and a nonnegative excess fidelity-need field.
Let $\mathfrak{n}_{\mathrm{floor}}$ denote the fixed floor; it represents the objective-level
baseline fidelity pressure retained from the realism-codec objective, and we take
$\mathfrak{n}_{\mathrm{floor}}=1$ so that $D^{\mathrm{floor}}$ below coincides with the realism
codec's own distortion (any other constant is absorbed by $\lambda_{\mathrm{D}}$). We define
\begin{equation}
  \breve{\mathfrak{n}}(u)
  :=\mathfrak{n}(u)-\mathfrak{n}_{\mathrm{floor}}\ge0,
  \qquad \mathfrak{n}(u)\ge\mathfrak{n}_{\mathrm{floor}}.
  \label{eq:excess-fidelity-need-definition}
\end{equation}
Here, $\breve{\mathfrak{n}}(u)$ denotes the excess fidelity need at location $u$ above the
uniform floor.
Then the full weighted distortion in Eq.~\ref{eq:spatial-rdp} decomposes as
\begin{equation}
  \Delta_{\mathrm{G}}
  +
  \int_{\Omega}\mathfrak{n}(u)\mathfrak{d}(u)\,\mathrm{d}u
  =
  \underbrace{\Delta_{\mathrm{G}}+\mathfrak{n}_{\mathrm{floor}}
    \int_{\Omega}\mathfrak{d}(u)\,\mathrm{d}u}_{D^{\mathrm{floor}}}
  +
  \underbrace{\int_{\Omega}
    \breve{\mathfrak{n}}(u)\mathfrak{d}(u)\,\mathrm{d}u}_{D^{\mathrm{excess}}},
  \label{eq:need-split}
\end{equation}
where $D^{\mathrm{floor}}$ retains the global and uniform distortion terms of the realism
codec, and $D^{\mathrm{excess}}$ isolates pointwise distortion weighted by the excess
fidelity-need field---the spatial-allocation problem addressed here. The decomposition is
additive at the level of the objective: raising $\breve{\mathfrak{n}}$ in one region adds
fidelity there without relaxing the floor elsewhere (verified in Appendix
Table~\ref{tab:floor-vs-baselines}).
We likewise decompose the rate as $R=R^{\mathrm{floor}}+R^{\mathrm{excess}}$. Substituting this rate
decomposition and Eq.~\ref{eq:need-split} into Eq.~\ref{eq:spatial-rdp} yields
\begin{equation}
  \begin{aligned}
    \mathcal{L}
    ={}
    \underbrace{
      \mathbb{E}\!\left[
        R^{\mathrm{floor}}+\lambda_{\mathrm{D}}D^{\mathrm{floor}}
      \right]      +\lambda_{\mathrm{P}}\rho(p_{\mathbf{x}},p_{\hat{\mathbf{x}}})
    }_{\text{baseline realism-codec RDP objective}}
    \ \ \ +\underbrace{
      \mathbb{E}\!\left[
        R^{\mathrm{excess}}+\lambda_{\mathrm{D}}D^{\mathrm{excess}}
      \right]
    }_{\text{excess spatial rate--distortion objective}}.
  \end{aligned}
  \label{eq:objective}
\end{equation}
Eq.~\ref{eq:objective} separates the complete baseline realism-codec RDP objective from the
excess spatial rate-allocation problem. 

\section{\flare{}: Realism-Preserving Excess-Fidelity Allocation}
\label{sec:method}

We introduce \flare{}, a codec optimized with respect to the decomposed objective in
  Eq.~\ref{eq:objective}.
  This decomposition enables a modular design in which
  \flare{} builds directly on a state-of-the-art realism codec~\citep{zhang2026aeic}, AEIC-ME, as its
  baseline while augmenting it with an excess-fidelity allocation mechanism.
  Given a source image $\mathbf{x}$ and an excess fidelity-need field
  $\breve{\mathfrak{n}}$, the overall coding flow is summarized at the representation level as
  $
  \bigl(\mathbf{x},\breve{\mathfrak{n}}\bigr)
  \xrightarrow{}
  \hat{\mathbf{y}}
  \xrightarrow{}
  \hat{\mathbf{x}},
  $
  where $\hat{\mathbf{y}}$ denotes the compressed latent representation of $\mathbf{x}$ conditioned
  on the excess fidelity-need field, and $\hat{\mathbf{x}}$ denotes the reconstructed image.
  We first describe the coding architecture and operations, and then specify how the two objective blocks in Eq.~\ref{eq:objective} supervise this architecture during training.

\begin{figure}[t]
  \centering
  \begin{minipage}[c]{0.52\linewidth}\centering
    \includegraphics[width=\linewidth]{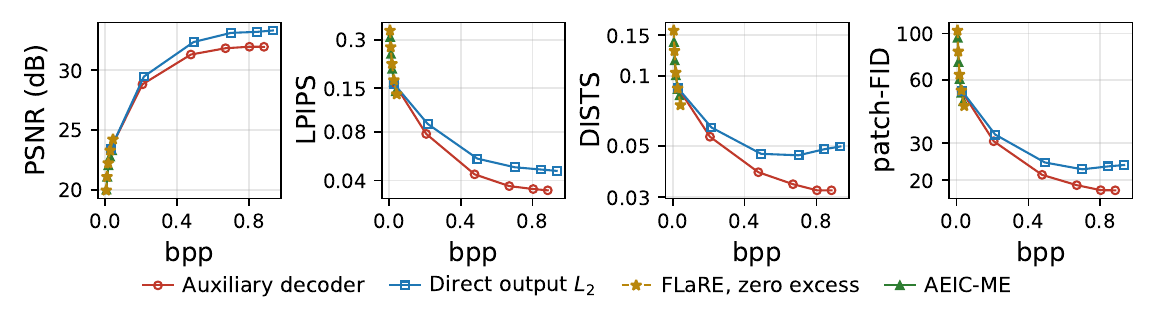}
  \end{minipage}\hfill
  \begin{minipage}[c]{0.47\linewidth}\centering
    \setlength{\tabcolsep}{1.5pt}
    \begin{tabular}{cccc}
      \includegraphics[height=12.5mm,trim=0 5 0 92bp,clip]{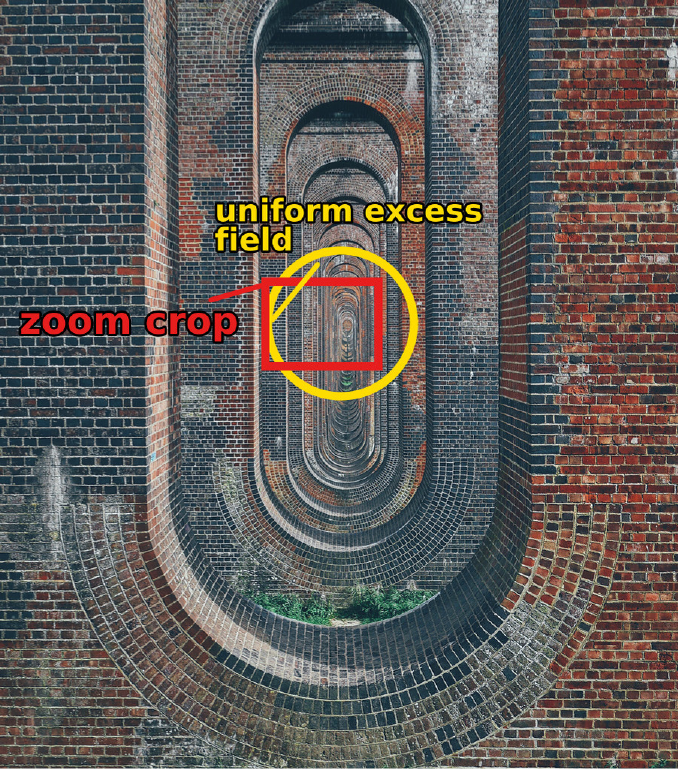} &
      \includegraphics[height=12.5mm,trim=0 5 0 31bp,clip]{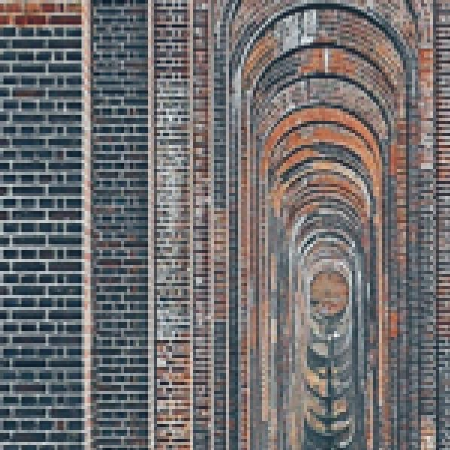} &
      \includegraphics[height=12.5mm,trim=0 5 0 31bp,clip]{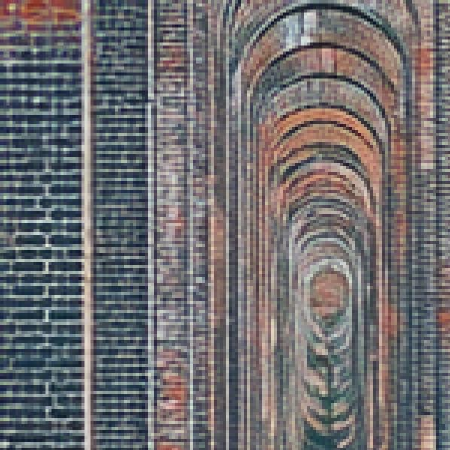} &
      \includegraphics[height=12.5mm,trim=0 5 0 31bp,clip]{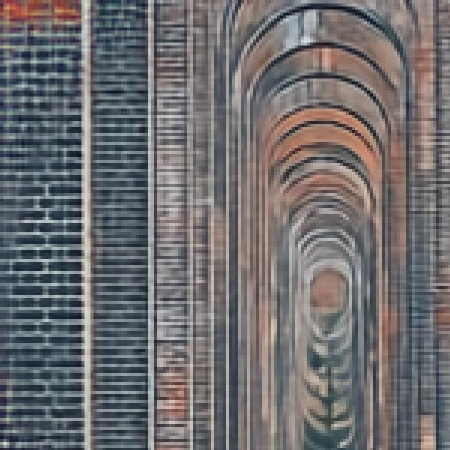} \\[-3pt]
      \shortstack{{\tiny GT}\\[-2pt]{\tiny (source)}} & \shortstack{{\tiny GT}\\[-2pt]{\tiny (zoomed)}} &
      \shortstack{{\tiny Aux.}\\[-2pt]{\tiny $0.062$\,bpp}} & \shortstack{{\tiny Direct $L_2$}\\[-2pt]{\tiny $0.067$\,bpp}} \\
    \end{tabular}
  \end{minipage}
  \vspace{-0.3cm}
  \caption{\textbf{Auxiliary vs. direct $\mathbf{L_2}$ supervision.}
  \emph{Left:} Under a uniform field $\breve{\mathfrak n}(u)=\eta^3$ on Kodak24~\citep{kodak}, aux. supervision
  improves fidelity and perceptual metrics as $\eta$ increases, whereas direct $L_2$ eventually
  degrades DISTS\slash patchFID. \emph{Right:} Direct $L_2$ produces visible blur in the zoomed sample.
  \rev{AEIC-ME and \flare{}'s zero-excess points are shown for reference.
  Appendix~\ref{app:roi-designs} shows the same behaviour under the sparse field.}}
  \vspace{-0.3cm}
  \label{fig:aux-vs-direct}
\end{figure}

\subsection{Codec architecture and fidelity-need-conditioned coding}
\label{sec:latent-roles}
\label{sec:excess-interface}
\label{sec:shared-decoder}

We now introduce the encoder-side operations of \flare{}. Let $G_a$
denote the field-conditioned analysis transform that produces a latent $\mathbf y$. Subsequently,
\flare{} conducts field-dependent scaling, gating, quantization, and entropy coding against $\mathbf y$.
After entropy decoding and inverse-scaling, the reconstructed latent $\hat{\mathbf{y}}$ is passed to the synthesis transform $G_s$ to obtain the reconstruction $\mathbf{\hat{x}}$.
Fig.~\ref{fig:architecture} (Appendix~\ref{app:architecture}) shows the complete codec architecture.

\noindent\textbf{Latent organization.}
\flare{} preserves the 320-channel latent interface of AEIC-ME~\citep{zhang2026aeic} and partitions
the pre-quantization latent $\mathbf y\in\mathbb R^{H_y\times W_y\times320}$ as
\begin{equation}
  \mathbf y
  =\bigl[
    \underbrace{\mathbf y^{\mathrm{base}}}_{48\ \text{channels}};
    \underbrace{\mathbf y^{\mathrm{msg}}}_{272\ \text{channels}}
  \bigr].
  \label{eq:latent-partition}
\end{equation}
The message group $\mathbf y^{\mathrm{msg}}$ supplies the field-controlled coding capacity described below. The two groups are
not independently decoded: they are entropy-coded by one shared hyperprior, concatenated, and
consumed by the same synthesis transform. Beyond serving as an interface, this asymmetric split is
also an optimization choice: restricting the excess-fidelity role to the message group reaches a
better optimum than an unsplit latent under a mathematically identical objective---attaining lower
training loss while concentrating rate on the requested regions and spending fewer total bits.
Appendix~\ref{app:channels} gives the occupancy analysis
used to select the 48/272 split, Appendix~\ref{app:split-optim} isolates this optimization benefit
under the matched objective, and Appendix~\ref{app:flare-modules} specifies the added modules.



\noindent\textbf{Active-region construction.}
Let $\operatorname{Pool}_{\max}$ denote max pooling to the latent grid, $\tau>0$ the activation
threshold, $\mathbb I[\cdot]$ the indicator function, $\operatorname{Up}_{\mathrm{NN}}$
nearest-neighbor upsampling to the image grid, and $\odot$ elementwise multiplication. We construct
\begin{equation}
  \mathbf m=\mathbb I\!\left[
    \operatorname{Pool}_{\max}(\breve{\mathfrak n})\geq\tau\right],
  \qquad
  \widetilde{\mathfrak n}
  =\breve{\mathfrak n}\odot\operatorname{Up}_{\mathrm{NN}}(\mathbf m),
  \label{eq:active-region-field}
\end{equation}
where $\mathbf m\in\{0,1\}^{H_y\times W_y}$ is the latent-grid activation mask. The masked field
$\widetilde{\mathfrak n}$ retains the supplied magnitude within the active region and is zero
elsewhere. \rev{Eq.~\ref{eq:active-region-field} is the inference-time construction, with
$\tau=\tau_q$ of Eq.~\ref{eq:attention-operating-point}; training pools the field by averaging and fixes $\tau=10^{-3}$
(Table~\ref{tab:field-settings}).}

\noindent\textbf{Conditioned analysis and message scaling.}
The masked field is injected into $G_a$ through spatially varying, multi-scale FiLM modulation:
\begin{equation}
  \mathbf y
  =[\mathbf y^{\mathrm{base}};\mathbf y^{\mathrm{msg}}]
  =G_a(\mathbf x;\widetilde{\mathfrak n}).
  \label{eq:field-conditioned-encoding}
\end{equation}
A scale network $S$ maps the same field to a positive channelwise scale $\mathbf s$ on the latent
grid and scales the message group as
\begin{equation}
  \mathbf s=S(\widetilde{\mathfrak n}),
  \qquad
  \mathbf y^{\mathrm{msg}}_{\mathrm{s}}
  =\mathbf y^{\mathrm{msg}}\odot\mathbf s.
  \label{eq:message-scaling}
\end{equation}
All latent quantizers use unit-step rounding. Scaling before quantization and undoing it at the
decoder therefore produces an elementwise effective step size of $1/\mathbf s$, so $\mathbf s$
controls the precision and source-specific information carried by the message group.

\noindent\textbf{Shared hyperprior coding and hard gating.}
Let $H_a$ and $H_s$ denote the hyper-analysis and hyper-synthesis transforms,
$C_{\mathrm{QT}}$ the four-part quadtree context model, and $Q$ unit-step quantization. The
hyper-analysis input combines the base latent, hard-gated scaled message latent, scale, and mask:
\begin{equation}
  \begin{aligned}
    \hat{\mathbf z}
    &=Q\!\left(H_a\!\left(
      [\mathbf y^{\mathrm{base}};
       \mathbf m\odot\mathbf y^{\mathrm{msg}}_{\mathrm{s}};
       \mathbf s;
       \mathbf m]
    \right)\right), \ \ \ 
    (\boldsymbol\mu,\boldsymbol\sigma)
    =C_{\mathrm{QT}}\!\left(H_s(\hat{\mathbf z})\right),
  \end{aligned}
  \label{eq:shared-hyperprior}
\end{equation}
where $\boldsymbol\mu=[\boldsymbol\mu^{\mathrm{base}};\boldsymbol\mu^{\mathrm{msg}}]$ and
$\boldsymbol\sigma=[\boldsymbol\sigma^{\mathrm{base}};\boldsymbol\sigma^{\mathrm{msg}}]$. For
brevity, Eq.~\ref{eq:shared-hyperprior} omits the dependence of $C_{\mathrm{QT}}$ on previously
reconstructed partitions. The primary latents are quantized as
\begin{equation}
  \begin{aligned}
    \hat{\mathbf y}^{\mathrm{base}}
    &=\boldsymbol\mu^{\mathrm{base}}
      +Q\!\left(\mathbf y^{\mathrm{base}}-\boldsymbol\mu^{\mathrm{base}}\right),\ \ \ \ \ 
    \hat{\mathbf y}^{\mathrm{msg}}_{\mathrm{s}}
    =\boldsymbol\mu^{\mathrm{msg}}
      +Q\!\left(\mathbf m\odot
      (\mathbf y^{\mathrm{msg}}_{\mathrm{s}}-\boldsymbol\mu^{\mathrm{msg}})\right).
  \end{aligned}
  \label{eq:message-masking}
\end{equation}
Thus, $\mathbf m$ determines where the message symbols are enabled, while $\mathbf s$ controls
their coding precision.

\noindent\textbf{Field-free fixed decoding.}
Let $H_{\mathrm{inv}}$ be the learned scale-reconstruction head (the subscript refers to inverting the
encoder-side scaling). It recovers the reconstructed scale $\hat{\mathbf s}$ from the output of $H_s$, after which the message representation is
de-scaled and the full latent is decoded:
\begin{equation}
  \hat{\mathbf s}
  =H_{\mathrm{inv}}\!\left(H_s(\hat{\mathbf z})\right),
  \qquad
  \hat{\mathbf y}^{\mathrm{msg}}
  =\hat{\mathbf y}^{\mathrm{msg}}_{\mathrm{s}}/\hat{\mathbf s},
  \qquad
  \hat{\mathbf x}
  =G_s([\hat{\mathbf y}^{\mathrm{base}};
        \hat{\mathbf y}^{\mathrm{msg}}];\hat{\mathbf s}).
  \label{eq:field-free-decoding}
\end{equation}
In \flare{}, neither $\breve{\mathfrak n}$, $\widetilde{\mathfrak n}$, nor $\mathbf m$ is transmitted to the decoder. Instead, the hyperlatent $\hat{\mathbf z}$ absorbs the scale and mask information as in Eq.~\ref{eq:shared-hyperprior} at no measurable cost: with the study field the coded hyperlatent is $2$--$15$\,B per image \emph{smaller} than with a zero field on the study set, CLIC 2020 test~\citep{clic2020}, and DIV2K validation~\citep{agustsson2017div2k} (Table~\ref{tab:hyperprior-cost}, Appendix~\ref{app:hyperprior-cost}).
Different fields therefore change only the coded representation; the decoding graph of
Eq.~\ref{eq:field-free-decoding} is fixed.

\subsection{Realizing and optimizing the floor--excess objective}
\label{sec:aux-decoder}
\label{sec:objective-realization}

We realize the two blocks of Eq.~\ref{eq:objective} through the rate-accounting convention
$R^{\mathrm{floor}}
  =R(\hat{\mathbf y}^{\mathrm{base}})+R(\hat{\mathbf z})$
  and
$  R^{\mathrm{excess}}
  =R(\hat{\mathbf y}^{\mathrm{msg}}_{\mathrm{s}})
$.
\rev{We call $R^{\mathrm{floor}}$ the \emph{floor rate}, $R^{\mathrm{excess}}$ the \emph{message
rate}, and their sum the \emph{total rate}, and keep these three names throughout.}
The baseline realism-codec block is applied to the delivered
reconstruction $\hat{\mathbf x}$, while the excess block charges the field-controlled message rate
and an excess-fidelity surrogate  
that will be described below. At the objective level, the resulting implementation is
\begin{equation}
  \mathcal L_{\mathrm{\flare}}
  =\underbrace{
    R(\hat{\mathbf y}^{\mathrm{base}})+R(\hat{\mathbf z})
    +\lambda_{\mathrm D}D^{\mathrm{floor}}
    +\lambda_{\mathrm P}\rho(p_{\mathbf x},p_{\hat{\mathbf x}})
  }_{\text{baseline realism-codec block}}
  +\underbrace{
    R(\hat{\mathbf y}^{\mathrm{msg}}_{\mathrm{s}})
    +\lambda_{\mathrm D}\widetilde D^{\mathrm{excess}}
  }_{\text{excess-fidelity block}}.
  \label{eq:implemented-objective}
\end{equation}
Individual losses used for the baseline block are detailed in
the Appendix~\ref{app:aux-ablation}.

\noindent\textbf{Auxiliary-decoder supervision.}
Directly realizing $D^{\mathrm{excess}}$ would apply a strongly
$\breve{\mathfrak n}$-weighted squared error to $\hat{\mathbf x}$. This improves pixel fidelity but
can oppose generative realism by driving conditional-mean regression and smoothing structured
texture. We instead decode the message group only during training,
$\hat{\mathbf x}^{\mathrm{aux}}
=G_s^{\mathrm{aux}}(\hat{\mathbf y}^{\mathrm{msg}})$, and use
\begin{equation}
  \widetilde{D}^{\mathrm{excess}}
  =
  \frac{1}{|\Omega|}
  \sum_{u\in\Omega}
    \breve{\mathfrak n}(u)
    \left\|
      \hat{\mathbf x}^{\mathrm{aux}}(u)-\mathbf x(u)
    \right\|_2^2.
  \label{eq:aux-excess-loss}
\end{equation}
This surrogate makes the message latent carry the requested source evidence without imposing the
strong excess-weighted regression directly on the delivered image; Eq.~\ref{eq:implemented-objective}
is thus a relaxation of Eq.~\ref{eq:objective} that constrains the representation rather than
its minimizer over $\hat{\mathbf x}$. The auxiliary decoder is removed
after training and adds neither side information nor decoding operations at inference. Pretraining
additionally uses a weak field-weighted $\ell_2$ on $\hat{\mathbf x}$ (one third of the auxiliary
weight) as an initial optimization aid; it is off throughout adversarial fine-tuning
(Appendix~\ref{app:training}).
Fig.~\ref{fig:aux-vs-direct} isolates this choice using variants fine-tuned from the same
initialization. Across a uniform excess-field sweep, auxiliary supervision improves PSNR and all
three perceptual metrics monotonically with rate, while direct output supervision eventually worsens DISTS and patchFID and visibly smooths structured texture despite using
more rate. Appendix~\ref{app:aux-ablation} gives the complete protocol.

\begin{figure}[t]
  \centering
  \includegraphics[width=0.85\linewidth]{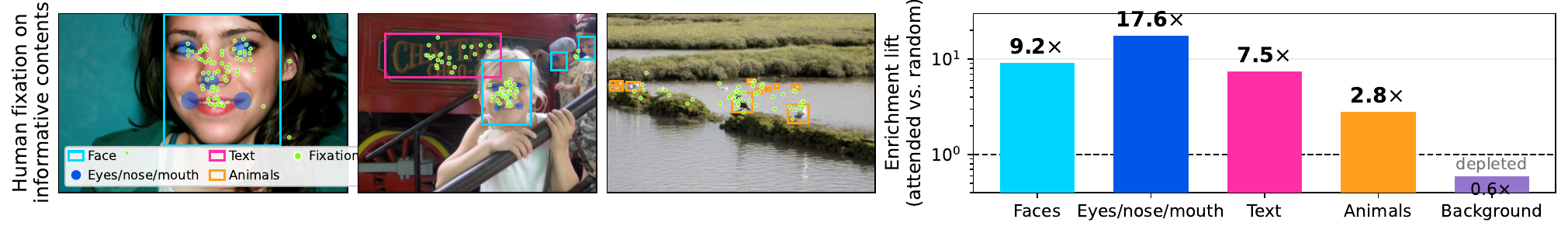}
  \vspace{-0.3cm}
  \caption{\textbf{Human attention is enriched on information-bearing content.}
  Left: MIT1003 fixations over detected faces, facial landmarks, text, and animals.
  Right: Enrichment lift of each class.}
  \vspace{-0.4cm}
  \label{fig:p2}
\end{figure}

\section{Excess Fidelity-Need Fields for Perceptual Quality}
\label{sec:field-design}


To improve perceptual quality for human consumption, we present one effective way to construct the
excess fidelity-need field. Motivated by the rate-allocation mismatch in
Fig.~\ref{fig:rate-allocation-mismatch}, we assume that source fidelity matters more in
(i) attended regions, consistent with foveated and saliency-aware
compression~\citep{geisler1998foveated,wang2001foveation,li2018contentweighted,patel2021saliency},
and (ii) information-bearing regions with specific content that supports a meaningful visual
readout.

Human attention can be readily estimated with predictors~\citep{djilali2024saltr,kummerer2025msdb}, while identifying and weighting information-bearing regions at inference is costly and ambiguous because their importance depends on the viewer and context.
Encouragingly, our analysis of human fixations in MIT1003~\citep{judd2009mit1003} shows that attention preferentially localizes representative information-bearing content: relative to image area, fixation enrichment is $9.2\times$ for faces, $17.6\times$ for facial landmarks, $7.5\times$ for text, and $2.8\times$ for animals, versus $0.6\times$ for background (Fig.~\ref{fig:p2}). These observations motivate predicted attention as a task-agnostic, non-exhaustive proxy for fidelity need. Appendix~\ref{app:p2details} gives the complete analysis protocol. 
As one practical instantiation of this principle, we use attention maps predicted by an
off-the-shelf DeepGaze~MSDB~\citep{kummerer2025msdb} as approximate proxies for fidelity
need. We preprocess the predictions and construct the resulting excess fidelity-need fields using
a fixed procedure applied to all images, without per-sample tuning or manual intervention.
The preprocessing rule and all constants are given in Appendix~\ref{app:attention-preprocessing}.

\section{Experiments}
\label{sec:experiments}


\subsection{Experimental setup}
\label{sec:exp-setup}
\begingroup\parskip=2pt

\noindent\textbf{Model and operating points.} \flare{} is built on the one-step diffusion realism codec
AEIC-ME~\citep{zhang2026aeic}, trained on AEIC-ME's own corpus (Appendix~\ref{app:training}), and
adds only the excess-fidelity interface of Sec.~\ref{sec:method}. Five operating points
($\lambda_{\mathrm{rate}}\!\in\!\{2,4,8,16,32\}$) share one training recipe. At inference the
excess fidelity-need field is the DeepGaze construction of Sec.~\ref{sec:field-design}. Synthetic
fields serve only as a training regularizer.

\rev{\noindent\textbf{Controlled comparison of region-conditioning designs.} We examine four variants
that differ by one step each in how the excess fidelity-need field is used. They are finetuned
from the same pretrained model with the same rate weight and the same loss. All are driven by the same sparse field at six dial settings $a=\eta^{3}$,
$\eta\in\{0,0.2,\dots,1.0\}$, and compared inside the same region, whose definition and the rate
accounting are given in Appendix~\ref{app:roi-designs}. The study set defined
below is used together with CLIC 2020 test and DIV2K validation.}

\noindent\rev{\textbf{Subjective study.} The study set is $40$ images ($24$
Kodak, $16$ JPEG-AI test~\citep{jpegai_ctc}).} Perceived quality comes
from a reference-based DSIS study on a five-grade impairment scale: \flare{}, AEIC-ME, and OneDC are
each coded at two matched-rate points, and $37$ observers rate all $240$ stimuli
($8{,}880$ ratings), reported as MOS and per-observer $z$-scores (Appendix~\ref{app:subjective}).

\noindent\rev{\textbf{Comparison with existing non-ROI codecs.} The same three sets are used here.} These
\rev{$2$K images are encoded by \flare{} as single frames without tiling and decoded with the base
codec's protocol, which tiles images larger than $768^2$.} \rev{We measure the \emph{total payload rate}, the bitrate of the entropy-coded bitstream}, with
the exceptions specified in Appendix~\ref{app:repro} and individual captions. Objective quality uses PSNR, LPIPS~\citep{zhang2018lpips},
DISTS~\citep{ding2020dists}, and patch-FID over $256\times256$ crops. Baselines are the realism
codecs AEIC-ME and OneDC~\citep{onedc}, the generative codecs MS-ILLM~\citep{muckley2023msillm} and
GLC~\citep{jia2024glc}, \rev{the one-step codec DiT-IC~\citep{shi2026ditic},} and the VVC intra
anchor VTM~\citep{bross2021vvc}. Multi-step diffusion
codecs are omitted from the quantitative comparisons (Appendix~\ref{app:rdcurves}). MRIDC and Relic et al.\
are not compared directly: neither provides an implementation or weights, and their spatial
control lives inside multi-step diffusion samplers with no counterpart in a one-step codec, so a
reimplementation on our base would benchmark a construction of our own. Appendix Table~\ref{tab:complexity}
places both on the complexity axis from reported counts, the MRIDC authors' timing, and a measured
lower bound for Relic et al. Appendices~\ref{app:training},~\ref{app:field}, and~\ref{app:repro}
detail datasets, training, rate accounting, field construction, and baselines.
\endgroup

\begin{figure}[t]
  \centering
  \begin{subfigure}[c]{0.76\linewidth}
    \phantomcaption\label{fig:mech-c1}%
    \begin{minipage}[c]{0.035\linewidth}\raggedright\small(\thesubfigure)\end{minipage}\hfill
    \begin{minipage}[c]{0.955\linewidth}\centering
      \includegraphics[width=\linewidth]{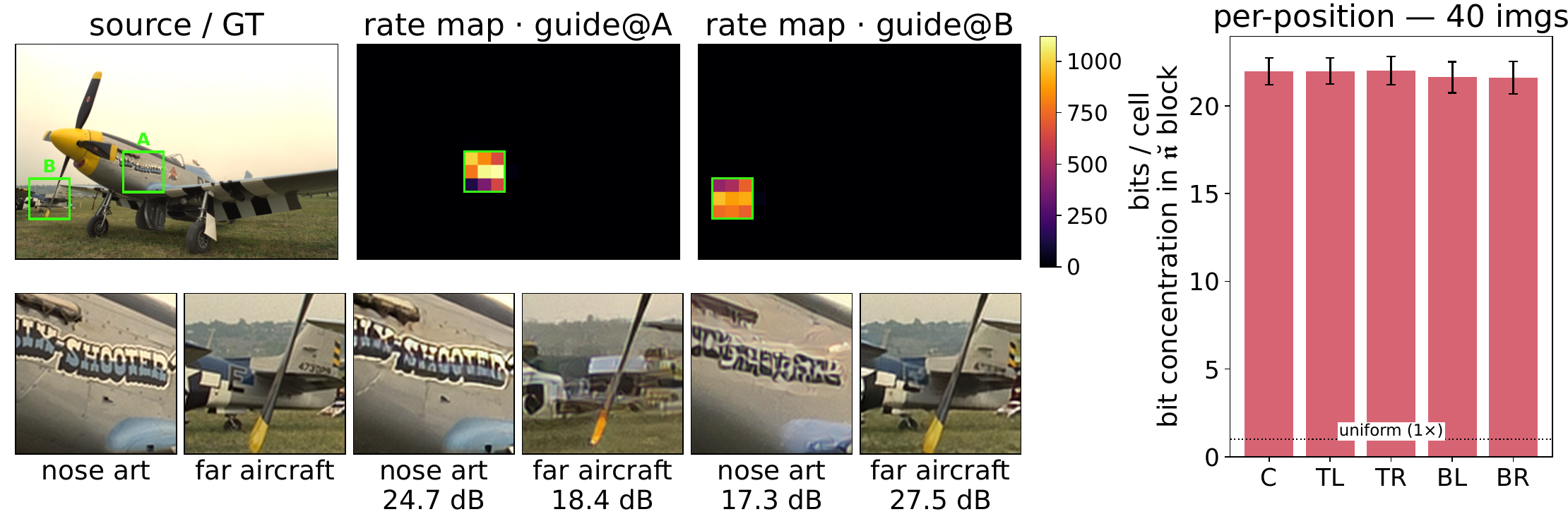}
    \end{minipage}
  \end{subfigure}\\[0pt]
  \begin{subfigure}[c]{0.76\linewidth}
    \phantomcaption\label{fig:mech-c2}%
    \begin{minipage}[c]{0.035\linewidth}\raggedright\small(\thesubfigure)\end{minipage}\hfill
    \begin{minipage}[c]{0.955\linewidth}\centering
      \begin{minipage}[c]{0.74\linewidth}\centering
        \includegraphics[width=\linewidth]{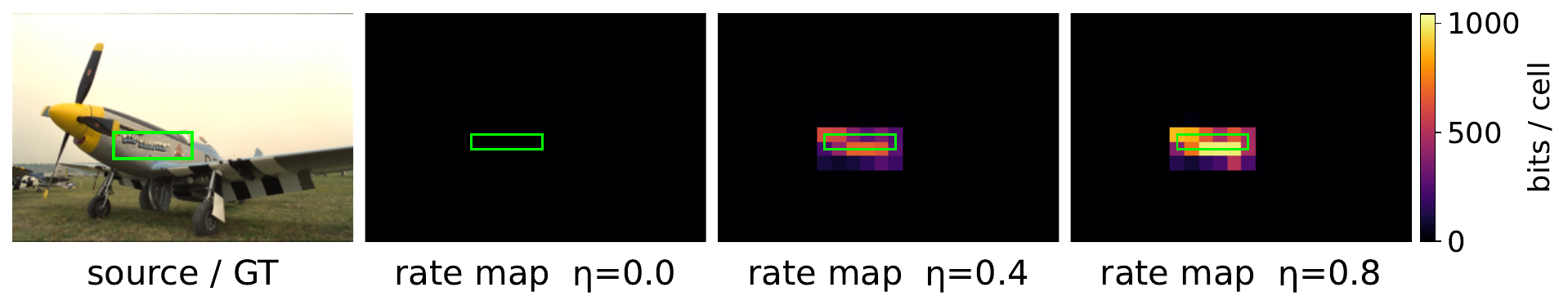}
      \end{minipage}\hfill
      \begin{minipage}[c]{0.24\linewidth}\centering
        \includegraphics[width=\linewidth]{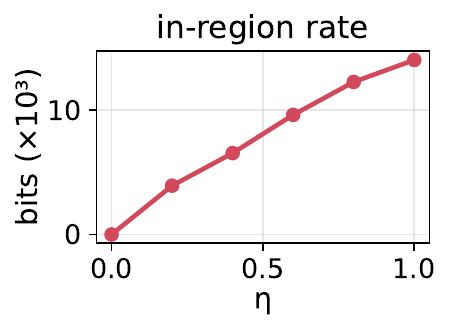}
      \end{minipage}
    \end{minipage}
  \end{subfigure}\\[0pt]
  \begin{subfigure}[c]{0.76\linewidth}
    \phantomcaption\label{fig:mech-c3}%
    \begin{minipage}[c]{0.035\linewidth}\raggedright\small(\thesubfigure)\end{minipage}\hfill
    \begin{minipage}[c]{0.955\linewidth}\centering
      \begin{minipage}[c]{0.74\linewidth}\centering
        \includegraphics[width=\linewidth]{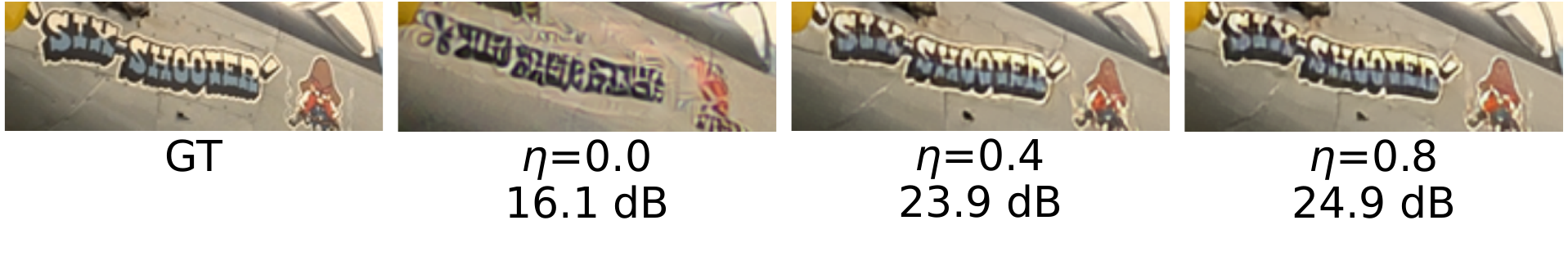}
      \end{minipage}\hfill
      \begin{minipage}[c]{0.24\linewidth}\centering
        \includegraphics[width=\linewidth]{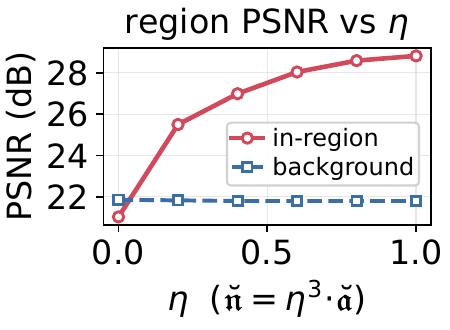}
      \end{minipage}
    \end{minipage}
  \end{subfigure}
  \vspace{-0.3cm}
  \caption{\textbf{\flare{} mechanism} \rev{on Kodak~20 in all three rows}. \rev{Message rate}
    (a) follows the excess fidelity-need field $\breve{\mathfrak{n}}$ in location, (b) scales with
    its magnitude, and (c) yields effective in-region fidelity gains. \rev{The plot at the right of
    each row summarizes the same test over the $40$ study images, all driven by synthetic fields on
    the released $\lambda_{\mathrm{rate}}=8$ model; Appendix~\ref{app:mechanism-protocol} gives the
    protocol and Fig.~\ref{fig:mech-scale} repeats the tests at scale.}}
  \label{fig:mech}
  \vspace{-0.2cm}
\end{figure}

\subsection{Codec-level validation}
\begingroup\parskip=2pt
\label{sec:exp-mechanism}

We test four claims from Sec.~\ref{sec:intro}. \rev{Claims (i)--(iii) use synthetic fields with
known location and magnitude, so that the requested region and strength are exact. The protocol is
in Appendix~\ref{app:mechanism-protocol}.}

\noindent\textbf{(i)~Targeting} (Fig.~\ref{fig:mech-c1}). \rev{Message rate} is placed where
$\breve{\mathfrak{n}}$ points: moving the field moves both the rate and the restored detail, and the
concentration is position-invariant ($\approx\!97\%$ of message bits inside a target covering
$\approx\!4.5\%$ of the image, $\approx\!22\times$ its area share).

\noindent\textbf{(ii)~Monotonicity} (Fig.~\ref{fig:mech-c2}). \rev{The message rate grows
monotonically with the field magnitude, parameterized as $\eta^{3}$ with a scalar dial $\eta$. The
rate is strongly concave in the magnitude, so the cubic form is chosen empirically to make
in-region rate grow roughly linearly in $\eta$, which turns $\eta$ into a smooth rate dial.}

\noindent\textbf{(iii)~Effective fidelity} (Fig.~\ref{fig:mech-c3}). The redirected rate reduces
distortion \emph{inside} the requested region (\rev{$+8.8$\,dB on the nose-art text})
while the background is left unchanged, so fidelity is added precisely where requested without
taxing the realism floor, consistent with the additive structure of Eq.~\ref{eq:need-split}.

\noindent\textbf{(iv)~Realism-floor preservation} (Appendix Fig.~\ref{fig:ybase-d0}). Setting
$\breve{\mathfrak n}\equiv0$ makes the message rate negligible, and the resulting zero-excess
point remains competitive with AEIC-ME in distortion and perceptual quality, so joint training
preserves the baseline objective and the floor is a valid RDP operating point.
\rev{Switching the field on adds rate without degrading global or background quality, and on the
$528$ CLIC~2020 and DIV2K images the study field raises attended-region PSNR by $4.1$--$4.4$\,dB
over the rate-matched floor (Appendix Table~\ref{tab:floor-vs-baselines}).}

\noindent\textbf{Cost and limitations.}
\rev{\flare{} adds $0.87$M parameters ($0.09\%$ of AEIC-ME's $956.58$M) and $17$\,ms per image
over AEIC-ME, but the perceived-quality instantiation also pays for generating the field:
end-to-end it takes $\approx354$\,ms per image, of which $255$\,ms is DeepGaze
(Appendix~\ref{app:efficiency}). Online field generation is therefore a meaningful overhead. The
predictor is an independently executed, off-the-shelf front end behind a fixed field interface, so
the field can be precomputed or cached, and cheaper or more reliable predictors can be substituted
without retraining \flare{} or modifying its decoder.}
\endgroup

\begin{figure}[t]
  \centering
  \includegraphics[width=\linewidth]{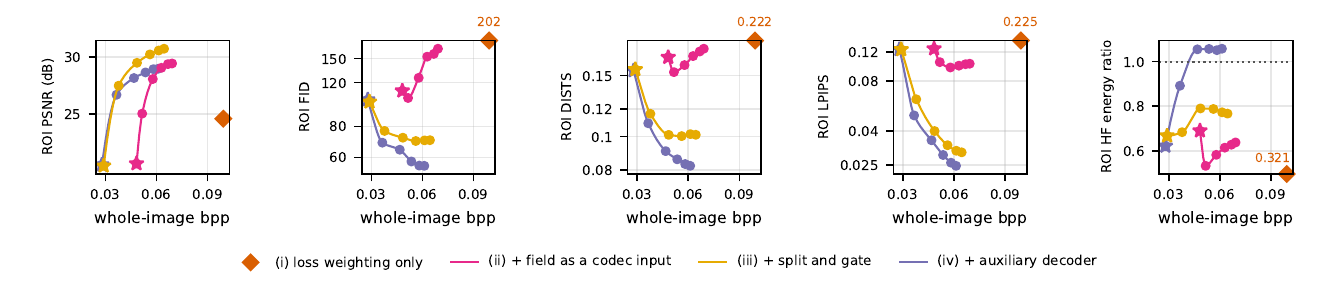}
  \vspace{-0.5cm}
  \caption{\rev{\textbf{Controlled comparison of region-conditioning designs}: in-region quality
  against total rate, study set. Numbers in Appendix Table~\ref{tab:roi-designs}.}}
  \label{fig:roi-rd-total}
\end{figure}

\subsection{\texorpdfstring{\rev{Controlled comparison of region-conditioning designs}}{Controlled comparison of region-conditioning designs}}
\label{sec:exp-roi-designs}
\begingroup\color{black}
No region-adaptive generative codec is publicly available to compare against
(Appendix~\ref{app:repro}), so we build the comparison inside our own codec: four designs that
differ by one step each in how the excess fidelity-need field is used. Design~(i) uses the field
only to weight the training loss; (ii) additionally feeds it to the codec, which scales the latent with
it; (iii) adds the base/message channel split and the field-driven gate of
Sec.~\ref{sec:latent-roles}; and (iv) adds the training-only auxiliary decoder of
Sec.~\ref{sec:aux-decoder}, which is \flare{}.

At a matched total rate ($0.0611$\,bpp), perceptual quality inside the requested region improves
along this ladder (Fig.~\ref{fig:roi-rd-total}; Appendix Table~\ref{tab:roi-designs}, top). The gap
opens widest at (iii): the channel split and its gate keep rate from being spent outside the region
the field marks, so the concentration of bits in that region rises from (ii) $6.0\times$ its area
share to (iii) $18.9\times$. From $\eta=0$ to $1$
the background rate changes by $+0.4\%$ for (iii) and $-1.3\%$ for (iv), against $+16.7\%$ for the ungated (ii)
(Appendix Table~\ref{tab:roi-alloc}). At the
\emph{same} rate inside the region the ordering does not change
(Appendix Table~\ref{tab:roi-designs}, bottom): at $0.40$\,bpp in-region, (ii) trails (iv) on region FID ($155.1$ vs.\ $67.6$), DISTS ($0.174$ vs.\ $0.104$), and LPIPS ($0.101$ vs.\
$0.046$).

Auxiliary supervision keeps the region moving in AEIC-ME's realism-oriented direction as
the dial opens. Supervising the delivered output directly, (iii) converts the same rate into $1.7$\,dB more in-region PSNR
($30.60$ vs.\ $28.89$\,dB), but its region FID and DISTS stop improving once the dial passes
$\eta\approx0.4$--$0.6$ and then worsen, on the study set and on both large sets
(Appendix Table~\ref{tab:aux-vs-direct-sparse} and
Figs.~\ref{fig:roi-rd-total-large} and~\ref{fig:roi-rd-inregion-large}), whereas (iv) improves monotonically to region FID
$55.5$ and restores the region's high-frequency energy to $1.06$ of the source. The one public region-adaptive codec at our rates points the same way: given our region and the
same bits inside it, MSE-trained C-ROI~\citep{jin2025croi} gains $3.4$\,dB of region PSNR over
\flare{} but loses on region LPIPS, DISTS, and high-frequency energy (Appendix~\ref{app:croi},
Fig.~\ref{fig:croi-panel}).
\endgroup

\begin{figure}[t]
  \centering
  \begin{subfigure}[b]{0.38\linewidth}
    \centering
    \includegraphics[width=\linewidth]{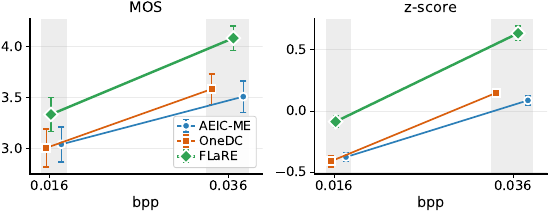}
    \vspace{-0.6cm}
    \caption{}
    \label{fig:mos}
  \end{subfigure}
  \hfill
  \begin{subfigure}[b]{0.55\linewidth}
    \centering
    \includegraphics[width=\linewidth]{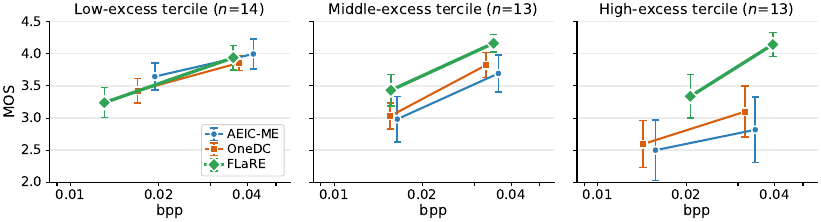}
    \vspace{-0.6cm}
    \caption{}
    \label{fig:excess-terciles}
  \end{subfigure}
  \vspace{-0.3cm}
  \caption{\textbf{Subjective quality evaluation results.} \rev{(a) MOS and $z$-scores at the two
  matched rates (shaded), with $95\%$ confidence intervals. (b) The same two points per codec,
  split into terciles of the share of \flare{}'s bits spent on the excess field.}}
  \label{fig:subjective}
  \vspace{-0.3cm}
\end{figure}

\begin{figure}[t]
  \centering
  \includegraphics[width=\linewidth]{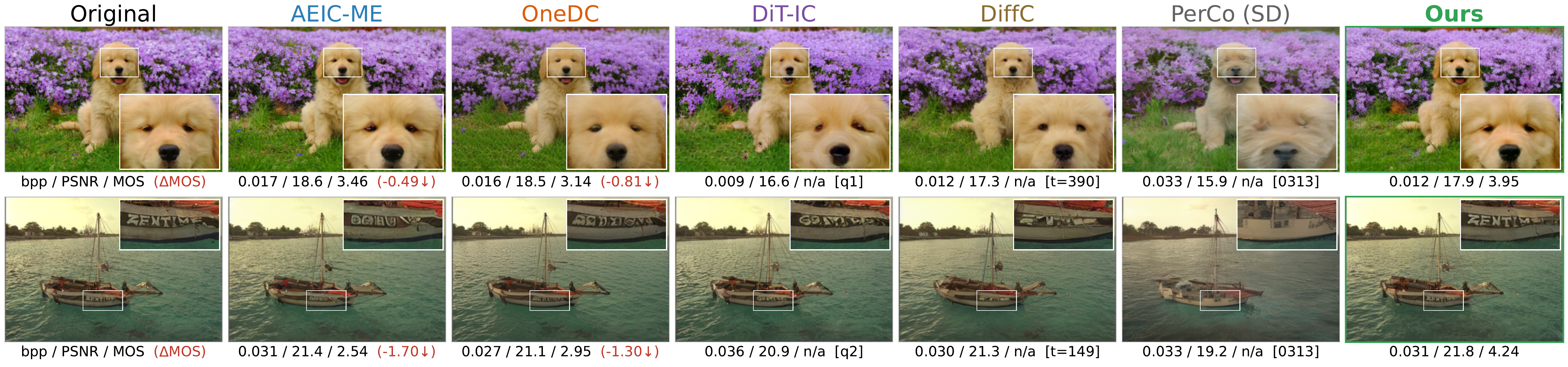}
  \vspace{-0.6cm}
  \caption{\rev{\textbf{Reconstructions at the study rates} (bpp / PSNR / MOS, and the MOS gap to
  \flare{}). Each codec is shown at its operating point closest to \flare{}'s rate; the MOS gap of the three
  codecs without a subjective point are marked n/a.}}
  \label{fig:qual}
  \vspace{-0.3cm}
\end{figure}

\subsection{Subjective-quality evaluation}
\label{sec:exp-main}

At both matched-rate operating points, \flare{} achieves the highest MOS and $z$-score against
AEIC-ME and OneDC (Fig.~\ref{fig:mos}), improving MOS by $0.29$--$0.57$. For every competitor and
rate point, at least $35$ of the $37$ observers gave \flare{} a higher mean rating over the $40$
images than the competitor ($35$, $36$, $36$, and $36$ observers). Here, the $z$-score normalizes the variance
of each observer's ratings. The examples in Fig.~\ref{fig:qual} illustrate the corresponding
source-fidelity failures: AEIC-ME and OneDC remain globally plausible but deform the dog's eyes and
turn the boat lettering into incorrect text, whereas \flare{} preserves both.
\noindent\textbf{Attribution to excess-fidelity allocation.} The subjective gain could in principle
stem from \flare{}'s realism floor rather than from where it places fidelity. We test this on the
study data itself by splitting the $40$ images into terciles of the \emph{excess-rate share}
actually spent by the study stimulus (the fraction of \flare{}'s bits attributable to the excess
field, measured on the same checkpoint with the field set to zero) and recomputing the matched-rate
MOS gain per tercile (Fig.~\ref{fig:excess-terciles}). On images where little excess was spent,
\flare{} is on par with or slightly below the baselines. The gain grows monotonically with excess share and
reaches $+0.9$--$+1.3$ MOS in the top tercile. A per-image regression that controls for the
rate difference to the baseline attributes the gain to excess share
($+2.2$ MOS per unit share, $p<10^{-5}$), whereas \flare{}'s zero-excess floor is objectively on par
with the baselines at matched rate, on the study set as well as on CLIC 2020 and DIV2K. The gain therefore follows the allocation, not the floor.
Appendix~\ref{app:attribution} gives the protocol, the floor comparison, and field controls: on the same weights, random or centered fields of the same active area and magnitude leave the attended region at its field-off quality (Table~\ref{tab:field-placement}).

\subsection{Application-specific fidelity allocation}
\label{sec:exp-tasks}
The same encoder-side interface also accepts a \emph{task-specific} excess fidelity-need field from
an application detector (Sec.~\ref{sec:field-design}), directing rate to regions a downstream
recognizer must read correctly. On three forced-recognition tasks---license-plate OCR (CCPD~\citep{xu2018ccpd}), face
identity (ArcFace~\citep{deng2019arcface}), and logo-brand classification (LogoDet-3K~\citep{wang2020logodet})---a simple binary region-of-interest
field raises recognition far above the realism floor ($\eta{=}0$) and above rate-matched neural and
traditional codecs, most of all where the attended region is \emph{small}: near
$0.01$--$0.03$\,bpp \flare{} reads the plate string and preserves face identity while AEIC-ME,
OneDC, MS-ILLM, and VTM fail on the same crops (Appendix Fig.~\ref{fig:task-recon}). Protocol/curves are in Appendix~\ref{app:tasks}.

\subsection{\texorpdfstring{\rev{Comparison with existing non-ROI codecs}}{Comparison with existing non-ROI codecs}}
\label{sec:exp-baselines}
\begingroup\color{black}
Whole-image metrics are insensitive to where the bits were spent, so concentrating rate on a few
percent of the pixels has little room to gain on them. At a matched total payload rate, with the
study field on, \flare{}'s global LPIPS is up to $0.052$ above AEIC-ME's on the study set and
$0.016$ on CLIC 2020 and DIV2K, and global PSNR is within $0.6$\,dB either way (Fig.~\ref{fig:ybase-d0},
Table~\ref{tab:floor-vs-baselines}); Table~\ref{tab:app-bdrate} reports the BD-rates as they are.
With the field off the two are comparable, so the gap is the price of the excess rate we spend, not
a loss of AEIC-ME's quality. Inside the requested region it reverses: region PSNR is
$2.3$--$6.2$\,dB above every rate-matched baseline on the study set, with lower region LPIPS and
DISTS (Appendix~\ref{app:rdcurves}, Table~\ref{tab:region-psnr-baselines}, which also gives the
full curves). We claim an advantage on neither axis: a codec optimized for a whole-image average
has no reason to win inside a region it never receives. The design is tested in
Sec.~\ref{sec:exp-roi-designs}, where every design receives the field, and its worth by observers
(Sec.~\ref{sec:exp-main}).
\endgroup

\section{Conclusion}
\label{sec:conclusion}
Generative image codecs attain realism at low rates by optimizing an RDP objective whose
distortion is priced uniformly across the image, so they cannot tell a harmless plausible
substitution in a texture from the loss of source-specific detail in a face or a word and may
fabricate message-carrying content. We addressed this by extending RDP with a spatial
fidelity-need field and decomposing its weighted distortion into a uniform floor and a
nonnegative excess: the floor keeps the established realism-codec objective intact, and only
the excess remains as a spatial-allocation problem. \flare{} realizes this decomposition with a
dedicated message latent whose rate is gated and scaled by the field, supervised through a
training-only auxiliary decoder that imposes no strong local regression on the delivered image,
and decoded by the unchanged one-step generator without any transmitted map. \rev{Message rate is
thus spatially allocated where the field points and grows monotonically with its magnitude,} the requested regions
gain fidelity while the realism floor around them is left intact, and with zero excess the codec
stays competitive with the realism codec it extends. Driven by predicted attention, \flare{} was preferred over
state-of-the-art realism codecs by nearly all observers in a matched-rate study; driven by a
task detector, it raised downstream recognition without retraining.

\newpage
\subsection*{AI use statement}
We used generative AI tools (large language model assistants) in this work. The table lists every
task for which the ICLR 2027 AI policy requires disclosure.

\begin{center}\small
\setlength{\tabcolsep}{5pt}
\begin{tabular}{@{}p{6.3cm}lp{5.6cm}@{}}
\toprule
Task with required disclosure & Used & Scope \\
\midrule
Generate synthetic data sets & No & --- \\
Help develop theoretical models or conceptual frameworks & No & Sec.~\ref{sec:objective} is the authors' own \\
Formulate mathematical claims & No & --- \\
Provide critical ingredients for proving mathematical claims & No & --- \\
Assist in the writing of proofs & No & --- \\
Propose or refine hypotheses & No & the research hypotheses and the attribution analysis of Appendix~\ref{app:attribution} were designed by the authors \\
Design or provide feedback on research methodology or experiments & Yes (limited) & feedback on the analysis protocols of Appendices~\ref{app:attribution}, \ref{app:hyperprior-cost}, \ref{app:mechanism-protocol} \\
Implement methods & No & the instantiation of the method (latent split, gating and scaling, auxiliary decoder, training recipe) was designed and implemented by the authors; AI assisted only with code edits under their direction (second table) \\
Assist with translation & No & --- \\
Clean and reformat dataset & No (N/A) & --- \\
Support qualitative and thematic data analysis & No (N/A) & --- \\
Interpret results & Yes (limited) & assisted the authors in reading intermediate results; all conclusions were drawn and verified by the authors \\
\bottomrule
\end{tabular}
\end{center}

\noindent The second table covers the tasks with recommended disclosure.

\begin{center}\small
\setlength{\tabcolsep}{5pt}
\begin{tabular}{@{}p{6.3cm}lp{5.6cm}@{}}
\toprule
Task with recommended disclosure & Used & Scope \\
\midrule
Formulate questions for surveys or interviews & No & --- \\
Create or modify scientific figures or images & Yes & plotting scripts for result figures, under the authors' specification \\
Suggest experimental parameters & No & --- \\
Create or edit software code & Yes & evaluation and analysis scripts; edits to training code under the authors' direction \\
Creation of artifacts & No & --- \\
Draft parts of a research paper & Yes & drafts of text passages, later revised by the authors \\
Transcribe recordings of research material & No (N/A) & --- \\
Summarize or analyse existing literature & Yes (limited) & summaries of the two closest related methods for the availability audit \\
Discover research topics or identify gaps & No & --- \\
Brainstorming & Yes & discussion of analysis options with the authors \\
Sourcing/searching for information & Yes & verifying availability, step counts, and settings of related methods \\
Edit a research paper to improve readability & Yes & condensing and copy-editing \\
Identify relevant literature & No & --- \\
Format references & No & --- \\
Suggest a structure for a research paper & Yes (limited) & placement of individual paragraphs and figures \\
Propose a title or keywords for a research paper & No & --- \\
\bottomrule
\end{tabular}
\end{center}

\noindent We have reviewed all AI-assisted work: all code was reviewed and tested by the authors,
every reported number was produced by the described pipelines on the stated data, and all
AI-drafted text was checked against the experiments and the cited sources. We take responsibility
for the final content of this work, including text, claims, and artifacts produced with the aid
of generative AI.

\subsection*{Ethics statement}
The subjective study (Sec.~\ref{sec:exp-setup}, Appendix~\ref{app:subjective}) involved $37$
observers rating compressed natural images against their originals; the task carries no
risk beyond ordinary screen viewing. Participants were informed of the study purpose, procedure, duration, and voluntary nature of participation before taking part, and provided informed consent electronically. Ratings are stored under random participant identifiers
without personal information.
The stimuli are drawn from the public Kodak and JPEG-AI test sets; the application-specific
experiments use the public CCPD, COCO, and LogoDet-3K benchmarks under their respective licenses. \flare{} preserves
source detail where a supplied field requests it; with a face or license-plate detector as the
field source this can retain identifying content at low rates, which is the intended benefit for
authorized applications but could also serve surveillance. The codec itself does not identify
anyone, and the same interface can add no fidelity beyond the floor in regions that should not be
preserved. The
authors declare no conflicts of interest.

\subsection*{Reproducibility statement}
The architecture, latent split, gating, scale transport, and auxiliary decoder are specified
layer by layer in Appendix~\ref{app:training}, together with the full training configuration
(data, losses, weights, schedules, and operating points) and the verified statement that the
delivered-image fidelity term is used only in pretraining. The field construction is given in
Appendix~\ref{app:field} with all constants, and the synthetic-field protocol in
Appendix~\ref{app:mechanism-protocol}. Every rate is measured from the real entropy-coded
bitstream under the accounting in Appendix~\ref{app:repro}, which also lists the baseline
checkpoints and settings and the availability audit for methods we could not run. The subjective
protocol, interface, observer set, and analysis are documented in Appendix~\ref{app:subjective},
and the attribution analysis with its per-image regression in Appendix~\ref{app:attribution}.
The public release contains the training and evaluation code, the field construction,
the real-bitstream coding pipeline, and the training configurations of every released model. The
implementation extends the public AEIC-ME code base~\citep{zhang2026aeic} (MIT license), from which the
transforms, context model, one-step decoder, and training loop are inherited; the
checkpoints of the five operating points are hosted separately with SHA-256 digests, and are linked
from the repository README (\url{https://github.com/JooyoungLeeETRI/FLaRE}). The code is released under the MIT
license; the SD-Turbo LoRA adapters are a derivative work of SD-Turbo and carry the Stability AI
Community License, as stated in the repository.

\subsection*{Acknowledgments}

This work was supported by an internal fund/grant of the Electronics and Telecommunications Research
Institute (ETRI) [26YC1100, Development of fundamental technology for next-generation media coding
and transmission standards].

\FloatBarrier
\newpage
\bibliography{refs}
\bibliographystyle{iclr2026_conference}

\appendix

\section{Architecture, Entropy Model, and Training}
\label{app:architecture}

\begin{figure}[t]
  \centering
  \includegraphics[width=\linewidth]{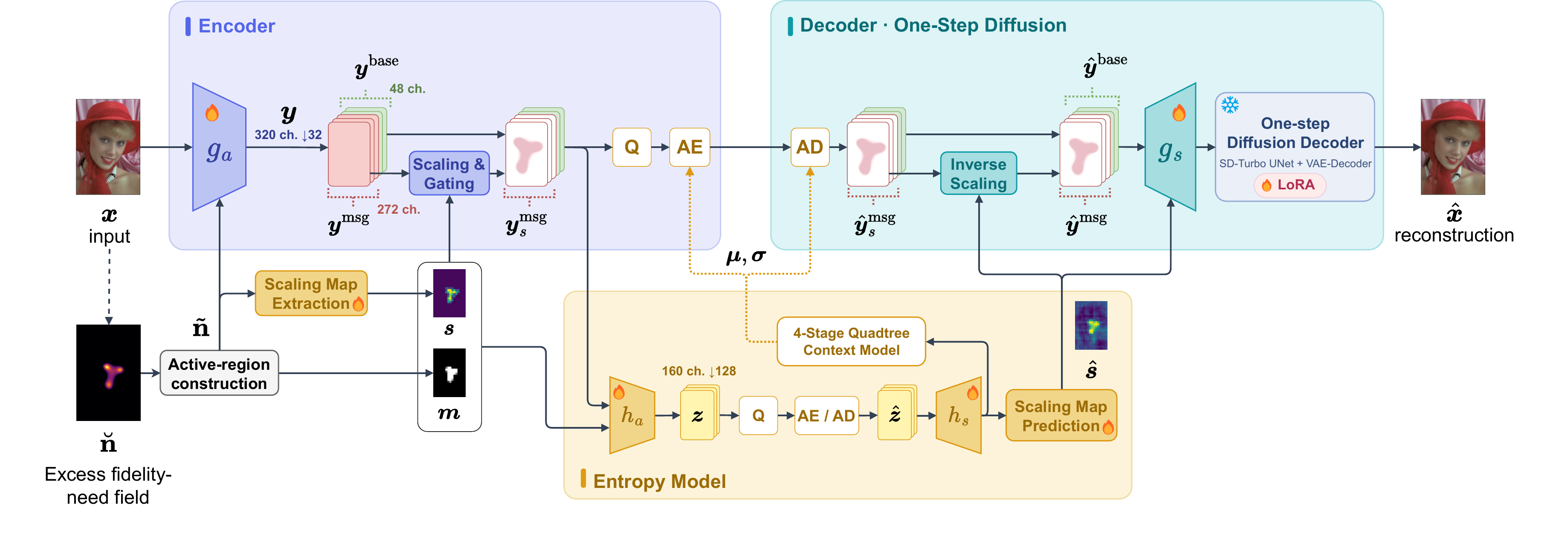}
  \caption{\textbf{\flare{} architecture overview.} \rev{The excess fidelity-need field
    $\breve{\mathfrak n}$ scales and gates the message latent, the base latent is coded unchanged,
    and the fixed one-step decoder renders the reconstruction. Flame and snowflake icons mark
    trained and frozen modules.}}
  \label{fig:architecture}
\end{figure}

\subsection{\flare{}-specific module specification}
\label{app:flare-modules}

This subsection specifies the \flare{} model evaluated throughout the experiments. We describe
only components introduced for \flare{}. The AEIC-ME analysis/synthesis transforms, quadtree context
model, hyperprior backbone, SD-Turbo denoiser, LoRA adaptation, and VAE renderer follow their cited
sources and are not repeated. Let $B$ denote batch size. For an input of spatial size $H\times W$, let
$h=H/32$ and $w=W/32$. Our implementation uses a 320-channel latent split into 48 base channels and 272
message channels, a scale-network width of 32, an auxiliary-decoder base width of 256,
\rev{average pooling to the latent grid at a fixed $\tau=10^{-3}$ for the training activation mask
and max pooling at the operating-point-dependent $\tau_q$ of
Eq.~\ref{eq:attention-operating-point} at inference (Table~\ref{tab:field-settings}),} and
128-pixel symmetric field padding. Let $\ell\in\{1,\ldots,5\}$ index the analysis-transform
layers, and let $\gamma_{\ell}$ and $\beta_{\ell}$ denote their FiLM scale and bias projections.

\begin{table}[htbp]
  \centering
  \scriptsize
  \setlength{\tabcolsep}{3pt}
    \caption{\flare{}-specific modules in our implementation. Parameter counts include biases. Counts for
  modified inherited modules report only the additional parameters relative to the AEIC-ME codec.
  The deployed additions total 866,248 parameters; the 7,758,764-parameter auxiliary decoder is
  discarded after training.}
  \label{tab:flare-components}
\begin{tabular}{@{}p{2.5cm}p{4.35cm}p{2.7cm}r p{1.1cm}@{}}
    \toprule
    \flare{} component & role & tensor interface & added params. & deployed \\
    \midrule
    Multi-scale field FiLM & conditions the analysis transform at five resolutions
      & $\breve{\mathfrak n}\rightarrow\{\gamma_{\ell},\beta_{\ell}\}_{\ell=1}^{5}$
      & 556,480 & yes \\
    Scale network $S$ & predicts a channelwise message scale on the latent grid
      & $B{\times}1{\times}H{\times}W\rightarrow B{\times}272{\times}h{\times}w$
      & 46,288 & yes \\
    Hyper-analysis extension & supplies scaled message content, scale, and gate state to the shared
      hyperprior & $B{\times}593{\times}h{\times}w$
      & 98,280 & yes \\
    Activation mask & zeroes the field and the coded message residual outside the active region
      (Eqs.~\ref{eq:active-region-field} and~\ref{eq:message-masking}) & field and message residuals & 0 & yes \\
    Scale-reconstruction head & reconstructs the message scale $\hat{\mathbf s}$ from the decoded hyperlatent
      & $B{\times}320{\times}h{\times}w\rightarrow B{\times}272{\times}h{\times}w$
      & 88,880 & yes \\
    Synthesis FiLM head & conditions the first synthesis feature on the reconstructed scale
      & $B{\times}272{\times}h{\times}w\rightarrow(\gamma,\beta)_{1024}$
      & 76,320 & yes \\
    Auxiliary decoder & produces the training-only auxiliary reconstruction
      & $B{\times}272{\times}h{\times}w\rightarrow B{\times}3{\times}H{\times}W$
      & 7,758,764 & no \\
    \bottomrule
  \end{tabular}

\end{table}

\noindent\textbf{Fidelity-need-conditioned analysis.}
The masked excess fidelity-need field $\widetilde{\mathfrak n}$ of Eq.~\ref{eq:active-region-field}
modulates the analysis transform after each of its five downsampling
stages. For the encoder feature $\mathbf h_{\ell}$ at the $\ell$th analysis-transform layer, the
corresponding head applies
\begin{equation}
  \mathbf h'_{\ell}
  =\mathbf h_{\ell}\odot\bigl(1+\gamma_{\ell}(\widetilde{\mathfrak n})\bigr)
   +\beta_{\ell}(\widetilde{\mathfrak n}).
  \label{eq:appendix-field-film}
\end{equation}
The final convolutions producing $\gamma_{\ell}$ and $\beta_{\ell}$ are initialized to zero, so all five heads
initially preserve the inherited encoder. Table~\ref{tab:flare-field-film} gives the exact heads.

\begin{table}[htbp]
  \centering
  \scriptsize
  \setlength{\tabcolsep}{4pt}
    \caption{Multi-scale FiLM heads in the \flare{} analysis transform. ``Resize'' denotes bilinear
  resizing of the single-channel field to the target feature resolution.}
  \label{tab:flare-field-film}
\begin{tabular}{@{}c p{3.55cm}p{3.7cm}c r@{}}
    \toprule
    scale & field projection & modulation heads & target feature & params. \\
    \midrule
    $H/2$  & $3{\times}3$ conv., stride 2, $1\!\rightarrow\!32$; GELU
      & two $3{\times}3$ convs., $32\!\rightarrow\!64$ & 64 ch. & 37,312 \\
    $H/4$  & resize; $3{\times}3$ conv., $1\!\rightarrow\!32$; GELU
      & two $3{\times}3$ convs., $32\!\rightarrow\!128$ & 128 ch. & 74,304 \\
    $H/8$  & resize; $3{\times}3$ conv., $1\!\rightarrow\!32$; GELU
      & two $3{\times}3$ convs., $32\!\rightarrow\!192$ & 192 ch. & 111,296 \\
    $H/16$ & resize; $3{\times}3$ conv., $1\!\rightarrow\!32$; GELU
      & two $3{\times}3$ convs., $32\!\rightarrow\!256$ & 256 ch. & 148,288 \\
    $H/32$ & resize; $3{\times}3$ conv., $1\!\rightarrow\!32$; GELU
      & two $3{\times}3$ convs., $32\!\rightarrow\!320$ & 320 ch. & 185,280 \\
    \bottomrule
  \end{tabular}

\end{table}

\noindent\textbf{Scale network and message gating.}
The activation mask $\mathbf m$ and masked field $\widetilde{\mathfrak n}$ are formed as in
Eq.~\ref{eq:active-region-field}; both the analysis transform and the scale network $S$ consume
$\widetilde{\mathfrak n}$. The scale network applies the sequence in
Table~\ref{tab:flare-scaling}. Symmetric padding supplies real field context at every boundary;
the four-cell crop corresponds to $128/32$ latent cells on each side.

\begin{table}[htbp]
  \centering
  \scriptsize
  \setlength{\tabcolsep}{4pt}
    \caption{Scale network $S$ used in our implementation. The five stride-2 convolutions directly
  aggregate the full-resolution field instead of first averaging it onto the latent grid.}
  \label{tab:flare-scaling}
\begin{tabular}{@{}c p{5.6cm}p{3.8cm}r@{}}
    \toprule
    stage & operator & output & params. \\
    \midrule
    input & symmetric (reflect) padding of 128 pixels on all four sides
      & $B{\times}1{\times}(H{+}256){\times}(W{+}256)$ & 0 \\
    1 & $3{\times}3$ conv., stride 2, pad 1, $1\!\rightarrow\!32$; GELU
      & $B{\times}32{\times}\frac{H+256}{2}{\times}\frac{W+256}{2}$ & 320 \\
    2--5 & four $3{\times}3$ convs., stride 2, pad 1, $32\!\rightarrow\!32$; GELU
      & $B{\times}32{\times}\frac{H+256}{32}{\times}\frac{W+256}{32}$ & 36,992 \\
    head & $1{\times}1$ conv., $32\!\rightarrow\!272$; softplus
      & $B{\times}272{\times}\frac{H+256}{32}{\times}\frac{W+256}{32}$ & 8,976 \\
    output & center-crop four latent cells per side
      & $\mathbf s\in\mathrm R_+^{B\times272\times h\times w}$ & 0 \\
    \bottomrule
  \end{tabular}

\end{table}

The hyper-analysis transform receives
$[\mathbf y^{\mathrm{base}},\mathbf y^{\mathrm{msg}}_{\mathrm{s}}\odot\mathbf m,
\mathbf s,\mathbf m]$, totaling $48+272+272+1=593$ channels. The same $\mathbf m$ masks the
entropy-coded message residual rather than its predicted mean (Eq.~\ref{eq:message-masking}), so
where $\mathbf m=0$ the coded message equals its predicted mean and its residual rate approaches
zero without suppressing the always-coded base group.

\begin{figure}[htbp]
  \centering
  \includegraphics[width=\linewidth]{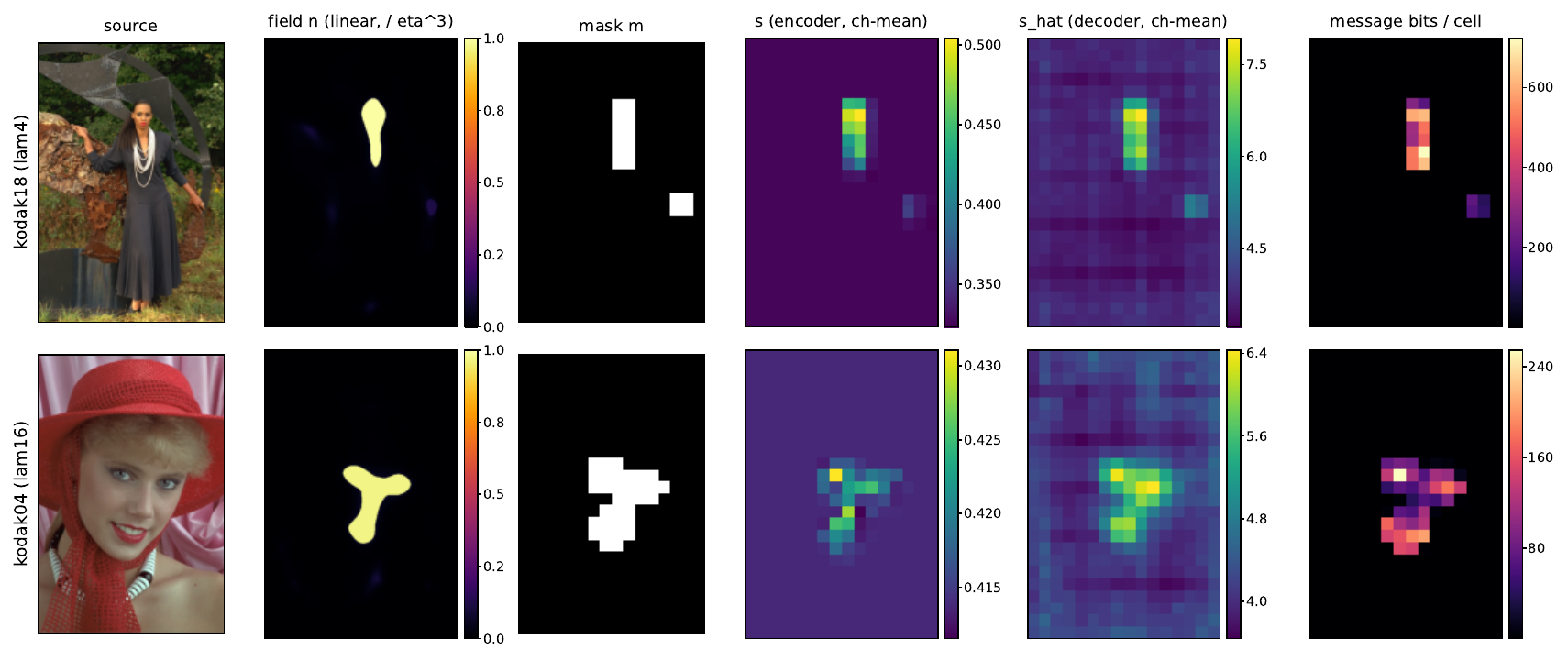}
  \caption{\textbf{Scale maps on two study images.} \rev{Columns: source; the excess
  fidelity-need field; the activation mask; the encoder-side scale map and its decoder-side
  estimate, averaged over the message channels; and message bits per latent cell. Colour scales are
  per panel.}}
  \label{fig:scale-maps}
\end{figure}

\noindent\textbf{Scale recovery and fixed decoding.}
The decoder never receives $\breve{\mathfrak n}$. Instead, the shared hyperprior reconstructs an
scale field from the decoded hyperlatent, de-scales the message representation, and uses the
same field to modulate the first feature of the inherited synthesis transform. The exact additions
are listed in Table~\ref{tab:flare-scale-transport}. Fig.~\ref{fig:scale-maps} visualizes, for two
study images, the field, the activation mask, the encoder-side scale map $\mathbf s$, the
decoder-side estimate $\hat{\mathbf s}$ recovered from the hyperlatent, and the message bits per
latent cell. $\hat{\mathbf s}$ follows the spatial pattern of $\mathbf s$ but differs from it in
absolute scale: the training objective constrains only the reconstruction, not the agreement of the
two maps, so the optimization does not force them onto a common scale, and the synthesis transform
is trained against $\hat{\mathbf s}$ as recovered. This has no effect on the rate: the coded
message symbols are formed on the encoder side from $\mathbf s\odot\mathbf y^{\mathrm{msg}}$, so
$\mathbf s$ alone sets the effective quantization step and hence the message bits, which are
confined to the active cells.

\begin{table}[htbp]
  \centering
  \scriptsize
  \setlength{\tabcolsep}{3pt}
    \caption{Scale transport through the shared hyperprior and the fixed synthesis
  transform. The last FiLM convolution is zero-initialized, preserving the inherited decoder at
  initialization. The reconstructed $\hat{\mathbf s}$ is an internal decoded feature, not a
  transmitted spatial map.}
  \label{tab:flare-scale-transport}
\begin{tabular}{@{}p{2.35cm}p{6.3cm}p{2.6cm}r@{}}
    \toprule
    operation & exact structure & output & added params. \\
    \midrule
    Hyper-analysis input & concatenate
      $[\mathbf y^{\mathrm{base}},\mathbf y^{\mathrm{msg}}_{\mathrm{s}}\odot\mathbf m,
      \mathbf s,\mathbf m]$; expand the inherited first $3{\times}3$ conv. from 320 to 593 inputs
      & $B{\times}593{\times}h{\times}w$ & 98,280 \\
    Scale-reconstruction head & $1{\times}1$ conv. $320\!\rightarrow\!32$; GELU;
      $3{\times}3$ conv. $32\!\rightarrow\!272$; exponential
      & $\hat{\mathbf s}\in\mathrm R_+^{B\times272\times h\times w}$ & 88,880 \\
    Message recovery &
      $\hat{\mathbf y}^{\mathrm{msg}}=\hat{\mathbf y}^{\mathrm{msg}}_{\mathrm{s}}/
      \max(\hat{\mathbf s},10^{-3})$
      & $B{\times}272{\times}h{\times}w$ & 0 \\
    Synthesis FiLM & $1{\times}1$ conv. $272\!\rightarrow\!32$; GELU;
      $1{\times}1$ conv. $32\!\rightarrow\!2048$; split into
      $(\delta\gamma,\beta)$ of 1024 channels each; apply
      $\mathbf f'_0=(1+\delta\gamma)\odot\mathbf f_0+\beta$
      & $B{\times}1024{\times}h{\times}w$ & 76,320 \\
    \bottomrule
  \end{tabular}

\end{table}

\clearpage

\noindent\textbf{Training-only auxiliary decoder.}
The auxiliary decoder receives the post-quantization, de-scaled message group
$\hat{\mathbf y}^{\mathrm{msg}}$. Its input is not hard-masked; spatial selectivity is imposed by the
field-weighted reconstruction objective in Eq.~\ref{eq:aux-excess-loss}. Its output
uses a final $\tanh$ and lies in $[-1,1]$. Table~\ref{tab:flare-aux-decoder} gives the complete
sequence. Adapter, StarBlock, and Upsample are inherited AEIC-ME blocks~\citep{zhang2026aeic}; we
report their placement and channel dimensions without reproducing their internal definitions.

\begin{table}[htbp]
  \centering
  \scriptsize
  \setlength{\tabcolsep}{4pt}
    \caption{Complete training-only auxiliary decoder used in our experiments. Each Upsample is the inherited
  $3{\times}3$ convolution followed by $2\times$ PixelShuffle. The module has 7,758,764 parameters
  and is absent from the deployed codec.}
  \label{tab:flare-aux-decoder}
\begin{tabular}{@{}c p{4.7cm}p{4.2cm}r@{}}
    \toprule
    stage & operator & output & params. \\
    \midrule
    0 & input message latent & $B{\times}272{\times}h{\times}w$ & 0 \\
    1 & Adapter $272\!\rightarrow\!256$ & $B{\times}256{\times}h{\times}w$ & 216,664 \\
    2 & StarBlock$(256)\times2$ & $B{\times}256{\times}h{\times}w$ & 792,192 \\
    3 & Upsample $256\!\rightarrow\!256$ & $B{\times}256{\times}2h{\times}2w$ & 2,360,320 \\
    4 & StarBlock$(256)\times2$ & $B{\times}256{\times}2h{\times}2w$ & 792,192 \\
    5 & Upsample $256\!\rightarrow\!192$ & $B{\times}192{\times}4h{\times}4w$ & 1,770,240 \\
    6 & StarBlock$(192)\times2$ & $B{\times}192{\times}4h{\times}4w$ & 446,688 \\
    7 & Upsample $192\!\rightarrow\!128$ & $B{\times}128{\times}8h{\times}8w$ & 885,248 \\
    8 & StarBlock$(128)$ & $B{\times}128{\times}8h{\times}8w$ & 99,744 \\
    9 & Upsample $128\!\rightarrow\!64$ & $B{\times}64{\times}16h{\times}16w$ & 295,168 \\
    10 & StarBlock$(64)$ & $B{\times}64{\times}16h{\times}16w$ & 25,296 \\
    11 & Upsample $64\!\rightarrow\!32$ & $B{\times}32{\times}32h{\times}32w$ & 73,856 \\
    12 & Adapter $32\!\rightarrow\!3$; $\tanh$ & $B{\times}3{\times}H{\times}W$ & 1,156 \\
    \bottomrule
  \end{tabular}

\end{table}

\subsection{Latent occupancy and channel split}
\label{app:channels}

The 48/272 split in Sec.~\ref{sec:latent-roles} is based on the occupancy of the released,
unmodified AEIC-ME realism codec~\citep{zhang2026aeic}. Before adding the fidelity-need input, scaling network, or
message objective, we encode Kodak~\citep{kodak} and sum the Gaussian entropy model's
$-\log_{2}$ likelihood over spatial locations to measure the mean rate of each latent channel.

\begin{table}[h]
  \centering
  \small
    \caption{Per-channel latent occupancy of the unmodified AEIC-ME realism codec on Kodak. Only
  18--25 of 320 channels carry $99\%$ of the latent rate at the evaluated operating points, and the
  48 highest-rate channels carry at least $99.9\%$.}
  \label{tab:channels}
\begin{tabular}{lcccc}
    \toprule
    base point & latent rate (bpp) & channels for $99\%$ & top-48 share & near-inactive \\
    \midrule
    $\lambda2$  & $0.032$ & $25$ & $100.0\%$ & $295/320\ (92\%)$ \\
    $\lambda8$  & $0.014$ & $24$ & $100.0\%$ & $296/320\ (92\%)$ \\
    $\lambda16$ & $0.007$ & $23$ & $100.0\%$ & $297/320\ (93\%)$ \\
    $\lambda32$ & $0.003$ & $18$ & $\phantom{0}99.9\%$ & $302/320\ (94\%)$ \\
    \bottomrule
  \end{tabular}

\end{table}

\begin{figure}[t]
  \centering
  \includegraphics[width=\linewidth]{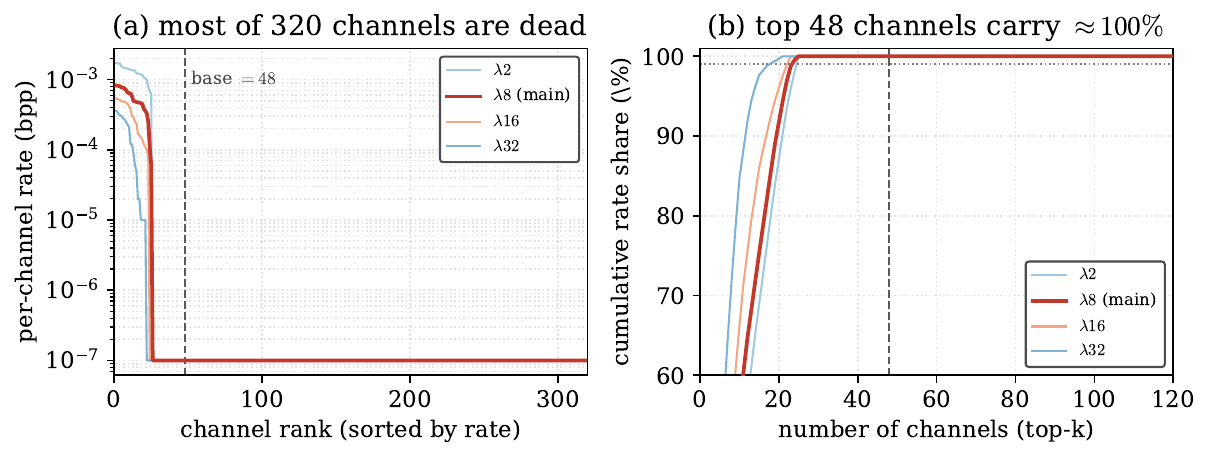}
  \caption{\textbf{Latent occupancy of the unmodified realism codec.}
  \textbf{(a)} Sorted per-channel rate on Kodak: the rate collapses after approximately 25 channels,
  well before the 48-channel base allocation (dashed). \textbf{(b)} Cumulative rate share: the
  48 highest-rate channels account for at least $99.9\%$ at every operating point.}
  \label{fig:channels}
\end{figure}

Fig.~\ref{fig:channels} shows the same result as sorted per-channel rates and cumulative rate
shares. Between 295 and 302 channels are near-inactive across the four operating points, so assigning
48 channels to the base role leaves substantial margin over the observed occupancy while
providing 272 dimensions for the message role. This diagnostic determines only the group sizes;
\flare{} jointly learns the two roles rather than freezing a subset of base-codec channels.
\rev{The partition fixes the index ranges, not their contents: which channel carries what is
learned, and both groups are trained together from the start, so no channel of the released codec
is copied or frozen. Nor is the claim that AEIC-ME's representation is redundant. It is that
most of its channels carry no rate at these operating points, so the message group can be placed
there without taking capacity away from the floor.}

\rev{\noindent\textbf{At scale.} Table~\ref{tab:channel-occupancy-sets} repeats the measurement on
DIV2K validation and CLIC 2020 test and on the union of the three sets. The counts barely move:
$18$--$25$ channels carry $99\%$ of the rate, and at most $28$ of $320$ channels ever change their
quantized value, the rest being constant over every observed component. Because the union is no
larger than the per-set counts, the active channels are the same ones on all three sets.}

\begin{table}[htbp]
  \centering\small\color{black}
  \caption{Latent occupancy of the unmodified AEIC-ME codec beyond Kodak. \emph{Top:} channels
  holding $99\%$ of the latent rate when channels are ordered by rate. \emph{Bottom:} channels whose
  quantized value changes at least once; the remaining $320$ are constant on every observed
  component, a component being one integer symbol per channel and $32\times32$-pixel latent position
  ($1.51\times10^{6}$ components per channel in the union).}
  \label{tab:channel-occupancy-sets}
  \begin{tabular}{lcccc}
    \toprule
    Operating point & Kodak ($24$) & DIV2K ($100$) & CLIC ($428$) & Union ($552$) \\
    \midrule
    \multicolumn{5}{l}{\textit{Channels for $99\%$ of the rate}}\\
    $\lambda32$ & 18 & 18 & 19 & 19 \\
    $\lambda16$ & 23 & 22 & 22 & 22 \\
    $\lambda8$  & 24 & 24 & 23 & 23 \\
    $\lambda4$  & 25 & 25 & 25 & 25 \\
    $\lambda2$  & 25 & 25 & 25 & 25 \\
    \midrule
    \multicolumn{5}{l}{\textit{Active channels (of $320$)}}\\
    $\lambda32$ & 22 & 24 & 25 & 25 \\
    $\lambda16$ & 23 & 25 & 25 & 25 \\
    $\lambda8$  & 25 & 25 & 25 & 25 \\
    $\lambda4$  & 25 & 25 & 26 & 26 \\
    $\lambda2$  & 25 & 25 & 28 & 28 \\
    \bottomrule
  \end{tabular}
\end{table}

\rev{\noindent\textbf{Whether $48$ channels suffice.} The occupancy measurement sizes the groups;
whether the size is enough is settled by the floor itself. With the field set to zero only the base
group is coded, and that operating point is compared against AEIC-ME at the same rate in
Table~\ref{tab:floor-vs-baselines} and along the open-marker curves of Fig.~\ref{fig:ybase-d0}. Over
the matched rates the zero-excess floor is ahead on PSNR by $0.27$--$0.81$\,dB on the three sets,
while LPIPS and DISTS differ by at most $0.009$ in either direction --- slightly behind on Kodak,
slightly ahead on CLIC 2020 and DIV2K, where per-image matching gives bootstrap $95\%$ intervals of
$\pm0.01$ or less.}

\subsection{Training configuration}
\label{app:training}

\noindent\textbf{Data and fields.} Pretraining uses the training corpus of
AEIC-ME~\citep{zhang2026aeic}: the 2K-resolution sets Flickr2K~\citep{lim2017edsr}, DIV2K~\citep{agustsson2017div2k} (train), and
CLIC~\citep{clic2020} (2020 train and validation, 2021 test), $4{,}119$ images after discarding those smaller than $512$ pixels on
either side, plus the first $10{,}000$ images of LSDIR~\citep{li2023lsdir}, for $14{,}119$ images in total. All
fine-tuning stages use the $4{,}119$-image 2K set only. Every training image is paired with a
precomputed DeepGaze~MSDB attention map (long edge $1024$ pixels, stored at 8-bit precision).
Training samples are $512\times512$ random crops with random horizontal and vertical flips applied
jointly to the image and its map; a crop is redrawn up to eight times until at least $0.5\%$ of its
pixels have attention above $0.5$, and the map passes through a smoothstep gate that zeroes values
below $0.1$ and leaves values above $0.3$ unchanged. On $60\%$ of steps the excess fidelity-need field is a synthetic field (random blocks
and shapes with random strength); on the remaining $40\%$ it is a dilated DeepGaze field. The
allocation mechanism therefore sees both structured and attention-derived inputs and is not tied to
a single field generator. Sec.~\ref{sec:field-design} and Appendix~\ref{app:field} describe the
inference-time field construction.

\noindent\textbf{Initialization.} The analysis transform and the auxiliary decoder are initialized
from a dense-supervised stage that involves no diffusion decoder: a gained variable-rate
autoencoder~\citep{cui2021gained} with the same 48/272 channel split is trained for $1$M steps on
$256\times256$ crops of the same corpus (batch size $128$ on two GPUs) with an MSE objective, the
auxiliary decoder reconstructing the image from the quantized latent. This choice matches the
mechanism of \flare{}: the field-driven scaling of the message latent sets the effective quantization
step size of its elements, and a gained autoencoder likewise controls rate by rescaling the
representation before quantization, so its analysis transform is already trained to produce a
latent whose step size, not its structure, varies with the rate. Only its analysis transform
and auxiliary decoder are transferred; its gain vectors and entropy model are discarded, and the
synthesis transform, hyperprior, context model, scale network, and all field-related heads start
from their own initialization, with the SD-Turbo denoiser and VAE renderer from their public
weights. All pretrained variants used in the ablations (Appendices~\ref{app:aux-ablation}
and~\ref{app:split-optim}) share this initialization.

\noindent\textbf{Stages and operating points.} The codec is then pretrained for $370$k steps
(batch size $8$, no discriminator) and adversarially fine-tuned (batch size $32$). The base
operating point $\lambda_{\mathrm{rate}}=8$ is fine-tuned from the pretrained codec for $50$k steps;
each remaining operating point is warm-started from the preceding one and fine-tuned for a further
$20$k steps, changing only $\lambda_{\mathrm{rate}}$
($8\!\rightarrow\!16\!\rightarrow\!32$ and $8\!\rightarrow\!4\!\rightarrow\!2$). All five operating
points share the recipe below.

\noindent\textbf{Objective.} Let $R^{\mathrm{base}}$, $R^{\mathrm{z}}$, and $R^{\mathrm{msg}}$
denote the per-sample rates of the base latent, hyperlatent, and scaled message latent. The
fine-tuning loss is
\begin{equation}
  \lambda_{\mathrm{rate}}\bigl(R^{\mathrm{base}}+R^{\mathrm{z}}\bigr)
  +2\,\ell_2+1\,\mathrm{DISTS}+0.1\,\mathrm{CLIP}+0.1\,\mathcal L_{\mathrm{adv}}
  \;+\;R^{\mathrm{msg}}+A\,\mathrm{MSE}_{\mathrm{aux}},
  \qquad A=0.03\cdot255^{2},
  \label{eq:training-loss}
\end{equation}
where $\mathrm{CLIP}$ is the CLIP-feature loss~\citep{radford2021clip} inherited from AEIC-ME and
$\mathrm{MSE}_{\mathrm{aux}}$ is the field-weighted auxiliary-decoder error of
Eq.~\ref{eq:aux-excess-loss}; crops whose active field fraction is below $0.5\%$ are excluded from
this term. The first group of terms realizes the baseline realism-codec block and the last two the
excess-fidelity block of Eq.~\ref{eq:implemented-objective}. Note that $\lambda_{\mathrm{rate}}$
scales only the floor rate: operating points move the floor, whereas the message rate--distortion
trade-off is fixed and the rate spent in requested regions is set by the field magnitude.
Eq.~\ref{eq:objective} uses a single multiplier because it describes one operating point. Across
operating points we deliberately hold the weight of $R^{\mathrm{msg}}$ relative to
$\mathrm{MSE}_{\mathrm{aux}}$ fixed so that a given field value requests the same additional
fidelity at every operating point, which is what makes the field a rate-independent control; the
operating points thus trace a two-parameter family ($\lambda^{\mathrm{floor}}$ varied, $\lambda^{\mathrm{excess}}$
fixed) rather than a single-$\lambda$ curve, and the price of a message bit relative to a base bit
changes by $16\times$ from $\lambda_{\mathrm{rate}}=2$ to $32$ by design.
Pretraining uses the same objective without the adversarial term and with LPIPS in place of DISTS.

\noindent\textbf{Delivered-image fidelity term used only in pretraining.} Pretraining additionally
includes a field-weighted squared error on the delivered reconstruction,
$0.01\cdot255^{2}\cdot\frac{1}{|\Omega|}\sum_{u}\breve{\mathfrak n}(u)\,\|\hat{\mathbf x}(u)-\mathbf x(u)\|_2^2$,
as an initial optimization aid that lets the message group influence the output early in training. Its
weight is zero throughout adversarial fine-tuning, so no field-weighted regression on the delivered
image is present in the final training stage of any released operating point; the excess-fidelity
supervision of the released models comes only from the auxiliary decoder
(Sec.~\ref{sec:aux-decoder}).

\noindent\textbf{Optimization.} We use Adam with gradient clipping at $0.1$ on four GPUs.
Pretraining uses a learning rate of $10^{-4}$, reduced to $5\times10^{-5}$ for the final $20$k
steps. Fine-tuning uses $5\times10^{-5}$ for the codec and $2\times10^{-5}$ for the discriminator,
decayed stepwise within each operating point to $10^{-6}$ ($\lambda_{\mathrm{rate}}=8$) or
$5\times10^{-6}$ (all others). \rev{Every forward pass pads the field symmetrically by $128$ pixels before the scale network and
applies an activation mask to the field, but the mask is not built the same way in the two phases:
Table~\ref{tab:field-settings} lists both. Every number reported in this paper is measured with the
inference setting, which is what the released inference code runs.}

\begin{table}[htbp]
  \centering\small\color{black}
  \caption{How the activation mask of Eq.~\ref{eq:active-region-field} is built in the two phases.}
  \label{tab:field-settings}
  \begin{tabular}{lcc}
    \toprule
    & Training & Inference \\
    \midrule
    Pooling to the latent grid & average & max \\
    Activation threshold & $10^{-3}$ & $\tau_q$ (Eq.~\ref{eq:attention-operating-point}) \\
    Mask applied to the analysis input & no & yes \\
    \bottomrule
  \end{tabular}
\end{table}

\section{Perceptual Fidelity-Need Construction and Lift Analysis}
\label{app:field}

\subsection{Attention-map preprocessing and field construction}
\label{app:attention-preprocessing}

\noindent\textbf{DeepGaze output and corpus calibration.}
DeepGaze~MSDB~\citep{kummerer2025msdb} is run in its generalization mode
(\texttt{dataset=None}) with the MIT1003 center bias~\citep{judd2009mit1003}. Our fixed inference
configuration uses 15 pixels per degree and resizes the input long side to $1024$ pixels, with both
dimensions rounded to multiples of 16. Exponentiating the returned log-density gives
$p_i^{\mathrm{DG}}$ on the prediction grid $V_i$, which is bilinearly resized to the coded image
resolution as $p_i$. Our preprocessing then calibrates its magnitude across images. Rather than
applying per-image min--max normalization, which
would assign the same unit peak to both strongly concentrated and diffuse predictions, we use the
fixed maximum $A_{\max}=5.6736\times10^{-4}$ measured over the $14{,}119$-image training corpus
under the same inference configuration:
\begin{equation}
  \mathfrak a_i^{(0)}(u)
  = \operatorname{clip}\!\left(\frac{p_i(u)}{A_{\max}},0,1\right).
  \label{eq:attention-corpus-calibration}
\end{equation}

\noindent\textbf{Concentration modulation and peak safeguard.}
We summarize the spatial concentration of the prediction by its effective-support fraction: with
$p_i^{\mathrm{DG}}$ normalized to unit sum over the grid $V_i$, the participation ratio
$1/\sum_u p_i^{\mathrm{DG}}(u)^2$ divided by $|V_i|$,
\begin{equation}
  D_i=\Bigl(|V_i|\sum_{u\in V_i}p_i^{\mathrm{DG}}(u)^2\Bigr)^{-1}\in(0,1], \qquad
  \kappa_i=\operatorname{clip}\!\left[\left(\frac{\bar D}{D_i}\right)^2,0.25,4\right],
  \label{eq:attention-concentration}
\end{equation}
where $\bar D=0.099562$ is the training-corpus geometric mean; $D_i=1$ for a uniform map and
small for a concentrated one. Thus concentrated predictions are amplified and diffuse predictions
are attenuated. We index the operating points from the low-rate
model ($q=0$ for $\lambda_{\mathrm{rate}}=16$, incrementing $q$ whenever $\lambda_{\mathrm{rate}}$
is halved) and set
\begin{equation}
  \eta_q=\eta_{\mathrm{base}}\Gamma^q, \qquad
  \tau_q=\eta_q^3S_q,
  \label{eq:attention-operating-point}
\end{equation}
with $\eta_{\mathrm{base}}=0.205$ and $\Gamma=1.725$. Here $S_q$ is the selection level in the
normalized attention domain rather than a second field-magnitude parameter; it decreases slowly
with the operating point ($0.1162$ at $q=0$ to $0.1002$ at $q=2$) so that, when fewer bits are
available, the excess is concentrated on fewer latent cells, and the support widens slightly as
the rate budget grows. Because $S_q$ enters the peak safeguard, the component completion, and
the top-1 floor below, the processed map $\breve{\mathfrak a}_i$ itself differs slightly between
operating points, not only its magnitude $\eta_q^{3}$. Let $r_i$ be the
largest latent-cell maximum in
$\mathfrak a_i^{(0)}$. Multiple sharp peaks can produce a large $D_i$ and excessive attenuation, so
for $r_i\geq0.075$ we apply the peak safeguard
\begin{equation}
  \kappa_i \leftarrow \max\!\left(\kappa_i,\frac{S_q}{0.5r_i}\right).
  \label{eq:attention-peak-safeguard}
\end{equation}
This limits the effective selection level to one half of the image's own peak. The modulated map is
$\mathfrak a_i^{(1)}=\operatorname{clip}(\kappa_i\mathfrak a_i^{(0)},0,1)$.

\begin{figure}[t]
  \centering
  \includegraphics[width=\linewidth]{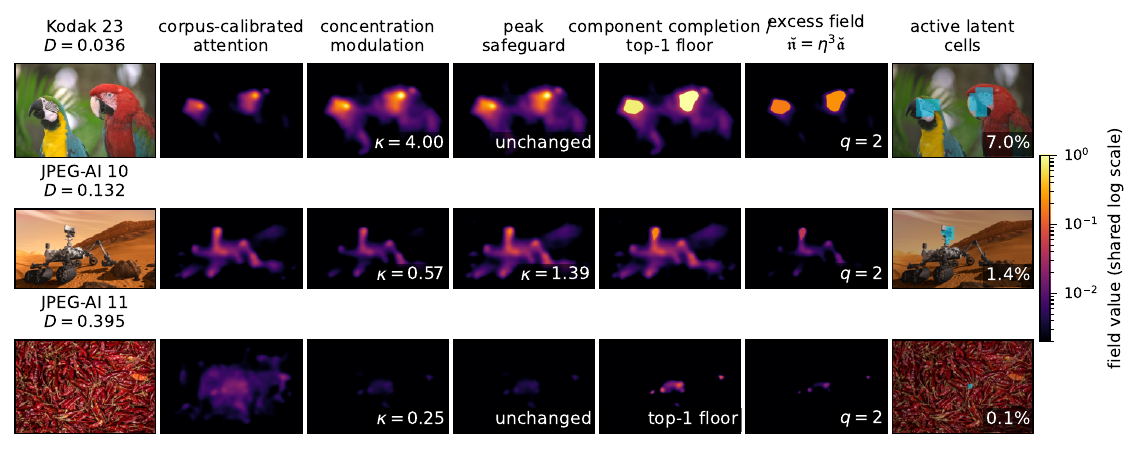}
  \caption{\textbf{Attention-map preprocessing used for the subjective-study stimuli.}
  \rev{Columns follow the stages of Appendix~\ref{app:attention-preprocessing}, ending in the
  excess fidelity-need field and its active latent cells (cyan). The rows are a concentrated, a
  multi-peak, and a diffuse prediction.}}
  \label{fig:attention-preprocessing}
\end{figure}

\noindent\textbf{Component completion and nonempty support.}
Thresholding a smooth attention peak can select only part of a coherent region. We therefore form
8-connected components of $\{u:\mathfrak a_i^{(1)}(u)\geq0.5S_q\}$. A component is filled with
its maximum value if it contains a seed at or above $S_q$ and covers at most $35\%$ of the image;
the area constraint prevents diffuse low-contrast components from flooding the field. This is an
intensity-based connected-component operation and uses no semantic detector or annotation. If
max-pooling the result would leave every latent cell inactive, we sharpen and rescale the map as
$\breve{\mathfrak n}\leftarrow\operatorname{clip}\bigl[1.02\,\tau_q\,(\breve{\mathfrak n}/p_{\max})^{e},0,1\bigr]$
with $e=\operatorname{clip}[\ln 1.02/\ln(p_{\max}/p_{2}),1,40]$, where $p_{\max}$ and $p_{2}$ are the
largest and second-largest max-pooled cell values, so that exactly the strongest latent cell crosses
the threshold. \rev{This construction is used at inference only.}
Fig.~\ref{fig:attention-preprocessing} shows the complete procedure on three study images.

\noindent\textbf{Excess field and subjective-study operating points.}
Writing the processed attention map as $\breve{\mathfrak a}_i$, the codec input is
$\breve{\mathfrak n}_i=\eta_q^3\breve{\mathfrak a}_i$. We pad this field symmetrically, consistently
with the coded image, and max-pool it to the latent grid. The activation mask of
Eq.~\ref{eq:active-region-field} retains a latent cell when its pooled value is at least $\tau_q$;
the same pooled field drives the message gate. Although the message gate is implemented as a soft
ramp, the shared activation mask makes it zero outside the retained cells and saturated inside them
for these inference runs. Table~%
\ref{tab:attention-field-settings} reports the two configurations used to generate the final
subjective stimuli. The parameters were fixed before the study and applied to all 40 images without
per-sample tuning or manual intervention.

\begin{table}[t]
  \centering
  \small
  \caption{Attention-derived field settings used in the subjective study. Active support is the
  test-set mean fraction of the image covered by selected latent cells.}
  \label{tab:attention-field-settings}
  \begin{tabular}{lcccc}
    \toprule
    Point & $\lambda_{\mathrm{rate}}$ & $q$ & $S_q$ & Active support \\
    \midrule
    Low  & $16$ & $0$ & $0.1162$ & $3.953\%$ \\
    High & $4$  & $2$ & $0.1002$ & $4.330\%$ \\
    \bottomrule
  \end{tabular}
\end{table}

\subsection{Attention--information lift protocol}
\label{app:p2details}

We use all 1,003 natural images and their measured human fixation maps from
MIT1003~\citep{judd2009mit1003}. Connected components in each binary fixation map are represented by
their centroids. Representative information-bearing regions are detected independently of the
compression model: InsightFace supplies face boxes and five facial landmarks, EasyOCR supplies text
boxes at confidence at least $0.6$, and YOLOv8-OIV7 supplies animal and general-object boxes. Each
facial landmark is expanded to a disk whose radius is $6\%$ of the corresponding face size, and
object boxes covering more than half the image are excluded. The complement of the union of the
face, text, landmark, and general-object masks defines background.

For a content class $c$, its fixation share is the fraction of all fixation points that fall inside
its mask, and its area prevalence is the fraction of image pixels covered by that mask, pooled over
the dataset. We report enrichment lift as the ratio of fixation share to area prevalence, equivalent
to comparison with uniformly sampled image locations. The measured lifts are $9.16\times$ for
faces, $17.63\times$ for facial landmarks, $7.47\times$ for text, and $2.82\times$ for animals;
background is depleted to $0.59\times$. These detector-defined categories are representative rather
than exhaustive, so the analysis supports enrichment of human attention on information-bearing
content but does not measure coverage of every content type or claim that attention and information
importance are equivalent.

\section{Subjective Study and Additional Perceptual Results}
\label{app:subjective}
The stimulus set consists of $40$ images: $24$ from the conventional Kodak
benchmark~\citep{kodak} and $16$ from the modern JPEG-AI test set~\citep{jpegai_ctc}, the latter
resized so that the longer side is $1024$\,px (bicubic, downscaling only). Each image is coded by
three methods---ours, OneDC, and AEIC-ME---at two operating points, giving $3\times2\times40=240$
stimuli. The operating points are chosen so that the three methods sit at comparable rate: $\approx\!0.016$\,bpp for the lower setting ($0.0156$--$0.0173$\,bpp across the three methods) and $\approx\!0.036$\,bpp for the higher one ($0.0341$--$0.0376$\,bpp). Rates are totals over the $40$-image set divided by its total pixel count, including the real entropy-coded payload and required color-correction statistics; ours lies between the two baselines at both points.

We assess perceived quality with a Double-Stimulus Impairment Scale (DSIS)
test following ITU-R BT.500~\citep{itu_bt500} and ITU-T P.910~\citep{itu_p910}. On each trial the
original image and one reconstruction are shown side by side (the original on a fixed side and
explicitly labeled as the reference), and the participant rates the reconstruction on the standard
five-grade impairment scale ($5$: imperceptible, \dots, $1$: very annoying), presented in the
participants' native language. $37$ observers (researchers and graduate students in image and
audio processing; no screening or exclusion was applied) each rated all $240$ stimuli in a single
self-paced session; this fully crossed design yields one rating per observer and stimulus. Trial
order was randomized independently for every participant from a per-participant seed. Before the
scored trials participants were shown the five-grade scale with its verbal labels and the response
controls. No practice trials were administered, by design: practice stimuli showing, e.g., a
strongly distorted face or text would have cued observers to inspect such regions, biasing where
they attend during the scored trials.

The test was delivered in the browser and run on each participant's own
display. To exclude resampling artifacts each stimulus is rendered at native resolution, with
browser zoom disabled and continuously monitored, a minimum display resolution of $2560\times1600$
\emph{physical} pixels, and full-screen presentation; participants whose display did not satisfy
these constraints were blocked from starting, and the pair is verified to fit on screen before each
trial is timed. Because the design is within-subject and each impairment judgment is made against
the reference displayed on the \emph{same} screen, per-display differences in calibration,
luminance, and ambient conditions act identically on the reference and the reconstruction and
therefore contribute noise rather than bias to the between-method comparison.

\begin{figure}[t]
  \centering
  \includegraphics[width=\linewidth]{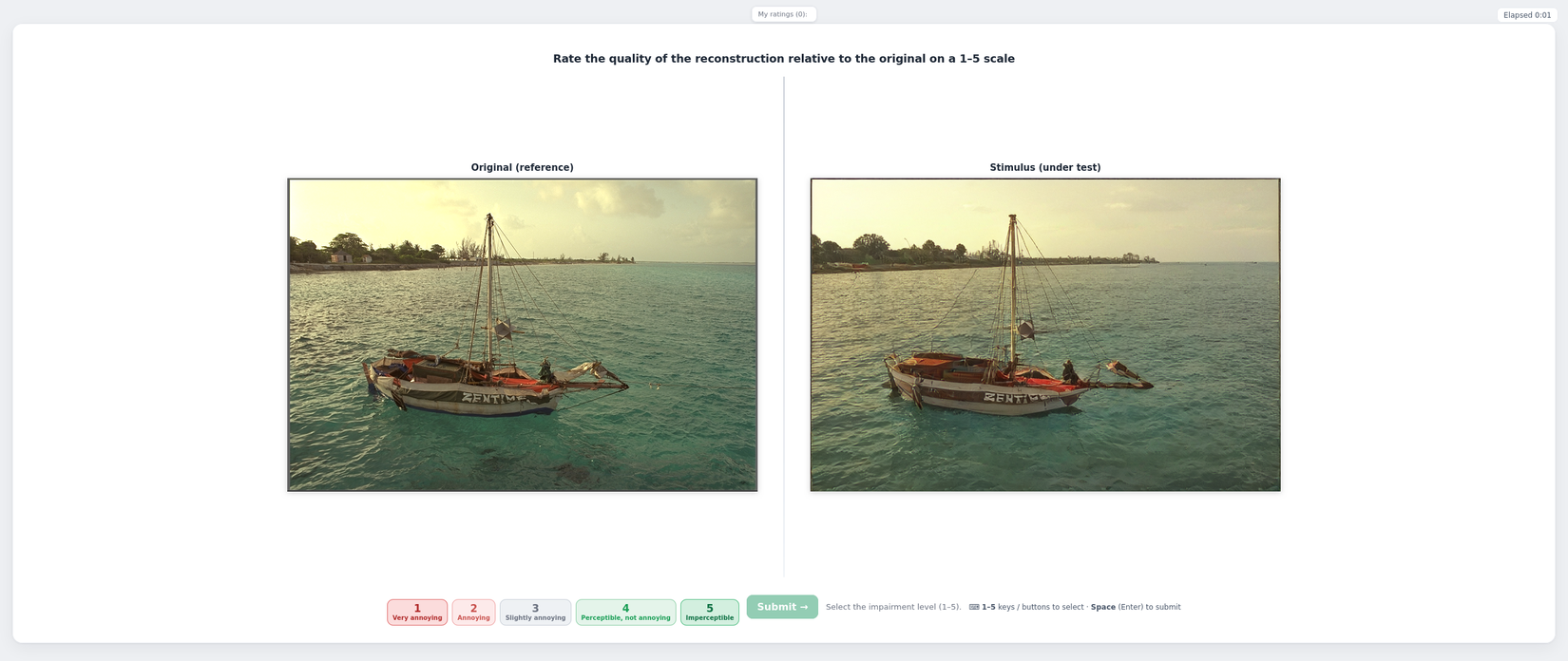}
  \caption{\textbf{DSIS rating screen used in the subjective study} Left: reference; right: reconstruction under test; bottom:
  the five-grade impairment scale and submit control.}
  \label{fig:dsis-screenshot}
\end{figure}

\noindent\textbf{Test interface.} Fig.~\ref{fig:dsis-screenshot} shows the rating screen. The
reference is displayed on the left and the reconstruction on the right at native resolution, the
five-grade impairment scale is selected by button or number key and confirmed with the space
bar, and a strip at the top lists the ratings given so far. The interface was presented to
participants in their native language; the labels are shown here in English.

\begin{figure}[p]
  \centering
  \includegraphics[width=\textwidth,height=0.92\textheight,keepaspectratio]{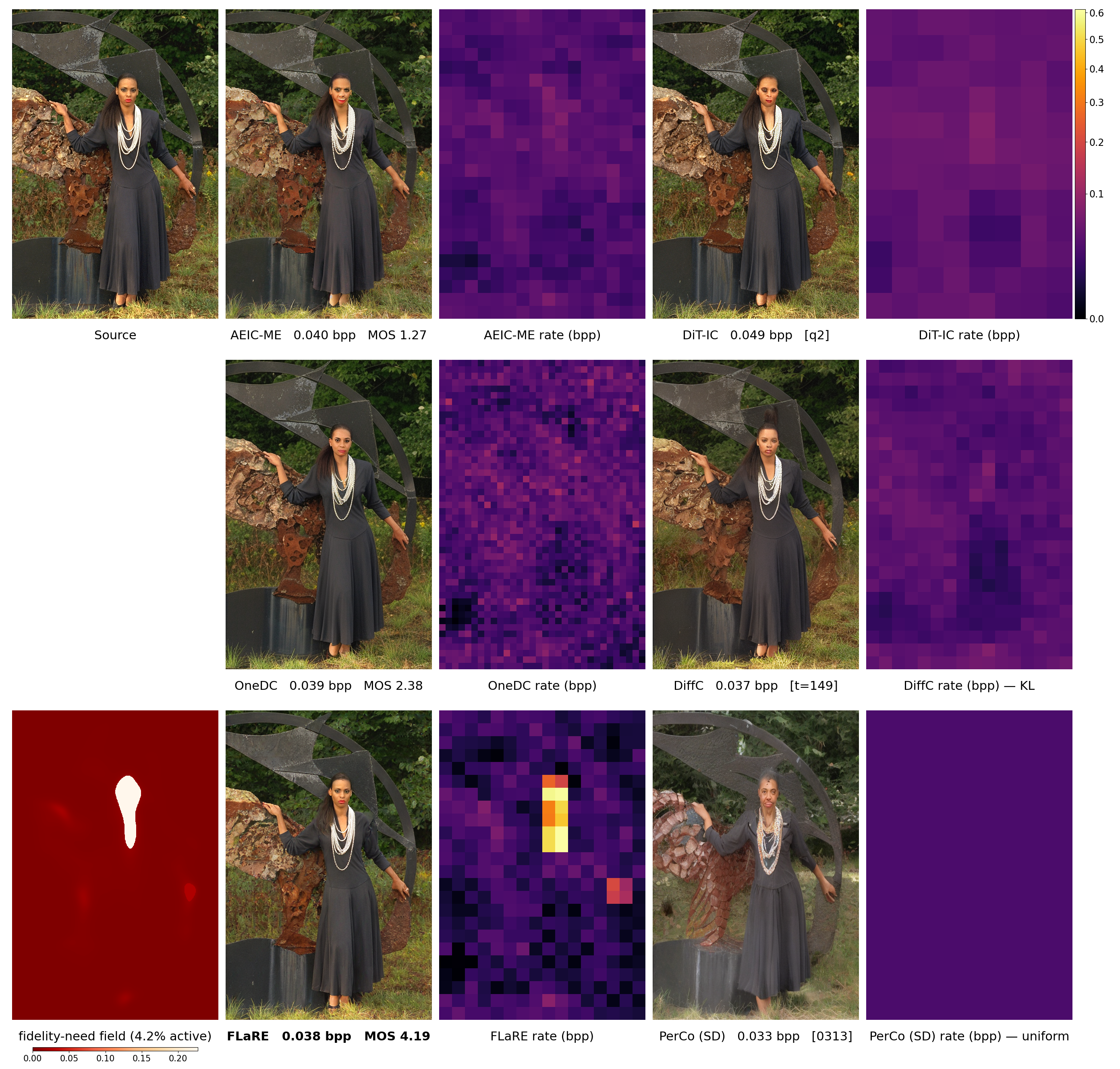}
  \caption{\rev{\textbf{Kodak~18, high-rate point.} Each codec at its operating point nearest \flare{}'s rate,
  with its spatial rate allocation beside it; bottom left is the excess fidelity-need field
  that drove \flare{}.}}
  \label{fig:app-recon-kodak18}
\end{figure}

\begin{figure}[p]
  \centering
  \includegraphics[width=\textwidth,height=0.92\textheight,keepaspectratio]{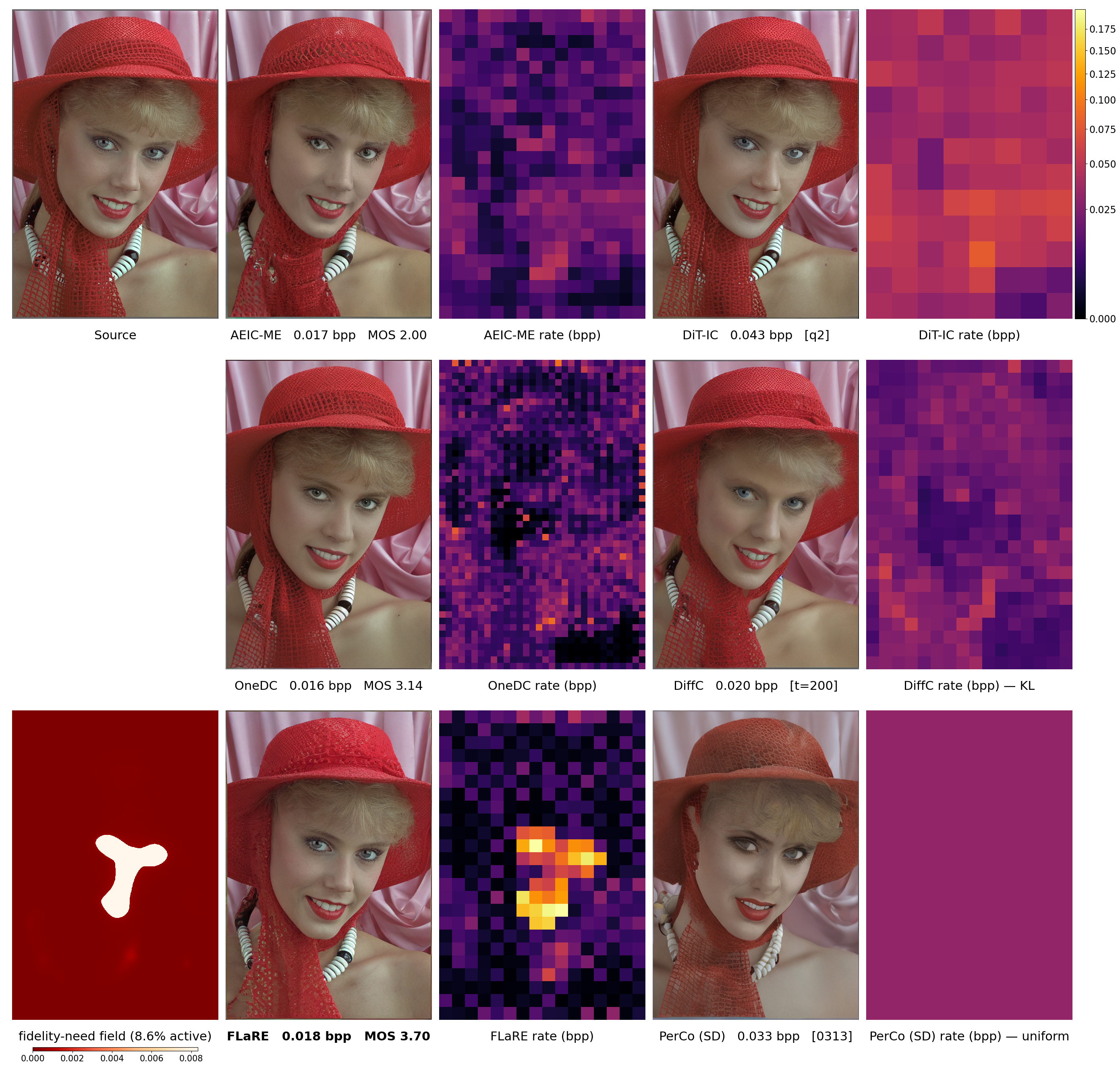}
  \caption{\rev{\textbf{Kodak~04, low-rate point.} Each codec at its operating point nearest \flare{}'s rate,
  with its spatial rate allocation beside it; bottom left is the excess fidelity-need field
  that drove \flare{}.}}
  \label{fig:app-recon-kodak04}
\end{figure}

\begin{figure}[p]
  \centering
  \includegraphics[width=\textwidth,height=0.92\textheight,keepaspectratio]{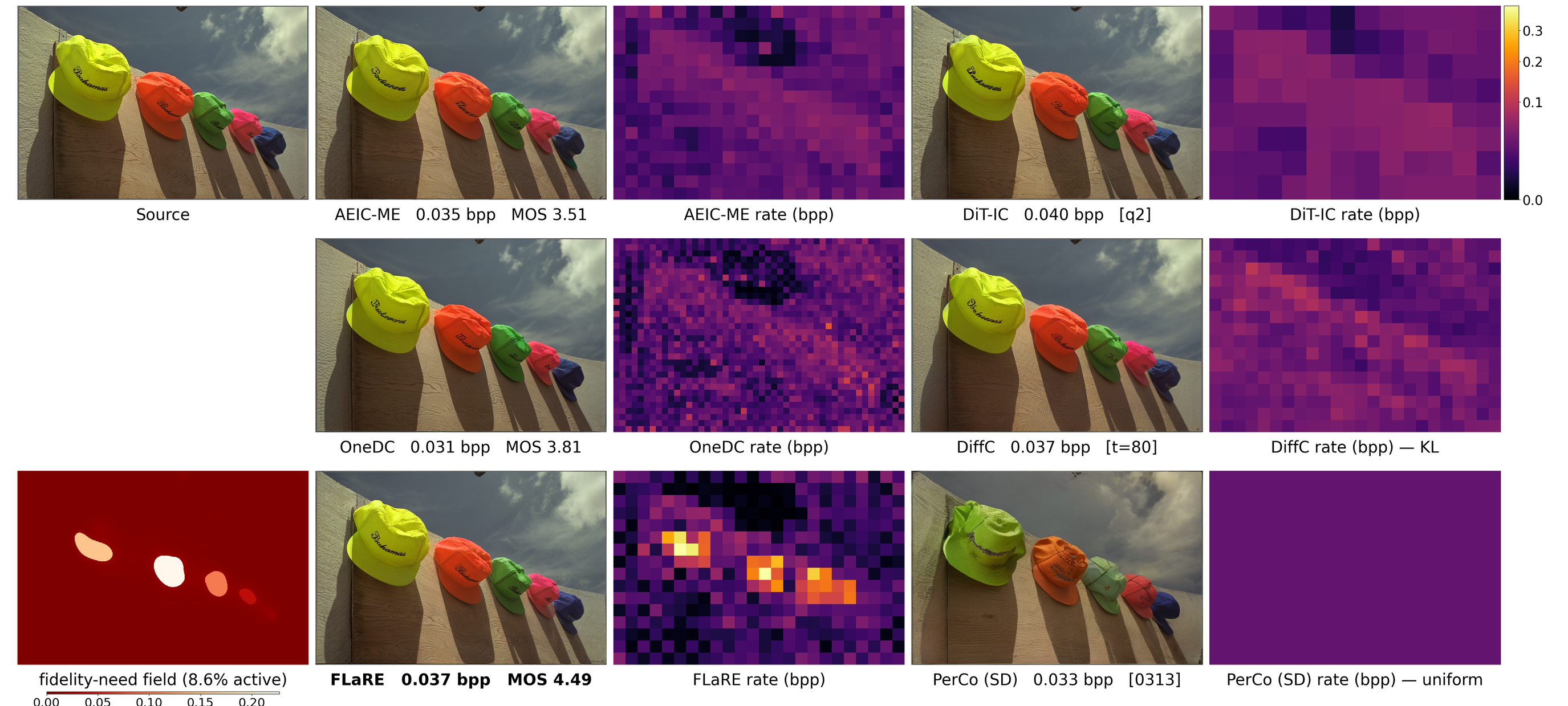}
  \caption{\rev{\textbf{Kodak~03, high-rate point.} Each codec at its operating point nearest \flare{}'s rate,
  with its spatial rate allocation beside it; bottom left is the excess fidelity-need field
  that drove \flare{}.}}
  \label{fig:app-recon-kodak03}
\end{figure}

\begin{figure}[p]
  \centering
  \includegraphics[width=\textwidth,height=0.92\textheight,keepaspectratio]{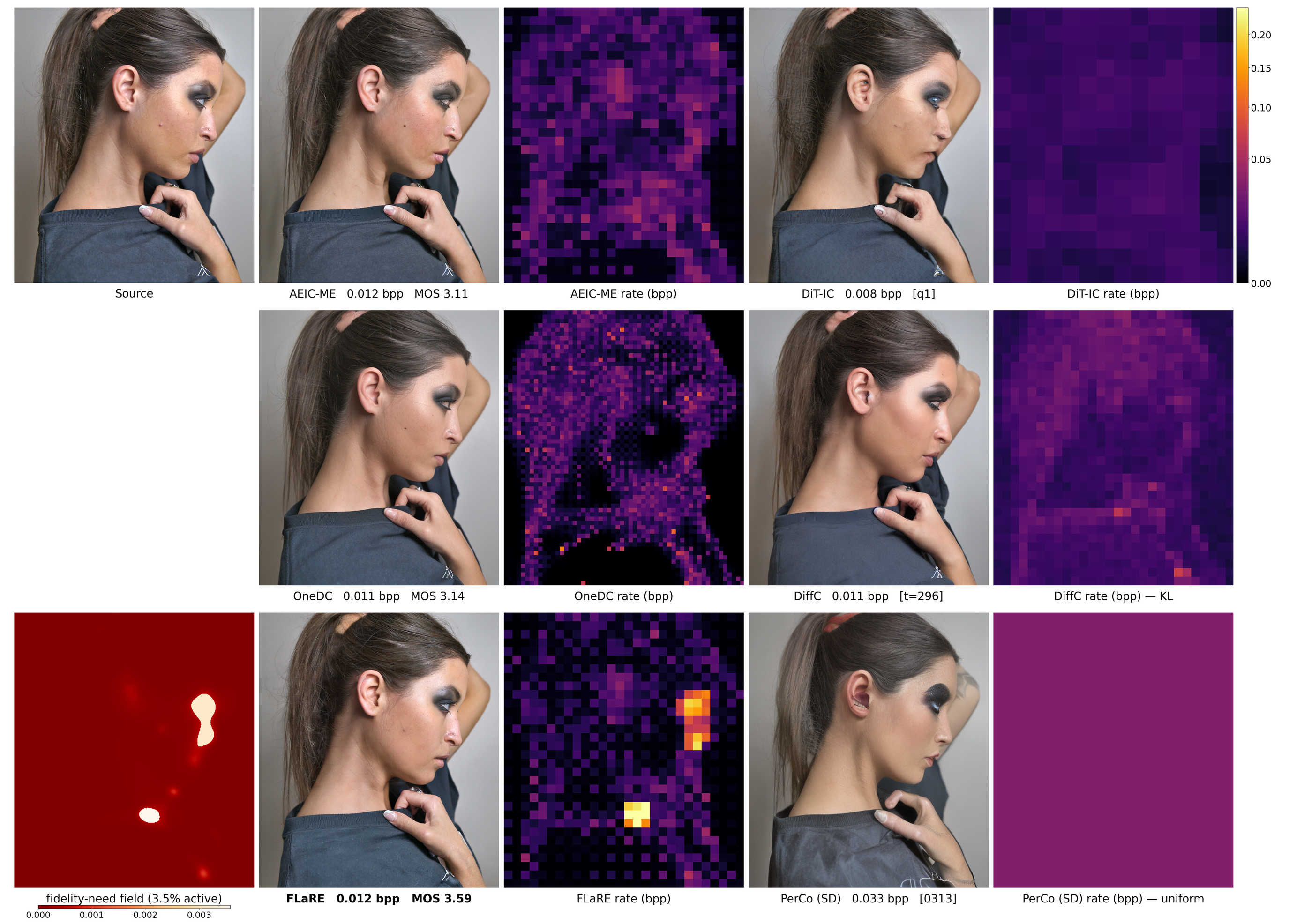}
  \caption{\rev{\textbf{JPEG-AI~16, low-rate point.} Each codec at its operating point nearest \flare{}'s rate,
  with its spatial rate allocation beside it; bottom left is the excess fidelity-need field
  that drove \flare{}.}}
  \label{fig:app-recon-jpegai1024-16}
\end{figure}

\begin{figure}[p]
  \centering
  \includegraphics[width=\textwidth,height=0.92\textheight,keepaspectratio]{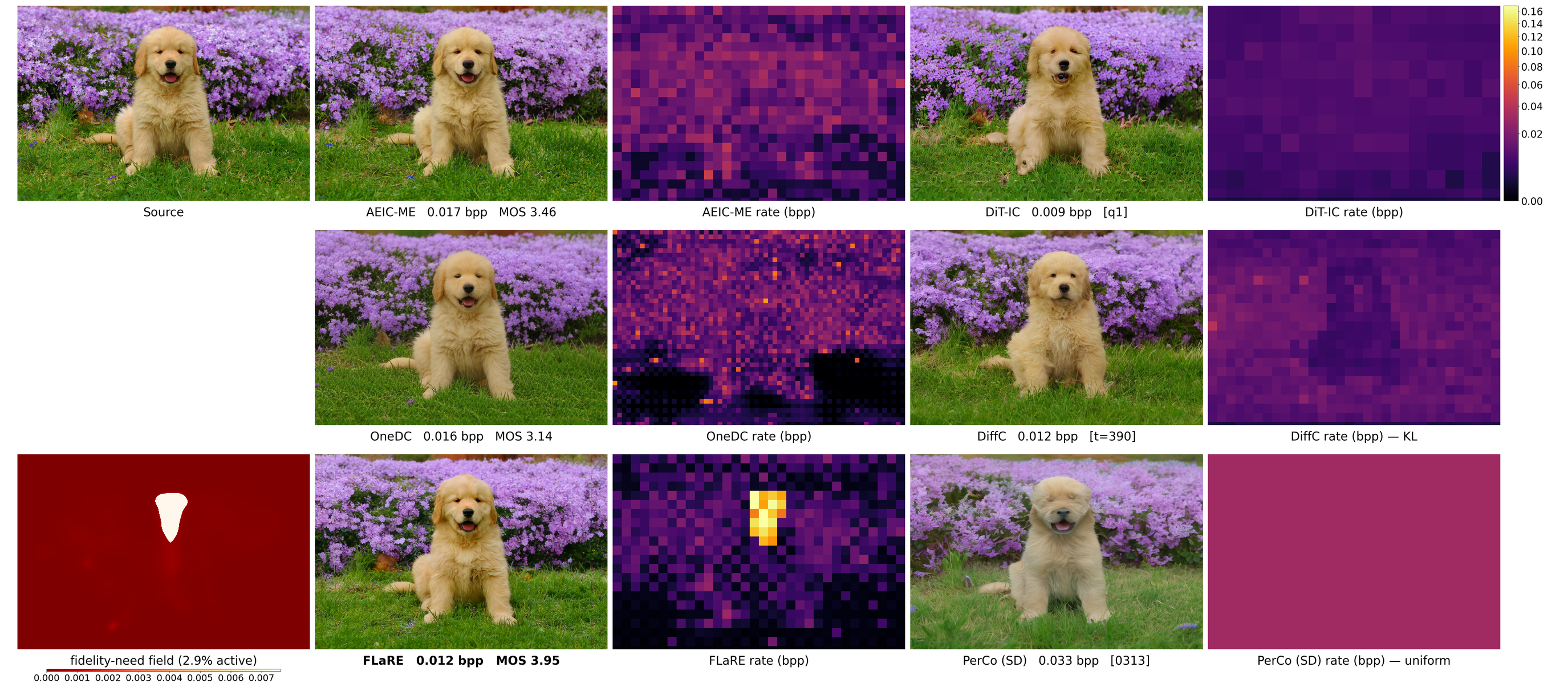}
  \caption{\rev{\textbf{JPEG-AI~13, low-rate point.} Each codec at its operating point nearest \flare{}'s rate,
  with its spatial rate allocation beside it; bottom left is the excess fidelity-need field
  that drove \flare{}.}}
  \label{fig:app-recon-jpegai1024-13}
\end{figure}

\begin{figure}[p]
  \centering
  \includegraphics[width=\textwidth,height=0.92\textheight,keepaspectratio]{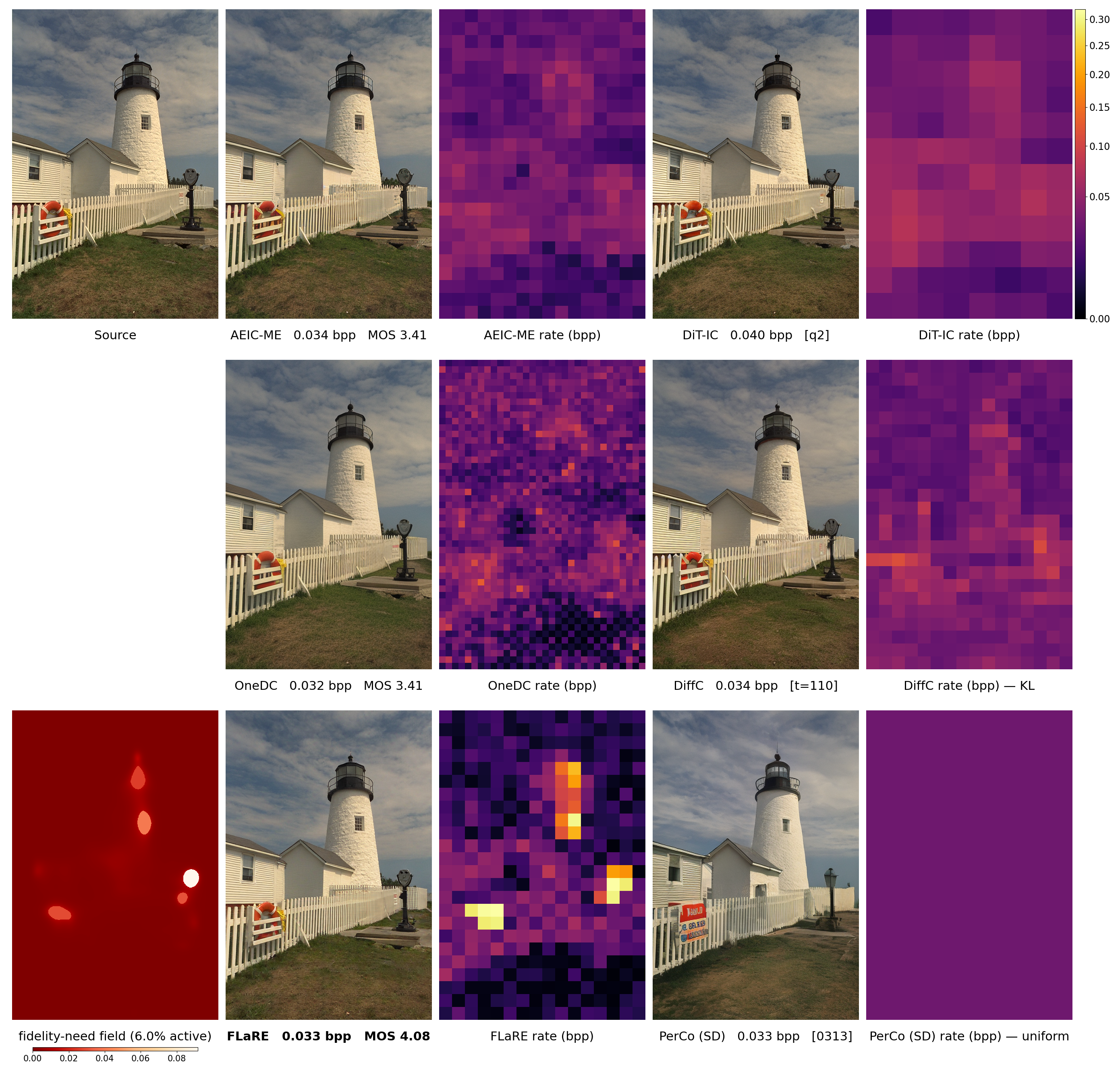}
  \caption{\rev{\textbf{Kodak~19, high-rate point.} Each codec at its operating point nearest \flare{}'s rate,
  with its spatial rate allocation beside it; bottom left is the excess fidelity-need field
  that drove \flare{}.}}
  \label{fig:app-recon-kodak19}
\end{figure}

\begin{figure}[p]
  \centering\color{black}
  \includegraphics[width=\textwidth,height=0.92\textheight,keepaspectratio]{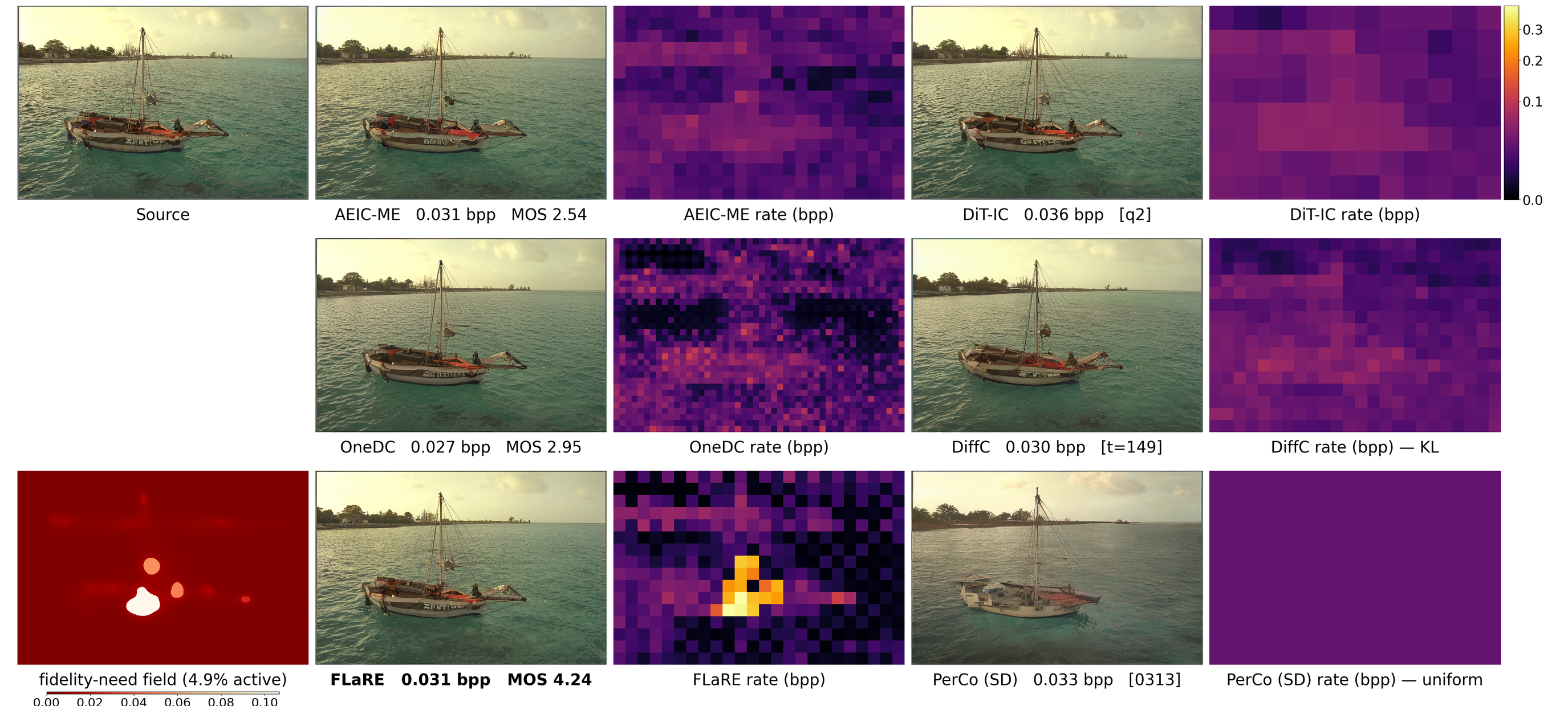}
  \caption{\textbf{Kodak~06, high-rate point.} Each codec at its operating point nearest \flare{}'s
  rate, with its spatial rate allocation beside it; bottom left is the excess fidelity-need field
  that drove \flare{}.}
  \label{fig:app-recon-kodak06}
\end{figure}

\noindent\textbf{Additional rate-matched examples.}
Figs.~\ref{fig:app-recon-kodak18}--\ref{fig:app-recon-kodak06} show \rev{seven} further study
images on which the codecs are matched in rate per image (\flare{} within $\pm20\%$ of both study
baselines, or cheaper) and the MOS gap to both is large, complementing the two examples of
Fig.~\ref{fig:qual}. \rev{Each page shows, at native resolution, every codec of
Fig.~\ref{fig:qual} beside its own spatial rate allocation (code length per cell as bit density, on
a shared colour scale per page), together with the excess fidelity-need field that drove \flare{}.
DiT-IC, DiffC and PerCo (SD) have no subjective score and are shown at their operating point
nearest \flare{}'s rate; their rate maps are read from the model's own likelihoods, uniform for
PerCo (SD), which codes a fixed number of bits per latent.} The \rev{study} baselines
remain globally plausible but alter the face (Kodak~18, Kodak~04), smear the cap lettering
(Kodak~03), dissolve the lighthouse railing (Kodak~19), alter the eye and ear of the profile
portrait (JPEG-AI~16), and deform the dog's eyes and muzzle (JPEG-AI~13, the image of
Fig.~\ref{fig:qual} shown here in full), whereas \flare{} preserves these structures at the
same rate.


\section{Attribution of the Subjective Gain to Excess-Fidelity Allocation}
\label{app:attribution}

The study of Sec.~\ref{sec:exp-main} compares \flare{} driven by the attention-derived excess
field against two realism codecs that receive no field. Its MOS gain can therefore be read in two
ways: (H1) observers reward the fidelity that the field places in attended regions, or (H2)
\flare{}'s realism floor is itself preferred over the baselines, independently of where excess is
spent. Because a subjective test of every ablation condition is not feasible within the fully
crossed design (each added condition adds $80$ trials per observer), we separate the two
hypotheses using the study data and rate-matched within-codec controls. All reconstructions
below are produced by the bit-exact stimulus pipeline (same checkpoints, same activation
threshold, same real rANS coder); the regenerated study stimuli match the originals pixel for pixel.

\noindent\textbf{Excess-rate share.} For each study stimulus we re-encode the image on the same
checkpoint with the field set to zero and define the excess-rate share as
$(R_{\mathrm{field}}-R_{\mathrm{zero}})/R_{\mathrm{field}}$, the fraction of the stimulus's bits
attributable to the excess field. It ranges from $0.02$ to $0.70$ (mean $0.37$) at the low-rate
point and from $0.01$ to $0.50$ (mean $0.23$) at the high-rate point, so the study already spans
images on which \flare{} behaves almost like its floor and images on which excess dominates.

\noindent\textbf{The floor is not preferred objectively.} Under H2 the zero-excess floor should
already beat the baselines. At matched rate it does not (Table~\ref{tab:floor-vs-baselines}):
the floor's global LPIPS and DISTS are within noise of AEIC-ME and OneDC, and its LPIPS inside the
attended region is likewise on par. The study stimuli differ from the floor almost exclusively in
the attended region, where LPIPS drops from $0.221$ to $0.155$ (low rate) and from $0.156$ to
$0.117$ (high rate). Their global LPIPS is slightly higher than the rate-matched floor's only
because the floor spends the same total budget uniformly; the field itself does not degrade the
background. Switching the field on in the \emph{same} checkpoint (the ``same $\lambda$'' rows) adds
whole-image rate ($0.010\to0.016$ and $0.028\to0.037$\,bpp) while global PSNR, LPIPS, and DISTS all improve
slightly and background LPIPS is unchanged ($0.251\to0.245$ and $0.158\to0.159$). The same picture holds at scale on CLIC 2020 test ($428$ images) and DIV2K
validation ($100$ images), neither of which overlaps the training corpus: at matched rate the
floor's global PSNR, LPIPS, and DISTS track AEIC-ME closely (OneDC has lower global LPIPS but
higher DISTS throughout), whereas the study field raises attended-region PSNR by $4.1$--$4.4$\,dB
over the floor and lowers attended LPIPS from $0.217$ to $0.127$ and from $0.138$ to $0.092$ on
CLIC, and from $0.258$ to $0.149$ and from $0.158$ to $0.110$ on DIV2K; relative to the same
checkpoint with the field off, global and background LPIPS again do not degrade on either set. On
these $2$K images \flare{} and AEIC-ME are decoded with the same tiled UNet/VAE protocol of the
AEIC-ME evaluation code. \rev{On the study set the baselines are read at their own study operating
points; on CLIC and DIV2K they are log-rate interpolated between adjacent operating points
(AEIC-ME ft16/8/4/2, OneDC $\lambda\in\{12.2,7.4,4.6,2.9\}$), as is \flare{}'s zero-excess floor.
Attended-region PSNR is taken from the squared error over the active cells and attended LPIPS
(AlexNet) as the mean of the full-image spatial LPIPS map over them, with no masking of the
inputs; background metrics use their complement.}

\begin{table}[htbp]
  \centering\scriptsize
  \setlength{\tabcolsep}{4pt}
  \caption{\rev{Objective quality at matched rate on the three sets. bpp is always the whole-image
  rate; ``Att.'' and ``Bg.'' restrict the metric to the study field's active cells and to their
  complement. $^{\ast}$This row is not rate-matched: it is the same checkpoint with the field off,
  at its own lower rate.}}
  \label{tab:floor-vs-baselines}
  \begin{tabular}{lcccccccc}
    \toprule
    Codec & bpp & PSNR & LPIPS & DISTS & Att.\ PSNR & Att.\ LPIPS & Bg.\ PSNR & Bg.\ LPIPS \\
    \midrule
    \multicolumn{9}{l}{\textit{Study set, low-rate point ($\approx0.016$\,bpp)}} \\
    AEIC-ME & 0.017 & 21.44 & 0.188 & 0.098 & 18.50 & 0.213 & 21.73 & 0.187 \\
    OneDC & 0.016 & 21.01 & 0.173 & 0.110 & 18.00 & 0.205 & 21.32 & 0.172 \\
    \flare{}, zero field, same $\lambda$$^{\ast}$ & 0.010 & 20.59 & 0.252 & 0.122 & 17.79 & 0.280 & 20.84 & 0.251 \\
    \flare{}, zero field, same bpp & 0.016 & 21.62 & 0.204 & 0.102 & 18.88 & 0.221 & 21.86 & 0.204 \\
    \flare{}, study field & 0.016 & 20.90 & 0.240 & 0.111 & \textbf{22.18} & \textbf{0.155} & 20.87 & 0.245 \\
    \midrule
    \multicolumn{9}{l}{\textit{Study set, high-rate point ($\approx0.037$\,bpp)}} \\
    AEIC-ME & 0.038 & 22.69 & 0.138 & 0.080 & 19.62 & 0.159 & 23.04 & 0.137 \\
    OneDC & 0.034 & 22.44 & 0.126 & 0.087 & 19.50 & 0.145 & 22.79 & 0.125 \\
    \flare{}, zero field, same $\lambda$$^{\ast}$ & 0.028 & 22.82 & 0.159 & 0.085 & 20.03 & 0.172 & 23.10 & 0.158 \\
    \flare{}, zero field, same bpp & 0.037 & 23.31 & 0.143 & 0.078 & 20.51 & 0.156 & 23.60 & 0.143 \\
    \flare{}, study field & 0.037 & 23.08 & 0.156 & 0.080 & \textbf{24.56} & \textbf{0.117} & 23.03 & 0.159 \\
    \midrule
    \multicolumn{9}{l}{\textit{CLIC 2020, low-rate point ($\approx0.010$\,bpp)}} \\
    AEIC-ME & 0.010 & 24.08 & 0.187 & 0.082 & 20.41 & 0.222 & 24.32 & 0.187 \\
    OneDC & 0.010 & 23.67 & 0.151 & 0.085 & 19.82 & 0.201 & 23.96 & 0.150 \\
    \flare{}, zero field, same $\lambda$$^{\ast}$ & 0.007 & 23.76 & 0.209 & 0.088 & 20.12 & 0.253 & 24.00 & 0.208 \\
    \flare{}, zero field, same bpp & 0.010 & 24.58 & 0.183 & 0.078 & 21.00 & 0.217 & 24.82 & 0.182 \\
    \flare{}, study field & 0.010 & 24.02 & 0.203 & 0.082 & \textbf{25.26} & \textbf{0.127} & 24.02 & 0.205 \\
    \midrule
    \multicolumn{9}{l}{\textit{CLIC 2020, high-rate point ($\approx0.025$\,bpp)}} \\
    AEIC-ME & 0.025 & 25.90 & 0.127 & 0.060 & 22.36 & 0.151 & 26.19 & 0.126 \\
    OneDC & 0.025 & 25.85 & 0.107 & 0.063 & 22.21 & 0.135 & 26.17 & 0.106 \\
    \flare{}, zero field, same $\lambda$$^{\ast}$ & 0.021 & 26.39 & 0.132 & 0.058 & 23.05 & 0.149 & 26.65 & 0.132 \\
    \flare{}, zero field, same bpp & 0.025 & 26.79 & 0.122 & 0.054 & 23.46 & 0.138 & 27.06 & 0.122 \\
    \flare{}, study field & 0.025 & 26.61 & 0.130 & 0.054 & \textbf{27.85} & \textbf{0.092} & 26.61 & 0.132 \\
    \midrule
    \multicolumn{9}{l}{\textit{DIV2K, low-rate point ($\approx0.011$\,bpp)}} \\
    AEIC-ME & 0.011 & 21.31 & 0.228 & 0.090 & 19.19 & 0.259 & 21.41 & 0.227 \\
    OneDC & 0.011 & 20.98 & 0.189 & 0.100 & 18.80 & 0.233 & 21.09 & 0.188 \\
    \flare{}, zero field, same $\lambda$$^{\ast}$ & 0.009 & 21.23 & 0.245 & 0.095 & 19.08 & 0.289 & 21.32 & 0.244 \\
    \flare{}, zero field, same bpp & 0.011 & 21.78 & 0.223 & 0.087 & 19.71 & 0.258 & 21.88 & 0.223 \\
    \flare{}, study field & 0.011 & 21.35 & 0.241 & 0.088 & \textbf{23.80} & \textbf{0.149} & 21.32 & 0.243 \\
    \midrule
    \multicolumn{9}{l}{\textit{DIV2K, high-rate point ($\approx0.031$\,bpp)}} \\
    AEIC-ME & 0.031 & 23.45 & 0.146 & 0.065 & 21.27 & 0.166 & 23.56 & 0.145 \\
    OneDC & 0.031 & 23.31 & 0.128 & 0.071 & 21.17 & 0.150 & 23.43 & 0.127 \\
    \flare{}, zero field, same $\lambda$$^{\ast}$ & 0.027 & 23.79 & 0.155 & 0.063 & 21.70 & 0.167 & 23.90 & 0.155 \\
    \flare{}, zero field, same bpp & 0.031 & 24.13 & 0.146 & 0.060 & 22.04 & 0.158 & 24.24 & 0.145 \\
    \flare{}, study field & 0.031 & 23.90 & 0.153 & 0.060 & \textbf{26.32} & \textbf{0.110} & 23.87 & 0.154 \\
    \bottomrule
  \end{tabular}
\end{table}

\noindent\textbf{Dose response of the MOS gain.} Under H1 the MOS gain should vanish where little
excess is spent and grow with the excess share; under H2 it should be roughly constant. We split
the images into terciles of excess share within each rate point and, for every tercile, form each
codec's two-point rate--MOS curve (aggregate bpp over the tercile's images, mean MOS) and read the
baseline's MOS at \flare{}'s rate by log-rate interpolation. Fig.~\ref{fig:excess-terciles}
(main text) and Table~\ref{tab:excess-terciles} show the result: in the low-excess tercile the three codecs are
within $-0.23$ to $+0.11$ MOS of each other, \flare{} sitting slightly below AEIC-ME at the
low-rate point, in the middle tercile \flare{} leads by
$+0.3$--$+0.5$, and in the high-excess tercile by $+0.5$--$+1.3$. Rate-saving figures are not
reported for the upper terciles because they would require extrapolating the baselines' two-point
curves.

\begin{table}[htbp]
  \centering
  \footnotesize
  \caption{\textbf{Matched-rate MOS gain of \flare{} over each baseline by excess-rate share.}
  \rev{Images are split into terciles of the share of \flare{}'s bits spent on the excess field.
  The ``All'' row reports the unadjusted difference between the study operating points.}}
  \label{tab:excess-terciles}
  \setlength{\tabcolsep}{5pt}
  \begin{tabular}{lcc cc cc}
    \toprule
    & & & \multicolumn{2}{c}{Low rate ($\approx0.016$\,bpp)} & \multicolumn{2}{c}{High rate ($\approx0.037$\,bpp)} \\
    \cmidrule(lr){4-5}\cmidrule(lr){6-7}
    Excess-share tercile & Images & Mean share & vs.\ AEIC-ME & vs.\ OneDC & vs.\ AEIC-ME & vs.\ OneDC \\
    \midrule
    Low    & 14 & 0.11 & $-0.23$ & $-0.05$ & $+0.01$ & $+0.11$ \\
    Middle & 13 & 0.33 & $+0.50$ & $+0.40$ & $+0.50$ & $+0.28$ \\
    High   & 13 & 0.48 & $+0.73$ & $+0.51$ & $+1.27$ & $+0.91$ \\
    \midrule
    All    & 40 & 0.30 & $+0.29$ & $+0.33$ & $+0.57$ & $+0.50$ \\
    \bottomrule
  \end{tabular}
\end{table}

\noindent\textbf{Per-image regression.} Excess share is correlated with the per-image rate
difference between \flare{} and the baseline (Spearman $0.67$), so we regress the per-image MOS
difference (\flare{} minus baseline; $160$ pairs) on excess share, the log-rate difference, a
baseline indicator, and a rate-point indicator; because each image contributes four pairs, standard
errors are clustered by image ($40$ clusters). Excess share receives a coefficient of $+2.24$ MOS
per unit share ($\mathrm{SE}\ 0.46$, $p<10^{-4}$), the log-rate difference $+0.49$
($\mathrm{SE}\ 0.28$, $p=0.09$), and the baseline indicator is not significant. The MOS gain is
thus explained by how much excess was spent, not by the rate difference alone.

\noindent\textbf{Field-placement controls.} Finally, holding the checkpoint, threshold, and field
magnitude ($\eta_q^3$) fixed, so that only the placement of the field changes, we replace the study
field by (i) a zero field, (ii) random rectangles and (iii) a centered block on the latent grid,
both with the same number of active cells as the study field ($\approx4\%$ of the image), and (iv) a
uniform field. Table~\ref{tab:field-placement} reports the whole-image rate and the LPIPS inside and
outside the attended region on the same weights. Random and centered placement spend about the same
excess rate as the study field yet leave the attended region at its field-off quality (the centered
block overlaps it only partially), and the background stays within $0.01$ LPIPS of the zero field in
every case: message bits improve only the cells they land in. Raising the floor instead to the study
rate on other weights gives an attended-region LPIPS of $0.221$ (low) and $0.156$ (high), still far
from the study field. A uniform field cannot be rate-matched on the same weights: because the
activation threshold opens every cell, its lowest achievable rate is $0.136$\,bpp (low) and
$0.169$\,bpp (high), four to ten times the study rates.

\begin{table}[htbp]
  \centering
  \small
  \caption{\textbf{Field-placement controls on the same weights.} Study checkpoints and thresholds
  fixed; only the field changes. bpp is the whole-image rate over the $40$-image set; ``Att.'' and
  ``Bg.'' restrict LPIPS to the study field's active region and to its complement. Random and centered
  fields have the same number of active cells and the same magnitude as the study field.}
  \label{tab:field-placement}
  \setlength{\tabcolsep}{4pt}
  \begin{tabular}{lcccccc}
    \toprule
    & \multicolumn{3}{c}{Low-rate point ($\lambda_{\mathrm{rate}}=16$)} & \multicolumn{3}{c}{High-rate point ($\lambda_{\mathrm{rate}}=4$)} \\
    \cmidrule(lr){2-4}\cmidrule(lr){5-7}
    Field & bpp & Att.\ LPIPS$\downarrow$ & Bg.\ LPIPS$\downarrow$ & bpp & Att.\ LPIPS$\downarrow$ & Bg.\ LPIPS$\downarrow$ \\
    \midrule
    Zero (field off) & 0.010 & 0.280 & 0.251 & 0.028 & 0.174 & 0.159 \\
    Random rectangles & 0.014 & 0.277 & 0.243 & 0.039 & 0.178 & 0.157 \\
    Centered block & 0.015 & 0.261 & 0.246 & 0.040 & 0.168 & 0.158 \\
    Study field & 0.016 & \textbf{0.155} & 0.245 & 0.037 & \textbf{0.117} & 0.159 \\
    \bottomrule
  \end{tabular}
\end{table}

\begin{figure}[htbp]
  \centering\color{black}
  \includegraphics[width=\linewidth]{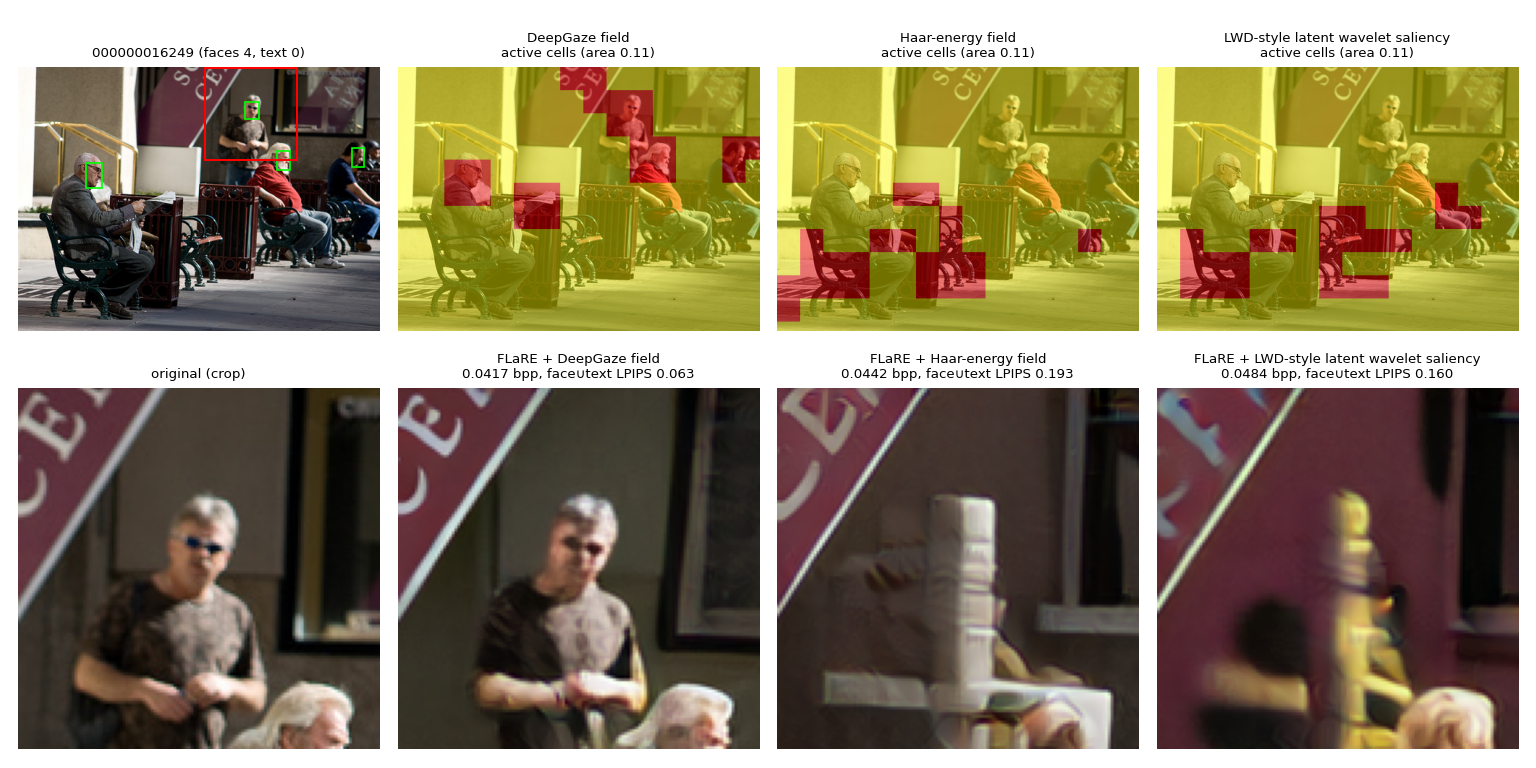}
  \caption{The three fields on one COCO image. Top: active cells at equal area. Bottom: the
  reconstruction each field produces, cropped to a face the attention field selects.}
  \label{fig:field-provenance}
\end{figure}

\rev{\noindent\textbf{Where the field comes from.} The controls above hold the field's source
fixed. We also ask what attention adds over a field read off the signal itself. Holding the active
area and the total payload rate fixed, we drive the same checkpoints with (i) the DeepGaze field, (ii) a
local Haar wavelet energy field (single-level high-frequency energy of the input luminance,
Gaussian-smoothed with $\sigma=8$ px), and (iii) a latent wavelet saliency field formed as in
Latent Wavelet Diffusion~\citep{sigillo2026lwd} from the VAE latent. The set is the $40$ study
images plus $100$ COCO validation images containing a face of at least $32$ px or text of at least
$20$ px; face and text boxes are detected on the source. The two signal-based fields land almost
entirely elsewhere --- active-region IoU against the DeepGaze field is $0.10$--$0.11$ --- and cover
far less of the face and text area (Table~\ref{tab:field-provenance}). At the same total payload rate the
attention field is correspondingly better inside those regions, while whole-image quality is within
$0.2$\,dB and $0.016$ LPIPS across the three. Each field does raise the PSNR of its \emph{own}
region, by $1.9$--$2.9$\,dB over what the attention field leaves there, so the codec allocates
wherever it is pointed; what attention contributes is the choice of regions that local energy does
not mark (Fig.~\ref{fig:field-provenance}).}

\begin{table}[htbp]
  \centering\small\color{black}
  \setlength{\tabcolsep}{5pt}
  \caption{\textbf{Attention field versus signal-based fields at equal active area and equal total
  rate}, at the high-rate study point; the low-rate point behaves the same. Recall is the share of
  face or text pixels falling in active cells, against a chance level of $0.061$.}
  \label{tab:field-provenance}
  \begin{tabular}{lccc}
    \toprule
    & DeepGaze (ours) & Haar energy & LWD-style latent \\
    \midrule
    Active-region IoU with DeepGaze & --- & 0.11 & 0.11 \\
    Face pixel recall & \textbf{0.74} & 0.10 & 0.13 \\
    Text pixel recall & \textbf{0.57} & 0.22 & 0.26 \\
    \midrule
    Face$\cup$text PSNR (dB) & \textbf{24.5} & 21.2 & 21.2 \\
    Face$\cup$text LPIPS & \textbf{0.056} & 0.096 & 0.095 \\
    \bottomrule
  \end{tabular}
\end{table}

\noindent\textbf{Caveats.} Terciles contain $13$--$14$ images, so per-tercile MOS means carry
roughly $\pm0.07$ uncertainty against differences of $0.5$--$1.3$. The analysis is observational
within the study rather than a new subjective test; images on which much excess is spent are
those with faces and text, which is the mechanism under study rather than a confound, and the
regression controls for the accompanying rate difference. Together with the objective parity of
the floor, the results support H1: the subjective gain follows the selective allocation of
fidelity, not the baseline performance of the codec.

\begin{figure}[p]
  \centering
  \includegraphics[width=\linewidth]{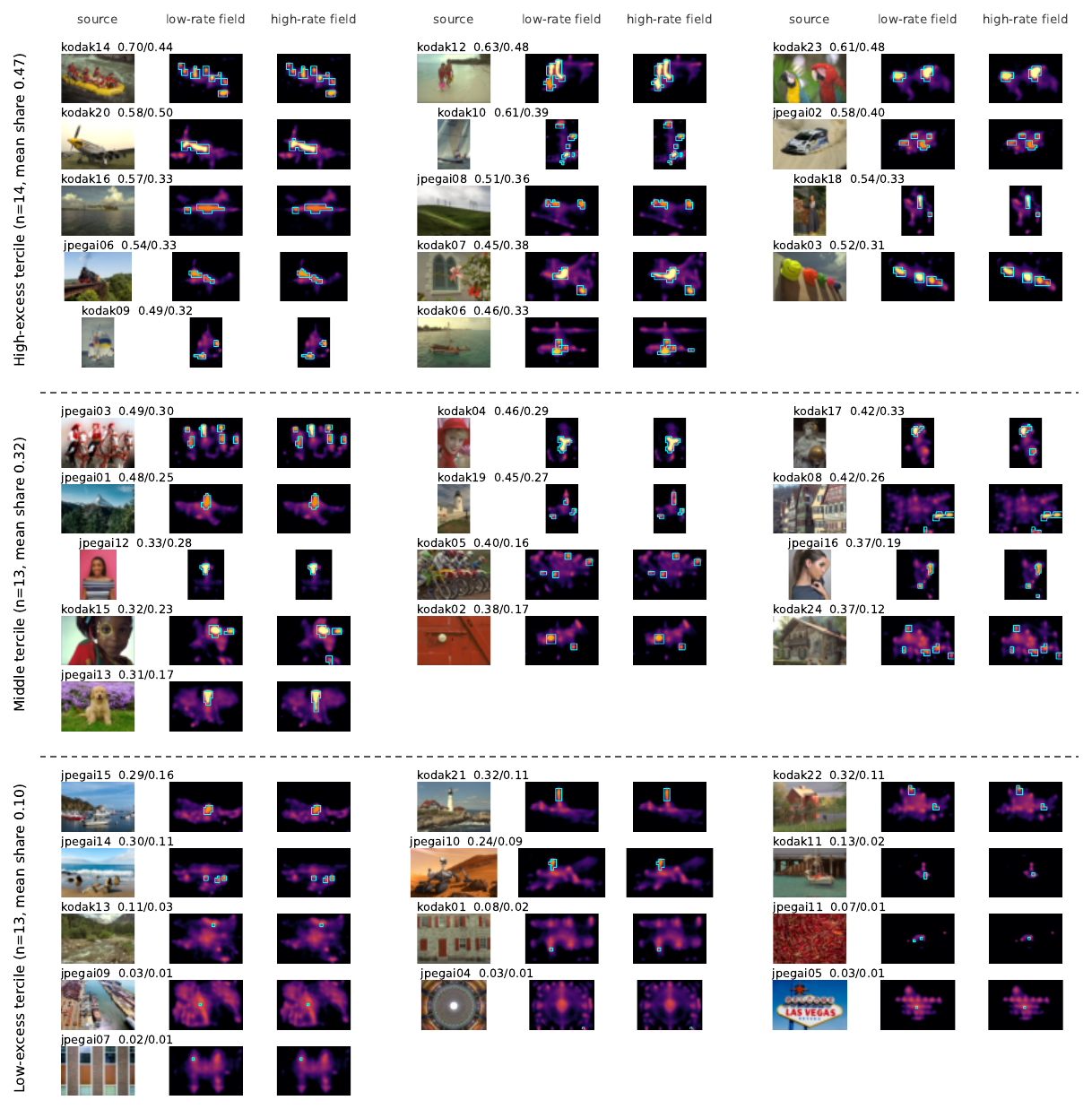}
  \caption{\textbf{Study images and their excess fidelity-need fields, grouped by excess-rate
  share.} For each image: the source, the excess field at the low-rate point, and at the high-rate
  point (both normalized by $\eta^{3}$, log color scale; cyan outlines mark the active latent
  cells). The label gives the excess-rate share at the low\,/\,high rate point; dashed rules
  separate the terciles of mean share.}
  \label{fig:field-gallery}
\end{figure}

\noindent\textbf{Study images and their excess fields.}
Fig.~\ref{fig:field-gallery} shows all $40$ study images with the excess fidelity-need field used
at each rate point, grouped by tercile of the mean excess share over the two points (the terciles
of Table~\ref{tab:excess-terciles} are formed within each rate point, so a few images change group
between the two). Images in the high-excess tercile contain faces, text, or compact objects on
which the field concentrates; images in the low-excess tercile have diffuse attention, and the
field retains at most a few latent cells, so \flare{} codes them almost as its floor does.

\section{Reproducibility and Ablations}
\label{app:repro}

\noindent\textbf{Rate accounting.} For the study and its field controls, we count the actual
entropy-coded payload, excluding file-container headers, plus any required color-correction
statistics. The AdaIN color correction used by \flare{} and AEIC-ME when $WH>768^2$ requires
the source RGB mean and standard deviation, each quantized to $16$ bits: $96$ bits ($12$ bytes)
per corrected image. These statistics are included in rates used for comparisons and rate-matched
interpolation, but not in tables explicitly decomposing latent payload. None of the Kodak images
requires this correction. Subjective rates are total bits over the $40$-image set divided by its
total pixel count; the objective RD curves average per-image bpp. Container conventions of the
existing baseline runs are retained; Fig.~\ref{fig:ybase-d0} specifies its full-container accounting
and the remaining entropy-estimated exception (GLC on Kodak). The task evaluation retains likelihood-estimated rates for
\flare{} and measured rates for AEIC-ME; the latter include color statistics where applied.

\noindent\textbf{Baseline configurations.} AEIC-ME~\citep{zhang2026aeic} and OneDC~\citep{onedc} are run
from their public checkpoints; because they are the closest realism codecs to ours, their
operating points are selected to bracket \flare{}'s rate at each matched-rate point. MS-ILLM~%
\citep{muckley2023msillm}, GLC~\citep{jia2024glc}, and the VTM~\citep{bross2021vvc} intra anchor are
evaluated from their released implementations. All baselines are scored on the identical image set
with the same real-bitstream rate accounting and the same objective-metric implementations used for
\flare{}.

\subsection{\texorpdfstring{\rev{Computational cost}}{Computational cost}}
\label{app:efficiency}
\begingroup\color{black}

Table~\ref{tab:complexity} compares model size and coding time. By preserving AEIC-ME's fixed
one-step decoding graph, \flare{} stays close to AEIC-ME in size and latency: it adds
$0.87$M parameters ($0.09\%$ of AEIC-ME's $956.58$M; Table~\ref{tab:flare-components}) and
$17$\,ms per image, and it avoids the iterative-sampling overhead of multi-step diffusion codecs.
End-to-end, however, the field has to be produced first, and the DeepGaze front end costs more
than the codec: \flare{} is then slower than OneDC and DiT-IC, which need no field.
\endgroup

\begin{table}[htbp]
  \centering
  \scriptsize
  \caption{\textbf{Per-image wall-clock time on Kodak with real entropy coding}, on one NVIDIA
  RTX PRO 6000 Blackwell. Parameters are as instantiated at inference (in parentheses: after
  merging the adapters). ``Steps'' denotes diffusion denoising steps.}
  \label{tab:complexity}
  \vspace{-0.3cm}
  \setlength{\tabcolsep}{3.5pt}
  \begin{tabular}{lcccccc}
    \toprule
    Method & Steps & Params (M) & Encode (ms) & Decode (ms) & \rev{Total (codec-only)} & \rev{Total (end-to-end)} \\
    \midrule
    \flare{} (ours)$^{\dagger}$      & 1 & 957.6 (926.5) & 18.1  & 81.1  & 99.2 & \rev{354.2} \\
    AEIC-ME (base)~\citep{zhang2026aeic} & 1 & 956.6 (925.7) & 13.5  & 68.5  & 82.0 & --- \\
    OneDC~\citep{onedc}  & 1 & 1406.4 (1339.2) & 56.0  & 133.8 & 189.8 & --- \\
    DiT-IC~\citep{shi2026ditic} & 1 & 1168.3 (1049.5) & 67.2 & 107.1 & 174.4 & --- \\
    \midrule
    PerCo~\citep{careil2024perco} & 20 & 1295.0 & 278 & 861 & 1139 & --- \\
    DiffEIC~\citep{li2024diffeic} & 50 & 1379.5 & 116 & 3107 & 3223 & --- \\
    DiffC~\citep{vonderfecht2025diffc} & 77/86 & 1066.2 & 2640 & 2100 & 4740 & --- \\
    \midrule
    MRIDC~\citep{xu2025mridc}$^{\ddagger}$ (mask 30\%) & 20 & 1551.6 & 83 & 1350 & 1433 & \rev{1688} \\
    \citet{relic2026region}$^{\S}$ & 5--50 & 953.7 & --- & $>$127--960 & $>$127--960 & \rev{$>$382--1215} \\
    \midrule
    VTM (intra, CPU)~\citep{bross2021vvc} & --- & --- & 4402.6 & 96.6 & 4499.2 & --- \\
    \bottomrule
  \end{tabular}\\[2pt]
  {\scriptsize $^{\dagger}$\rev{End-to-end adds the map-generation cost, DeepGaze at
  $\approx255$\,ms per Kodak image; the same cost is assumed for MRIDC and Relic et al., which also
  need a region map.}
  $^{\ddagger,\S}$No public implementation; numbers as reported by the
  authors. $^{\ddagger}$Authors' timing on an NVIDIA A800. $^{\S}$Lower bound: $N$ $\times$ the SD~v2.1 UNet ($18.5$\,ms) plus one VAE decode
  ($34.9$\,ms).}
  \vspace{-0.3cm}
\end{table}

\noindent\textbf{Model-availability audit.} We considered direct comparisons with MRIDC and Relic et al.,
the most closely related fidelity-allocation methods, and verified their availability in September
2026. MRIDC's official repository contains a README and result images only; its task list marks
inference code, training code, and pretrained models as unreleased, and its last commit dates from
March 2025. Relic et al.\ report that they could compare against MRIDC only by parameter count, and
their own paper provides neither an implementation nor reconstructions. A faithful reimplementation
is not a matter of porting a loss. MRIDC couples a pretrained VQ encoder, a second lightweight VQ
encoder, a bidirectional masked-latent predictor fine-tuned from a pretrained model, and a
ControlNet-guided Stable Diffusion~v2.1~\citep{rombach2022ldm} decoder run for $20$ denoising steps, trained jointly on VQ,
prediction, and guidance losses with the remaining parts frozen. Relic et al.\ fine-tune Stable
Diffusion~v2.1 into a spatially varying diffusion-dequantization model ($200$k steps at batch $32$),
train a timestep-conditioned entropy model for a further $375$k steps, losslessly transmit the
timestep map, and decode with $\max(\mathbf t)$ DDIM iterations ($5$ to $50$ in their examples).
Each of these components is the method's defining mechanism, and none has a counterpart in a
one-step codec: reproducing them means training the full pipelines from scratch with no reference
reconstructions to validate against, and grafting only the spatial-control element onto our base
codec would benchmark a construction of our own rather than the published method. We therefore
compare against methods for which faithful, matched-rate evaluation is possible, and place MRIDC and
Relic et al.\ on the complexity axis using their reported step counts and parameter counts,
together with the MRIDC authors' own timing and, for Relic et al., a lower bound on decode time
obtained by running the Stable Diffusion~v2.1 UNet they fine-tune for the reported number of steps
on our hardware (Table~\ref{tab:complexity}).
\rev{PICO~\citep{tatwawadi2026pico}, which raises text fidelity with a region-weighted $\ell_1$ term
and a weakened adversarial loss, releases neither code nor weights, and its reported operating range
($0.2$--$0.35$\,bpp) lies above ours ($0.015$--$0.06$\,bpp); design~(i) of
Appendix~\ref{app:roi-designs} is the same-codec stand-in for that family.}

\subsection{Rate cost of the implicit field transport}
\label{app:hyperprior-cost}

The decoder receives no field; the scale and mask enter the hyper-analysis input of
Eq.~\ref{eq:shared-hyperprior}, and the decoder recovers the scale from the hyperlatent
$\hat{\mathbf z}$. This subsection measures what that implicit transport costs. We code each of the
$40$ study images twice with the study checkpoints and activation threshold of each operating point
(Table~\ref{tab:attention-field-settings}) and the real rANS pipeline that produced the stimuli:
once with the study field and once with a zero field, and repeat the measurement on CLIC 2020 test
($428$ images) and DIV2K validation ($100$ images) with the DeepGaze fields of
Table~\ref{tab:floor-vs-baselines}. The coded hyperlatent string and the four
quadtree strings are recorded separately. Because the base and message channels share the quadtree
strings, their split is taken from the codec's own likelihoods, which reproduce the real string
lengths to within $2.5\%$. Table~\ref{tab:hyperprior-cost} reports per-image means.

\begin{table}[htbp]
  \centering
  \scriptsize
  \caption{\textbf{Coded bytes per image with the study field versus a zero field},
  \rev{averaged over the three sets. ``Excess'' is the total-payload difference. The last two
  columns are what sending the field explicitly would cost instead.}}
  \label{tab:hyperprior-cost}
  \setlength{\tabcolsep}{4pt}
  \begin{tabular}{llrrrrr|rr}
    \toprule
    Point & Field & Total & Hyperlatent & Base & Message & Excess & Mask entropy & Mask zlib \\
    \midrule
    \multicolumn{9}{l}{\textit{Study (40)}} \\
    Low ($\lambda16$) & zero & 643.7 & 204.2 & 412.8 & 1.6 & --- & --- & --- \\
    & study & 1051.5 & 200.9 & 374.3 & 455.2 & 407.8 & 13.3 & 24.3 \\
    & $\Delta$ & $+407.8$ & $-3.3$ & $-38.4$ & $+453.6$ &  &  &  \\
    High ($\lambda4$) & zero & 1855.9 & 303.2 & 1521.0 & 0.3 & --- & --- & --- \\
    & study & 2386.3 & 301.5 & 1361.2 & 691.1 & 530.4 & 14.1 & 24.7 \\
    & $\Delta$ & $+530.4$ & $-1.7$ & $-159.9$ & $+690.7$ &  &  &  \\
    \midrule
    \multicolumn{9}{l}{\textit{CLIC2020 test (428)}} \\
    Low ($\lambda16$) & zero & 2616.9 & 989.4 & 1588.1 & 8.2 & --- & --- & --- \\
    & study & 3553.0 & 974.5 & 1489.4 & 1062.0 & 936.1 & 47.6 & 37.8 \\
    & $\Delta$ & $+936.1$ & $-14.8$ & $-98.8$ & $+1053.7$ &  &  &  \\
    High ($\lambda4$) & zero & 7240.9 & 1485.3 & 5693.5 & 4.0 & --- & --- & --- \\
    & study & 8690.0 & 1475.6 & 5349.7 & 1803.2 & 1449.1 & 51.2 & 39.6 \\
    & $\Delta$ & $+1449.1$ & $-9.8$ & $-343.9$ & $+1799.3$ &  &  &  \\
    \midrule
    \multicolumn{9}{l}{\textit{DIV2K val (100)}} \\
    Low ($\lambda16$) & zero & 3171.3 & 1025.7 & 2101.9 & 8.9 & --- & --- & --- \\
    & study & 4035.1 & 1013.6 & 2019.6 & 969.9 & 863.8 & 40.8 & 33.2 \\
    & $\Delta$ & $+863.8$ & $-12.1$ & $-82.3$ & $+961.0$ &  &  &  \\
    High ($\lambda4$) & zero & 9533.2 & 1528.2 & 7932.0 & 3.5 & --- & --- & --- \\
    & study & 11083.0 & 1521.4 & 7626.6 & 1862.7 & 1549.8 & 44.3 & 35.1 \\
    & $\Delta$ & $+1549.8$ & $-6.8$ & $-305.4$ & $+1859.2$ &  &  &  \\
    \bottomrule
  \end{tabular}
\end{table}

\noindent\textbf{Hyperlatent.} On the study set the coded hyperlatent is $3.3$\,B (low rate) and
$1.7$\,B (high rate) per image \emph{smaller} with the study field than with a zero field. The
per-image difference ranges from $-20$ to $+8$\,B and is positive for only $5$ (low) and $7$ (high)
of the $40$ images, which is within the $4$-byte granularity of the range coder. The $2$K images
behave the same way: the hyperlatent is $14.8$ and $9.8$\,B smaller on CLIC and $12.1$ and $6.8$\,B
smaller on DIV2K, the difference never exceeds $+8$\,B on any image, and it is positive for
$22$--$36$ of the $428$ CLIC images and $9$--$14$ of the $100$ DIV2K images. The hyperlatent is
$19\%$ (low) and $13\%$ (high) of the total payload with the study field on the study set and
$14$--$27\%$ on the $2$K sets. The implicit transport of the scale and mask therefore has no
measurable rate cost on any of the three sets.

\noindent\textbf{Where the excess goes.} The excess payload ($408$ and $530$\,B per image) is
carried by the message group ($+454$ and $+691$\,B), while the base group becomes smaller with the
field on ($-38$ and $-160$\,B, i.e., $9\%$ and $30\%$ of the excess; $10$--$24\%$ on CLIC and
DIV2K). At the level of the coded
representation the field therefore does not sit on top of a byte-identical floor code: part of the
base rate in the active cells is re-coded through the shared hyperprior and quadtree context once
the message carries the content. This coupling stays inside the coded representation; the
additivity of Sec.~\ref{sec:spatial-rdp} is stated at the level of the objective, and the
delivered quality outside the field is unchanged when the field is switched on
(Table~\ref{tab:floor-vs-baselines}, ``same $\lambda$'' rows). We report the displacement as an
observation and do not attribute it to a specific mechanism.

\noindent\textbf{Comparison with explicit transport.} Losslessly sending even the binary activation
mask at latent resolution would cost at least $13$--$14$\,B per image on the study set and
$41$--$51$\,B on the $2$K sets (its entropy bound; $24$--$40$\,B with \texttt{zlib}), and the 8-bit
field values on the active cells a further $15$--$18$\,B, i.e., $3$--$5\%$ of the excess and
$0.4$--$1.3\%$ of the total payload, whereas the measured cost of the implicit transport is zero or
negative.

\subsection{Synthetic-field mechanism-validation protocol}
\label{app:mechanism-protocol}

To decouple the allocation mechanism from the DeepGaze surrogate, we drive the trained \flare{}
model with synthetic excess fidelity-need fields
$\breve{\mathfrak{n}}=\eta^{3}\breve{\mathfrak{a}}$, whose target region and strength are known
exactly, with $\breve{\mathfrak{a}}$ denoting a hand-placed indicator. We measure per-latent coded
rate from the entropy model on the 40-image set at a single fixed checkpoint. This protocol
isolates where and how much rate the model assigns from any property of the attention predictor.

\begin{figure}[htbp]
  \centering
  \includegraphics[width=0.8\linewidth]{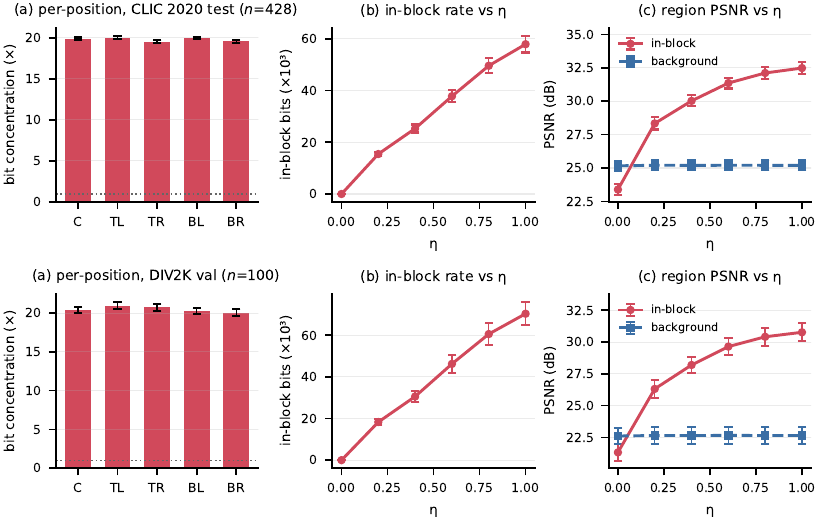}
  \caption{\textbf{Mechanism tests of Fig.~\ref{fig:mech} on CLIC 2020 test (top) and DIV2K
  validation (bottom).} (a) Message-bit concentration inside a block placed at five positions
  ($\eta=1$; dotted line: uniform allocation). (b) In-block message bits versus $\eta$. (c) PSNR
  inside the block and in the background versus $\eta$. Means with $95\%$ confidence intervals over
  images.}
  \label{fig:mech-scale}
\end{figure}

\noindent\textbf{At scale.} Fig.~\ref{fig:mech-scale} repeats the three tests of
Fig.~\ref{fig:mech} on CLIC 2020 test ($428$ images) and DIV2K validation ($100$ images), neither
of which overlaps the training corpus, with the same checkpoint and a square block of side
$0.25\min(H,W)$ ($4.9\%$ and $4.8\%$ of the image). At $\eta=1$ the block receives $96.9\%$ (CLIC)
and $96.3\%$ (DIV2K) of the message bits, a concentration of $19.9\times$ and $20.2\times$ its area
share (median; the ceiling is $1/\text{area}\approx20.5\times$), with at least $90\%$ of the bits
inside the block on $95\%$ and $96\%$ of the images and no dependence on the block's position
($19.5$--$21.0\times$ across the five placements). In-block message bits are strictly
non-decreasing in $\eta$ on every image of both sets. From $\eta=0$ to $1$, in-block PSNR rises by
$9.3$\,dB (CLIC) and $9.8$\,dB (DIV2K) at the median, while background PSNR changes by
$+0.03$\,dB on both sets.

\subsection{Auxiliary-decoder versus direct-output supervision}
\label{app:aux-ablation}

In \flare{}, the pointwise component $\mathfrak{d}$ is squared error. We assign AEIC-ME's
scalar full-reference regularizers---LPIPS and CLIP in pretraining, and DISTS and CLIP in
adversarial finetuning---to $\Delta_{\mathrm{G}}$; the adversarial loss realizes the separate
distributional perception term. This is an implementation choice rather than a unique
decomposition. Other distortion measures may admit alternative spatial decompositions or motivate
different pointwise components; we leave their systematic design to future work.

For Fig.~\ref{fig:aux-vs-direct}, we fine-tune variants with auxiliary-decoder supervision and
direct-output supervision
from the same initialization and evaluate them on Kodak24 under the uniform excess fidelity-need
field $\breve{\mathfrak{n}}(u)=\eta^3$. Thus, every location requests the same additional fidelity, and
$\eta$ parameterizes the supplied field rather than the codec. \rev{The two variants are
designs~(iii) and~(iv) of Appendix~\ref{app:roi-designs}, so they differ only in supervision. With
the field off they are the same codec (patch-FID $53.1$ vs.\ $53.3$, DISTS $0.089$ vs.\ $0.088$).
At $\eta=1$, direct output supervision obtains $33.33$~dB rather than $31.97$~dB, but is worse in
LPIPS ($0.046$ vs.\ $0.035$), DISTS ($0.050$ vs.\ $0.032$), and patch-FID ($23.6$ vs.\ $17.9$),
despite using slightly more rate ($0.934$ vs.\ $0.884$~bpp). Across the sweep, the
auxiliary-decoder variant improves all four metrics monotonically, whereas DISTS and patch-FID
under direct output supervision reach their best values at $\eta=0.6$ and then worsen.}

\section{Application-Specific Evaluation}
\label{app:tasks}

We evaluate whether a \emph{task-specific} excess fidelity-need field lets \flare{} preserve the
source content a downstream recognizer must read, under a matched-rate comparison against general
codecs. The purpose is to show that the field interface accommodates such extended scenarios
without retraining, not to establish end-to-end codec superiority in them. The experiments are
scoped to small target regions, where a codec that prices distortion uniformly must raise the rate
of the whole image to give the region enough bits, so the rate saved by allocating fidelity to the
region alone is largest; the competitors are not given a region input (see \emph{Competitors}
below).

\noindent\textbf{Tasks, data, and ground truth.} Three forced-recognition tasks, $100$ images each:
(i)~\textbf{license plate} on CCPD~\citep{xu2018ccpd}, ground-truth plate string and box decoded from
the CCPD filename; (ii)~\textbf{face identity} on COCO images containing detected faces (no
face-size filter, so many small faces); (iii)~\textbf{logo brand} on LogoDet-3K~\citep{wang2020logodet}
with box and brand annotations. Because the benefit depends on region size
(Sec.~\ref{sec:exp-tasks}), for plate and logo we additionally report the $100$ \emph{smallest}-ROI
images (plate longest side $102$--$139$\,px; logo primary-mark $\approx\!20$\,px).

\noindent\textbf{Excess fidelity-need field.} The field is a binary region-of-interest indicator (union of
task boxes $=1$, background $=0$) scaled by the dial, $\breve{\mathfrak n}=\eta^{3}\cdot\mathbf 1[\text{ROI}]$,
with $\eta\in\{0,0.2,0.4,0.6,0.8,1.0\}$; $\eta{=}0$ is the realism floor (no excess). We run three operating points
$\lambda_{\mathrm{rate}}\in\{16,8,4\}$ giving an $\eta\times\lambda$ grid. The inference regime matches
the rest of the paper (symmetric field padding, activation mask, and message gate as in
Appendix~\ref{app:training}); rate accounting follows Appendix~\ref{app:repro}.

\noindent\textbf{Recognizers (forced readout).} Applied to each reconstruction on the GT box:
HyperLPR3 for plates (alphanumeric character accuracy and exact-string match vs.\ the CCPD string;
the original scores $1.00$ exact); InsightFace ArcFace for faces (cosine of the recon embedding,
landmark-aligned on the GT face, to the original embedding---a forced identity-preservation measure);
and a ResNet-50 brand classifier ($2486$ classes, $88.9\%$ clean top-1) for logos (forced top-1/top-5
on the GT crop).

\noindent\textbf{Competitors.} AEIC-ME, OneDC, MS-ILLM, and VTM compress the \emph{whole} image (no ROI
field) and are swept to bracket \flare{}'s per-image rate; the same recognizer scores every
reconstruction. This experiment characterizes the interface rather than the codec alone: \flare{}
receives the task region at the encoder (dataset boxes for plates and logos, an off-the-shelf face
detector run on the source for faces), whereas the competitors have no region input. It shows what a
task field achieves at these rates, not that \flare{} would outperform a codec equipped with its own ROI
mechanism, such as VTM with block-level delta-QP.

\begin{figure}[t]
  \centering
  \begin{subfigure}[b]{0.33\linewidth}\includegraphics[width=\linewidth]{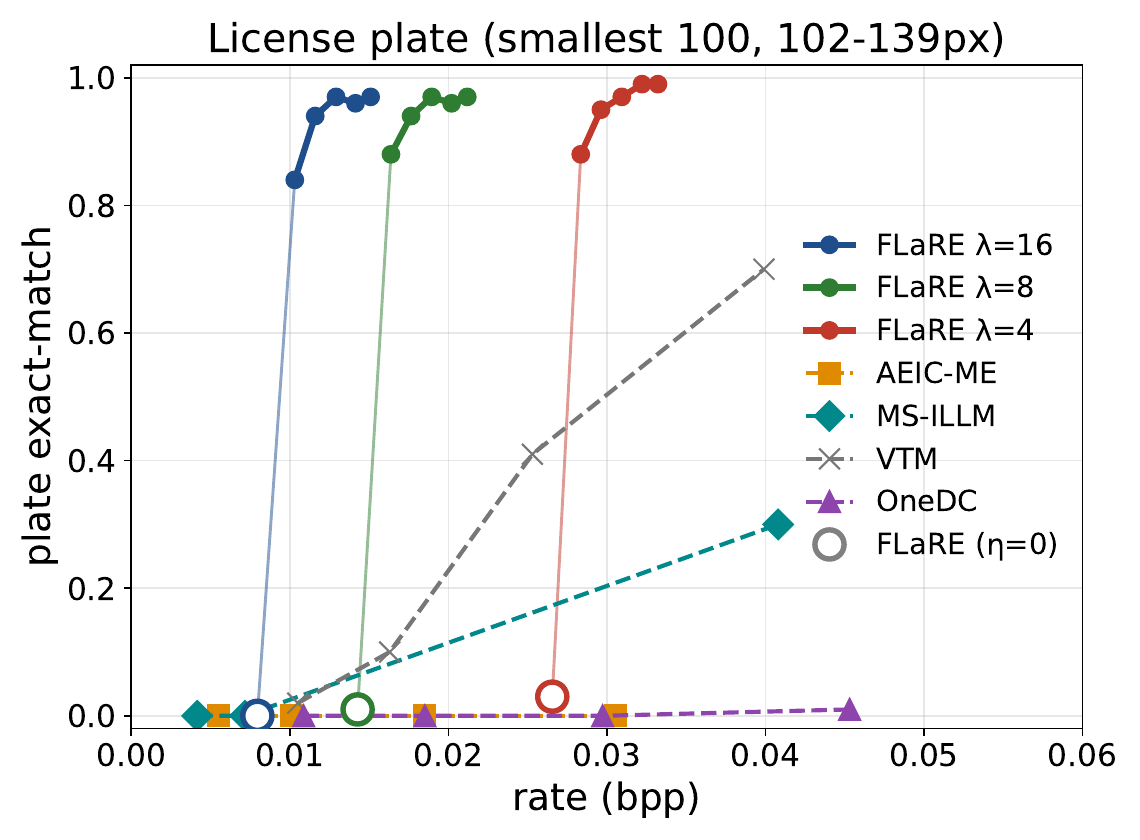}
    \caption{Plate (smallest 100)}\end{subfigure}\hfill
  \begin{subfigure}[b]{0.33\linewidth}\includegraphics[width=\linewidth]{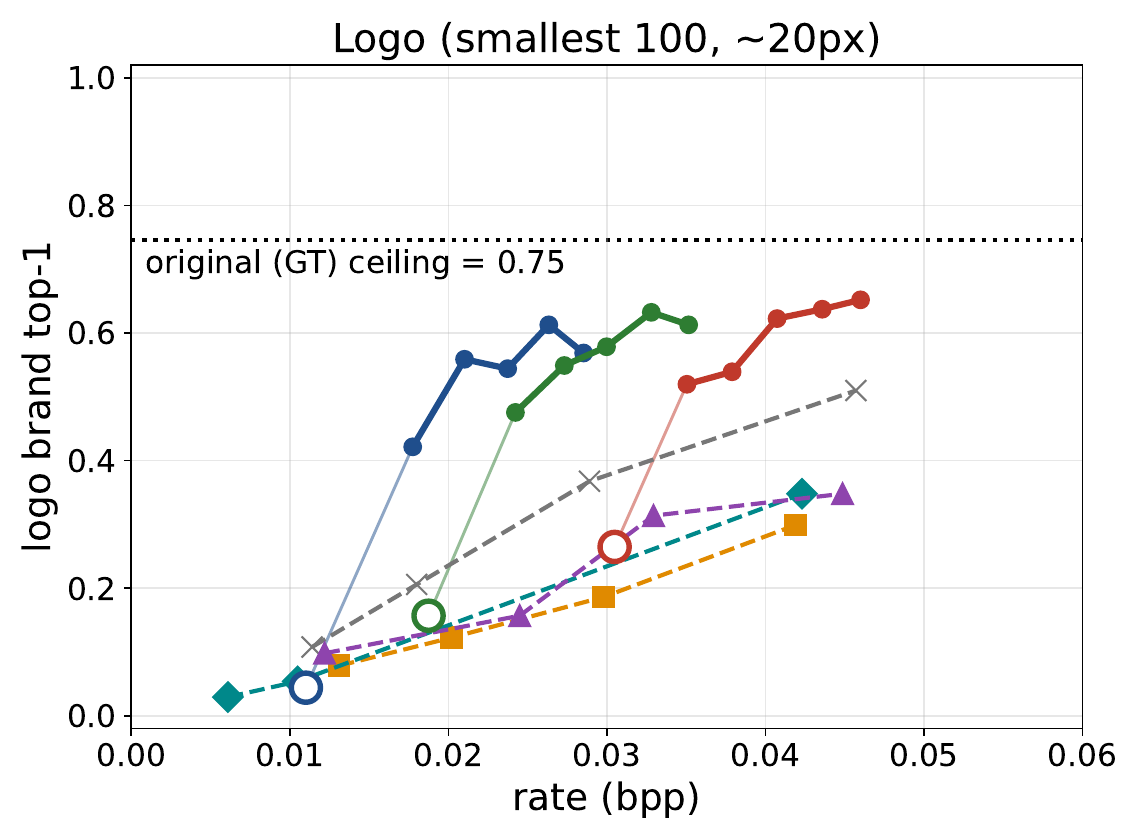}
    \caption{Logo (smallest 100)}\end{subfigure}\hfill
  \begin{subfigure}[b]{0.33\linewidth}\includegraphics[width=\linewidth]{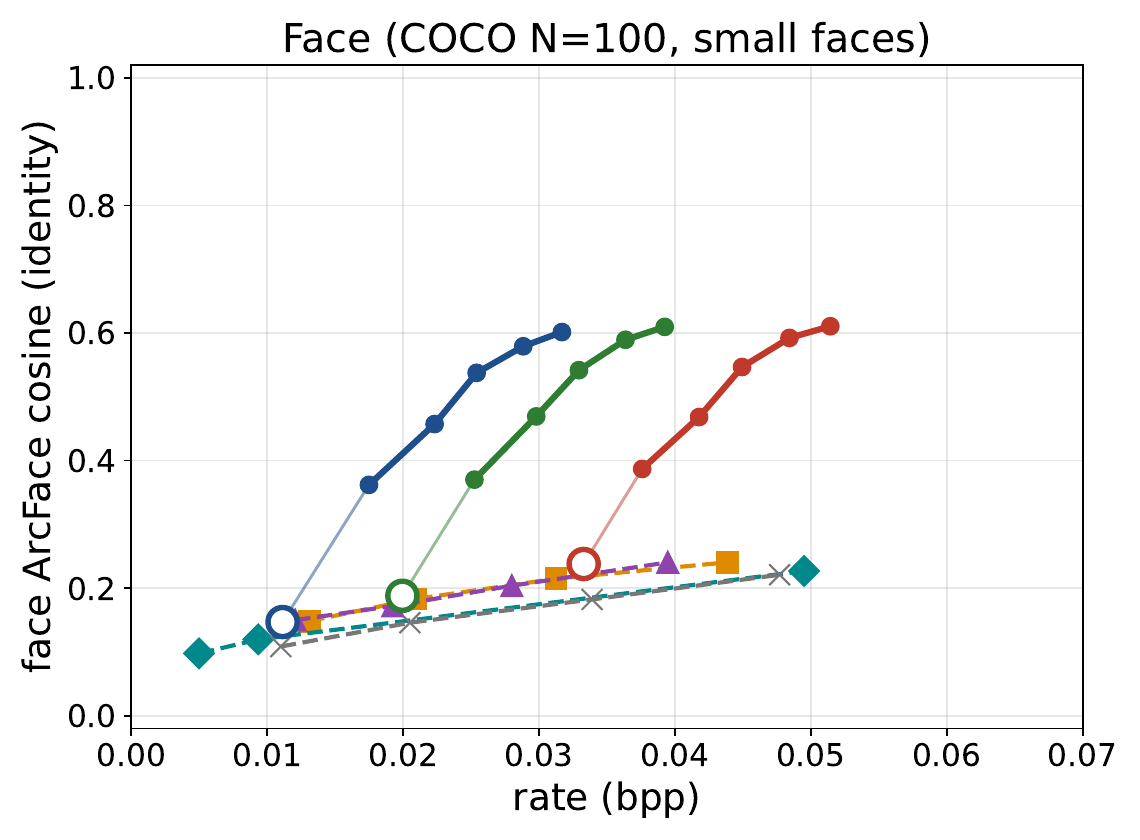}
    \caption{Face (COCO)}\end{subfigure}
  \caption{\textbf{Rate vs.\ downstream recognition} for \flare{} (three $\lambda$ operating points, $\eta$
  sweep; open marker $=$ realism floor $\eta{=}0$) against rate-matched AEIC-ME, OneDC, MS-ILLM, and
  VTM. \flare{} reaches recognition at far lower rate on the small-region tasks.}
  \label{fig:task-curves}
\end{figure}

\noindent\textbf{Results.} Fig.~\ref{fig:task-curves} reports rate vs.\ recognition. On the small-ROI
plate and logo sets and on faces, \flare{}'s realism floor ($\eta{=}0$, open markers) sits down among
the baselines, and turning on the excess field lifts recognition steeply: near $0.01$\,bpp \flare{}
reaches $0.84$ plate exact-match, whereas every rate-matched baseline (VTM, OneDC, AEIC-ME, and
MS-ILLM at its very-low-rate operating points) stays at $\le\!0.02$, and at $0.02$--$0.05$\,bpp
\flare{} preserves $2$--$3\times$ the face identity of any baseline.
On the smallest logos \flare{} leads by $2$--$4\times$ top-1 at matched rate.

\begin{figure}[t]
  \centering
  \includegraphics[width=\linewidth]{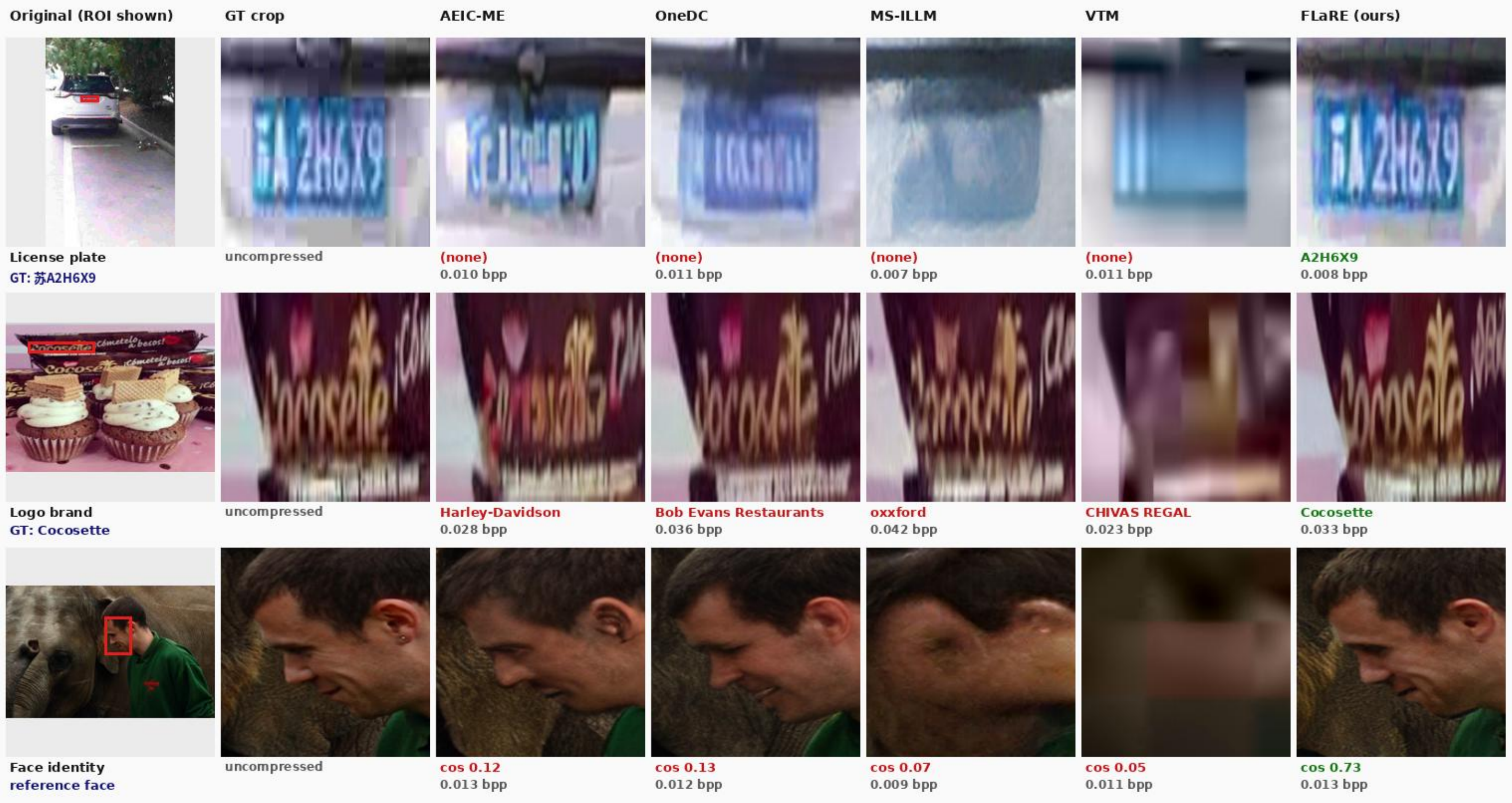}
  \caption{\textbf{Task-specific reconstructions at matched (or lower) rate.} \rev{For each
  scenario: the full image with the ROI, the uncompressed crop, the rate-matched baselines, and
  \flare{}. The competitors garble the task-critical content while \flare{} preserves it.}}
  \label{fig:task-recon}
\end{figure}

\section{Rate--Distortion Curves and BD-rate on the Subjective-Study Set}
\label{app:rdcurves}

\begin{figure}[t]
  \centering
  \includegraphics[width=\linewidth]{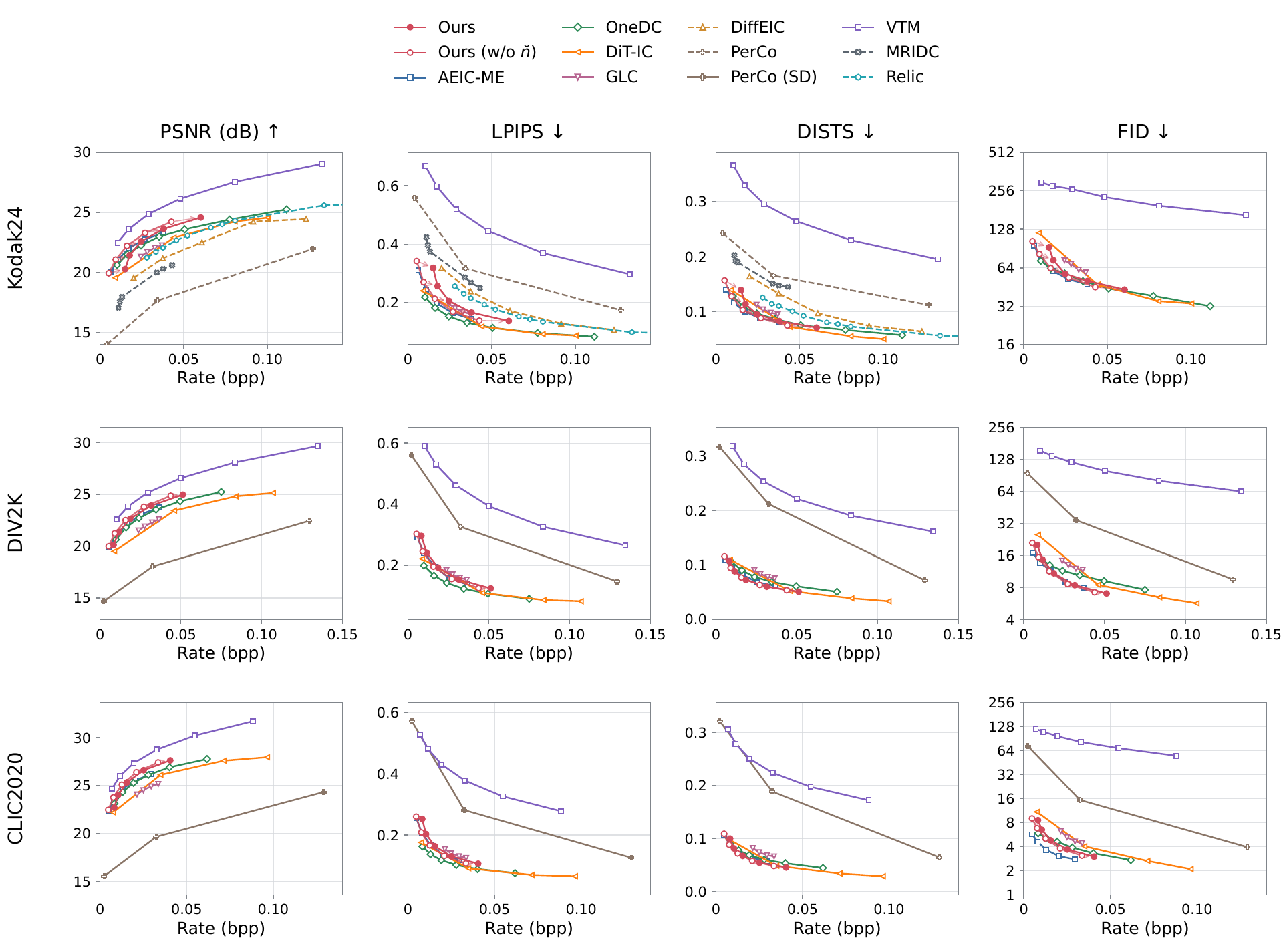}
  \caption{\textbf{Rate--quality comparisons on Kodak24, DIV2K, and CLIC2020.}
  \rev{Filled and open red markers are \flare{} with the study field and at zero excess, joined at
  identical weights. Dashed Kodak curves are published or digitized literature results, whose
  protocols are not harmonized with ours.}}
  \label{fig:ybase-d0}
\end{figure}

To complement the matched-rate subjective study (Appendix~\ref{app:subjective}), we report full
rate--distortion (RD) behavior on the exact 40-image set used for the human study
(Kodak24~\citep{kodak} plus 16 native-resolution JPEG-AI images), evaluated with objective
metrics across the whole rate range. \flare{} is instantiated at five operating points from the
same DeepGaze-based excess fidelity-need field construction as the subjective stimuli, with
$\lambda\!\in\!\{2,4,8,16,32\}$; because the lowest-rate operating point
($\lambda\!=\!32$, $\approx0.0136$~bpp) sits below the useful quality
range of the perceptual metrics and destabilizes the polynomial BD-rate fit, we exclude it from
the curves and the BD-rate integration, leaving four \flare{} points spanning
$0.0166$--$0.0584$~bpp (including color statistics). Rates include the \emph{real} entropy-coded
payload and required color-correction statistics, retaining the original container conventions of
the baseline runs; Kodak images are
coded without tiling. \rev{On DIV2K and CLIC, \flare{} and AEIC-ME are decoded with the same
tiled protocol above $768^2$ as in Appendix~\ref{app:attribution}.} \rev{The other baselines run in their own released inference settings. In
Fig.~\ref{fig:ybase-d0} the DIV2K and CLIC rates include container and required side-information
bytes, the earlier Kodak baseline results keep their original accounting including the
entropy-estimated GLC rate, and both \flare{} curves on Kodak use real payload bytes; GLC on
DIV2K and CLIC is run with a local rANS implementation and the released weights, PerCo (SD) is a
separate implementation from the published PerCo curve, and DiT-IC is run locally from its four
released checkpoints with real entropy coding at native resolution.} Competitors are the neural realism codecs AEIC-ME and OneDC, the
generative codecs MS-ILLM~\citep{muckley2023msillm} and GLC~\citep{jia2024glc}, and the VVC intra
anchor (VTM)~\citep{bross2021vvc}. Multi-step diffusion codecs (PerCo, DiffEIC, DiffC) are not
included in this 40-image comparison: OneDC and AEIC-ME report the strongest results among
generative codecs at these rates, including over multi-step samplers, and StableCodec, the
predecessor of AEIC-ME by the same authors, is superseded by it over $0.005$--$0.035$\,bpp; the
multi-step codecs appear on the complexity axis of Table~\ref{tab:complexity} and in the
qualitative comparison of Fig.~\ref{fig:teaser}. Among the recent one-step codecs of
Sec.~\ref{sec:related}, DiT-IC~\citep{shi2026ditic} is the only one with released weights and is
compared on Kodak, DIV2K, and CLIC in Fig.~\ref{fig:ybase-d0}; CADC~\citep{sheng2026cadc} has no
public implementation, and the SODEC repository~\citep{chen2026sodec} contains neither code nor
checkpoints at the time of writing, so neither can be run at our operating points. AGDL~\citep{zhang2021agdl}
is likewise not compared: its repository contains no code or weights, and it refines a JPEG base
layer at $0.16$--$0.24$\,bpp toward ROI PSNR, an order of magnitude above our rates and without a
realism objective. We report PSNR and, for perceptual fidelity, LPIPS~\citep{zhang2018lpips},
DISTS~\citep{ding2020dists}, and a patch-FID (``FID'') computed over $256\times256$ crops. On this
40-image set the patch-FID is estimated from a few hundred crops, far fewer than the $2048$-dimensional
Inception feature space, so its absolute values and the rate savings derived from it carry
substantial finite-sample noise; we report it for completeness. The RD panels
are drawn on a log-rate axis restricted to a window that tightly brackets \flare{}'s operating
range, so that the comparison is read at the rates where \flare{} actually operates rather than
being dominated by the far higher-rate regimes of VTM and MS-ILLM.

\begin{figure*}[t]
  \centering
  \begin{minipage}{0.48\textwidth}\centering
    \includegraphics[width=\linewidth]{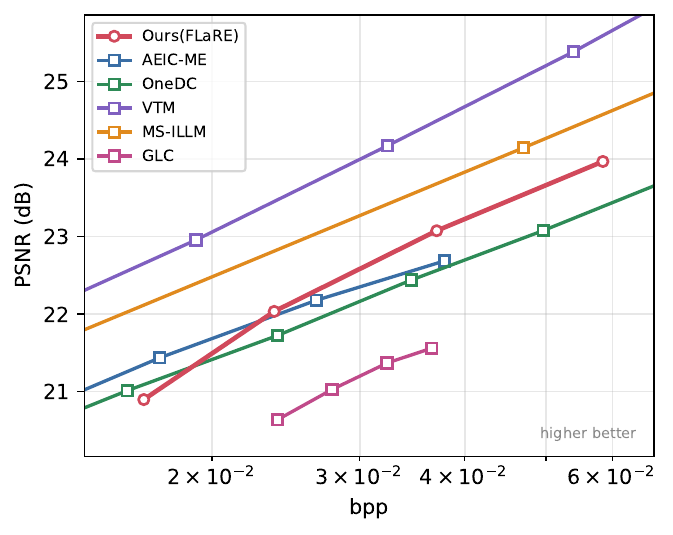}\\[-1pt]{\small (a) PSNR $\uparrow$}
  \end{minipage}\hfill
  \begin{minipage}{0.48\textwidth}\centering
    \includegraphics[width=\linewidth]{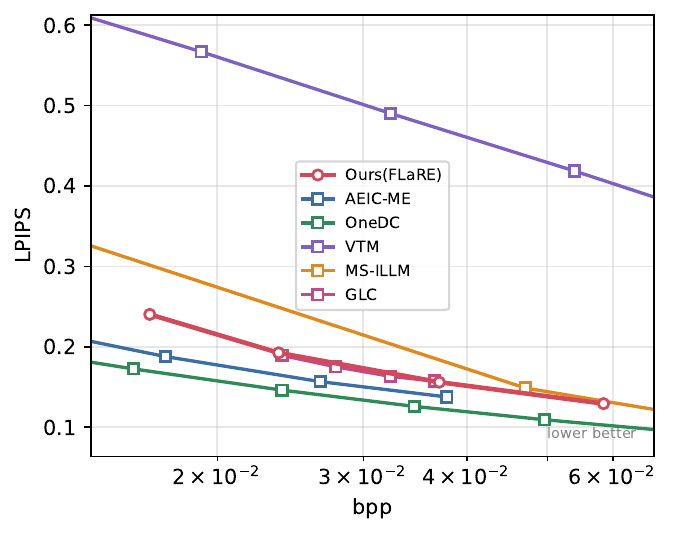}\\[-1pt]{\small (b) LPIPS $\downarrow$}
  \end{minipage}

  \vspace{4pt}
  \begin{minipage}{0.48\textwidth}\centering
    \includegraphics[width=\linewidth]{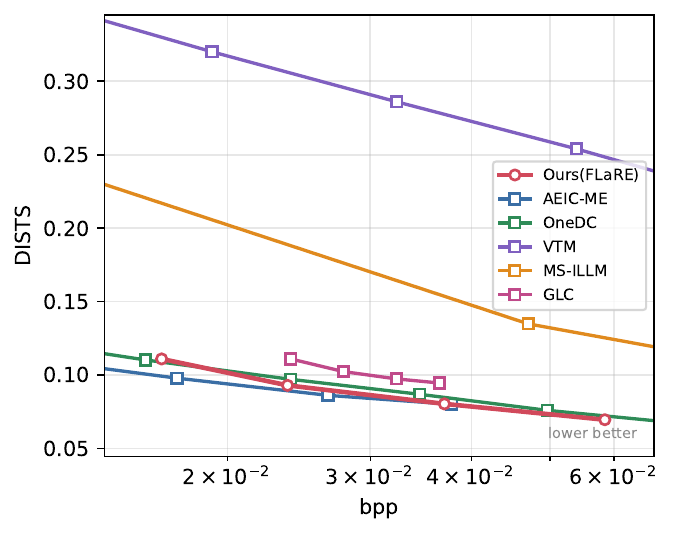}\\[-1pt]{\small (c) DISTS $\downarrow$}
  \end{minipage}\hfill
  \begin{minipage}{0.48\textwidth}\centering
    \includegraphics[width=\linewidth]{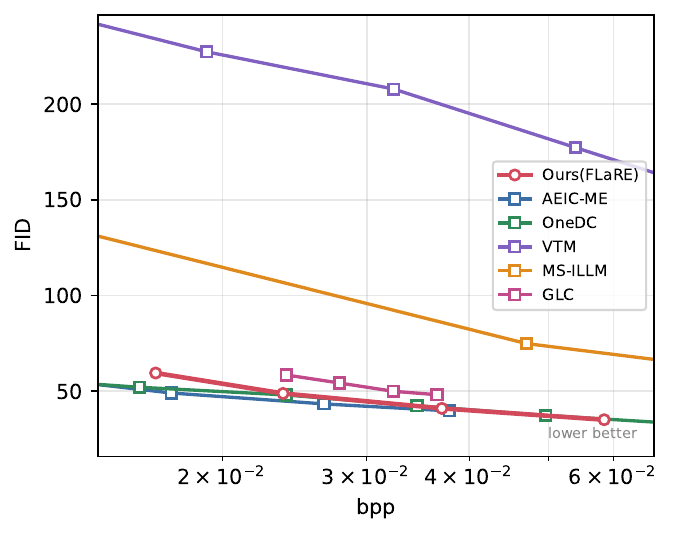}\\[-1pt]{\small (d) FID $\downarrow$}
  \end{minipage}
  \caption{\rev{Per-metric rate--quality curves on the 40-image subjective set, with \flare{} as
    the anchor (red).}}
  \label{fig:app-rd}
\end{figure*}

\begin{figure}[t]
  \centering
  \includegraphics[width=0.6\linewidth]{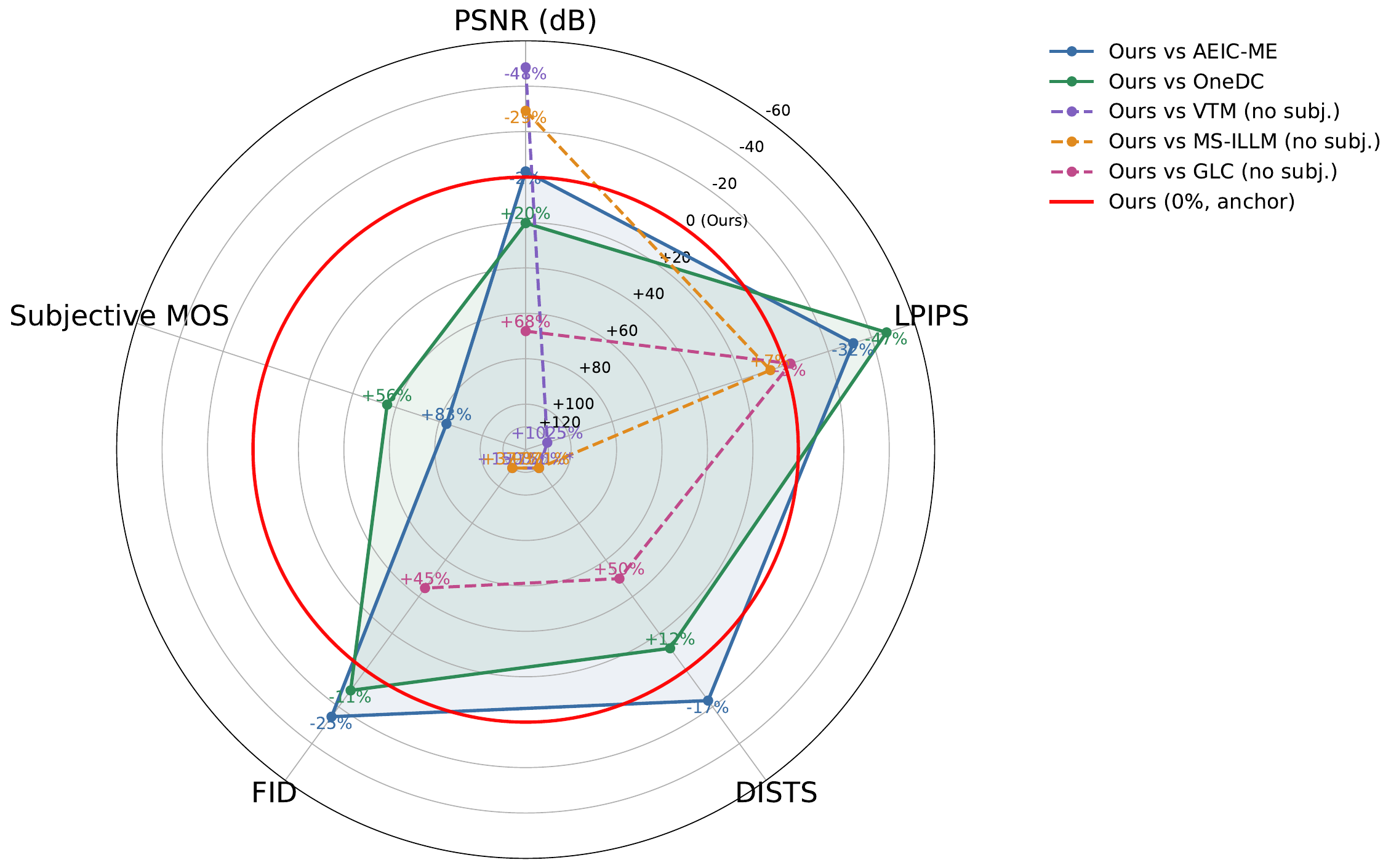}
  \caption{\rev{BD-rate radar with \flare{} as the anchor: each axis is a competitor's BD-rate
    relative to \flare{}, so the red ring is parity and \flare{}-advantage lies toward the centre.
    The subjective axis exists only for AEIC-ME and OneDC (solid). ``$*$'' marks axes whose quality
    ranges do not overlap.}}
  \label{fig:app-radar}
\end{figure}

\begin{table}[t]
  \centering\small
  \caption{\rev{BD-rate ($\%$) of each competitor relative to \flare{} on the 40-image subjective
    set; the last column is the two-point rate saving on MOS, not a BD-rate. Positive $=$ \flare{}
    better. ``$*$'': quality ranges do not overlap. ``--'': no subjective point.}}
  \label{tab:app-bdrate}
  \begin{tabular}{lrrrrr}
    \toprule
    Competitor & PSNR & LPIPS & DISTS & FID & Subjective MOS (two-point)\\
    \midrule
    AEIC-ME & $-2.5$   & $-31.6$  & $-16.6$   & $-25.4$   & $+83.4$\\
    OneDC   & $+20.2$  & $-47.0$  & $+11.9$   & $-11.1$   & $+55.9$\\
    VTM     & $-48.3$  & $+1025$  & $+150^{*}$& $+150^{*}$& --\\
    MS-ILLM & $-29.2$  & $+6.7$   & $+371.1$  & $+376.8$  & --\\
    GLC     & $+67.8$  & $-2.5$   & $+49.8$   & $+44.6$   & --\\
    \bottomrule
  \end{tabular}
\end{table}

\begin{table}[htbp]
  \centering\small\color{black}
  \setlength{\tabcolsep}{4.5pt}
  \caption{Quality inside the study field's active cells at the two matched study rates, for every
  baseline. Region LPIPS and DISTS are measured on a reconstruction composited with the source
  outside the region, so no background enters them. GLC does not reach the low-rate point.}
  \label{tab:region-psnr-baselines}
  \begin{tabular}{lcccccc}
    \toprule
    & \multicolumn{3}{c}{$\approx0.016$\,bpp} & \multicolumn{3}{c}{$\approx0.037$\,bpp}\\
    \cmidrule(lr){2-4}\cmidrule(l){5-7}
    & PSNR & LPIPS & DISTS & PSNR & LPIPS & DISTS \\
    \midrule
    AEIC-ME & 18.50 & 0.167 & 0.110 & 19.62 & 0.123 & 0.091 \\
    OneDC & 18.00 & 0.167 & 0.111 & 19.50 & 0.116 & 0.089 \\
    DiT-IC & 17.02 & 0.201 & 0.129 & 18.76 & 0.126 & 0.095 \\
    VTM & 19.85 & 0.504 & 0.204 & 21.94 & 0.365 & 0.173 \\
    MS-ILLM & 19.36 & 0.306 & 0.163 & 20.90 & 0.185 & 0.127 \\
    GLC & --- & --- & --- & 18.34 & 0.162 & 0.104 \\
    \midrule
    \flare{}, zero field, same bpp & 18.88 & 0.170 & 0.109 & 20.51 & 0.120 & 0.088 \\
    \flare{}, study field & \textbf{22.18} & \textbf{0.095} & \textbf{0.081} & \textbf{24.56} & \textbf{0.061} & \textbf{0.064} \\
    \bottomrule
  \end{tabular}
\end{table}

The radar (Fig.~\ref{fig:app-radar}) and Table~\ref{tab:app-bdrate} summarize these curves as
BD-rate against \flare{} on the objective axes. The subjective study provides only two points per
codec, so the standard four-point cubic BD-rate procedure does not apply; for the subjective
axis we connect each codec's two points linearly in log-rate, integrate the horizontal rate
difference over the MOS range common to both codecs, and report the average, which we call the
\emph{two-point rate saving}. The picture is deliberately honest: on full-frame objective metrics
\flare{} trades wins and losses with the realism codecs (e.g., \flare{} needs less rate than OneDC
at equal PSNR but AEIC-ME edges \flare{} on LPIPS/DISTS/FID), and against the high-rate VTM and
MS-ILLM anchors the objective comparison is partly out of overlap. The decisive axis is the
subjective one: at matched rate, human observers prefer \flare{} by a large margin, corresponding
to a two-point rate saving of $+83.4\%$ over AEIC-ME and $+55.9\%$ over OneDC (overlap-only, no
extrapolation). In other words, the rate that \flare{} redirects toward attention-salient
fidelity yields perceptual quality that whole-image metrics understate but observers clearly
register.

\rev{\noindent\textbf{Reading Fig.~\ref{fig:ybase-d0}.} The same picture holds on the three larger
sets. \flare{} is not ahead of the realism codecs on the whole-image panels, and we do not read
that as a shortfall: a codec that concentrates its rate on a few percent of the pixels cannot show
that rate in a whole-image average, and the open red markers make the point directly --- with the
field switched off, at the same weights, \flare{} tracks AEIC-ME, so the gap on the field-on curves
is the price of the excess rate and not a loss of that codec's quality. Where that rate goes is what
Sec.~\ref{sec:exp-baselines} and Table~\ref{tab:region-psnr-baselines} report. The dashed Kodak
curves are digitized or published numbers whose protocols are not harmonized with ours, so they
indicate position rather than support a ranking.}

\section{Channel split improves optimization under a mathematically identical objective}
\label{app:split-optim}

This appendix isolates the effect of the base/message \emph{channel split}
(Sec.~\ref{sec:latent-roles}) from any difference in the training objective, and shows that the
split alone yields a better optimum.

\noindent\textbf{Setup.} We compare two architectures finetuned from their respective
$370\text{k}$-step pretrains: \flare{} (the 48/272 split of Eq.~\ref{eq:latent-partition}) and
a \emph{no-split} ablation in which the entire 320-channel latent is one message group---the
scale network acts on all channels, there is no gate on the coded path, and only the training-only
auxiliary-decoder input is gated by the excess fidelity-need field. Crucially, we make the two
\emph{training objectives
mathematically identical}. The deployed loss (adversarial term aside) is
$L=R+\lambda_{\ell_2}\ell_2+\lambda_{\mathrm{D}}\mathrm{DISTS}+\lambda_{\mathrm{C}}\mathrm{CLIP}
+A\,\mathrm{MSE}_{\mathrm{aux}}$.
We set the rate weight to unity, so \flare{}'s groupwise rate $R(\ybase)+R(\ymsg)$ equals the
no-split total rate $R$; and we set a common excess-fidelity weight
$A=\lambda_{\mathrm{fid}}\cdot255^{2}$ shared by both models. All other terms, hyperparameters,
data, and schedule are identical; only the architecture differs. We evaluate on a held-out set the
\emph{adv-excluded} objective (the adversarial term uses a per-model discriminator and is not
comparable across runs), driving each model with excess fidelity-need fields drawn from the training
distribution.
\rev{Unlike the design comparison of Appendix~\ref{app:roi-designs}, this contrasts one
objective-identical pair rather than a ladder, so the numbers of the two appendices are not
interchangeable.}

\begin{figure}[t]
  \centering
  \includegraphics[width=0.4\linewidth]{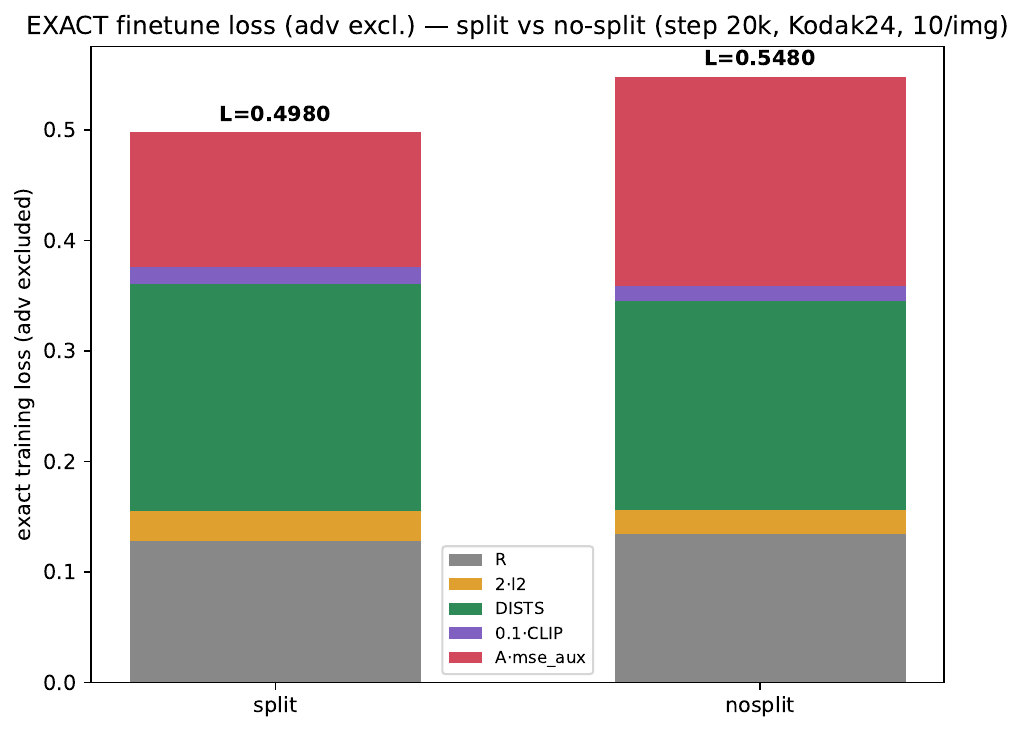}
  \caption{\textbf{Identical-objective loss (adv excluded), held-out, term-decomposed.} The split
    reaches a lower total loss; the gap is dominated by the auxiliary reconstruction distortion
    $A\cdot\mathrm{MSE}_{\mathrm{aux}}$ while the no-split model spends slightly less on the global
    perception terms at the cost of more rate.}
  \label{fig:split-loss}
\end{figure}

\begin{figure}[t]
  \centering
  \includegraphics[width=\linewidth]{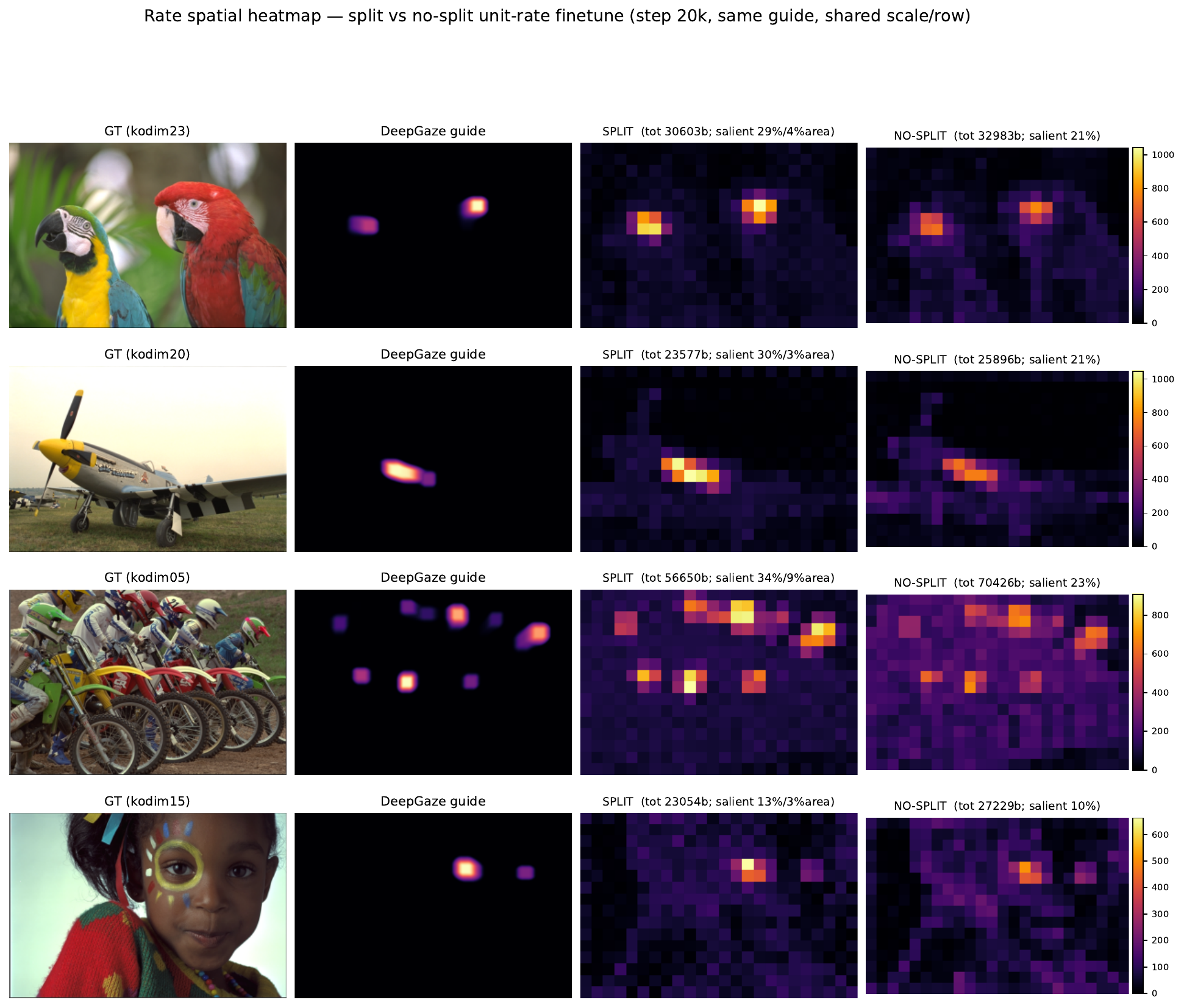}
  \caption{\textbf{Spatial rate allocation (same excess fidelity-need field, shared scale per row).}
    The split concentrates coded bits on the requested regions; the no-split model spreads rate into
    the background and codes more bits in total (per-panel: total bits and target-region bit share).}
  \label{fig:split-heatmap}
\end{figure}

\begin{figure}[t]
  \centering
  \includegraphics[width=\linewidth]{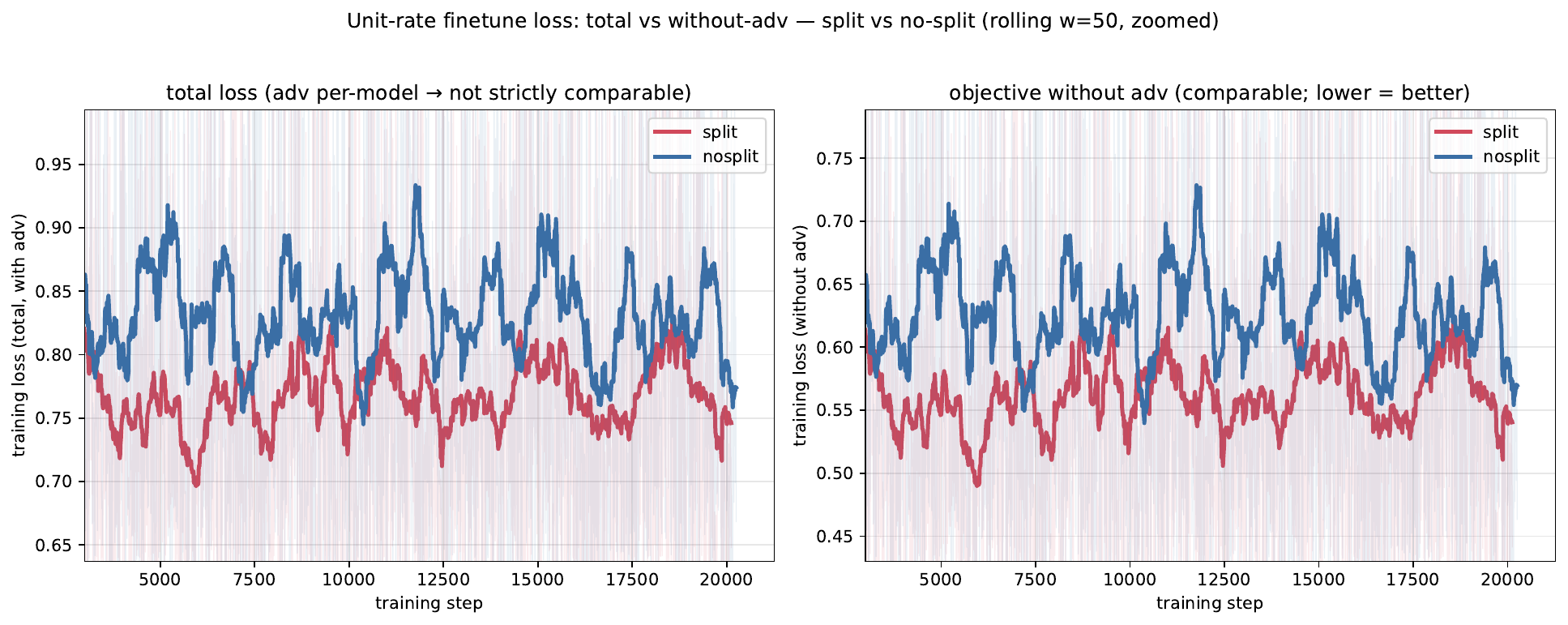}
  \caption{\textbf{Training-loss trajectory} (left: total; right: adversarial term excluded;
    rolling mean). The split loss stays below the no-split loss throughout, and the gap widens with
    training.}
  \label{fig:split-traj}
\end{figure}

\noindent\textbf{Phenomenon.} Under this identical objective, the split model attains a lower loss.
Fig.~\ref{fig:split-loss} (held-out, term-decomposed) gives $L_{\text{split}}\!<\!L_{\text{no-split}}$
($0.498$ vs.\ $0.548$ at $20\text{k}$ steps), and Fig.~\ref{fig:split-traj} shows the split loss
below the no-split loss throughout training---both with and without the adversarial term---with the
gap \emph{widening} as training proceeds ($0.044\!\to\!0.050$ from $10\text{k}$ to $20\text{k}$).
Spatially (Fig.~\ref{fig:split-heatmap}), the split concentrates \rev{the total rate} on
the regions selected by the excess fidelity-need field (the region takes \rev{$\approx\!29$--$34\%$ of
all coded bits} on a $\approx\!3$--$9\%$ area),
whereas the no-split model spreads rate into the background and codes more bits in total (e.g.,
$70.5\text{k}$ vs.\ $56.1\text{k}$ on kodim05).

\noindent\textbf{Cause.} Decomposing the loss gap term-by-term (Fig.~\ref{fig:split-loss}), the
advantage is dominated by the auxiliary reconstruction distortion $A\,\mathrm{MSE}_{\mathrm{aux}}$: the split's
coded latent conveys source fidelity in the requested region far more efficiently (lower aux MSE) at
\emph{less} rate, conceding only a small amount on the global perception terms
($\ell_2$/DISTS/CLIP). Mechanistically, $\ymsg$ specializes in source-specific fidelity through
scaling and gating by the excess fidelity-need field, while $\ybase$ remains always coded and is not
directly scaled or gated by that field. Both groups still contribute to the delivered reconstruction and receive
floor supervision; the distinction is architectural, not a mapping of the objective-level floor and
excess to separate latent groups. The no-split model instead uses one latent for both the global
reconstruction/perception objective and the requested excess fidelity. Because its coded path has no
gate, it cannot switch background rate off and spends $0.093$ vs.\ $0.069$~bpp even when the excess
fidelity-need field is zero, yielding worse fidelity per bit. The comparison therefore contrasts
the split together with the coded-path gate it enables against a single ungated group; the gate
presupposes the split, since only a separate message group can be switched off without removing
the base code, so the two are not separable ablation factors here. Hence, although the objectives
are mathematically identical, the split provides an inductive/optimization structure that reaches a
better optimum---justifying the channel split of Sec.~\ref{sec:latent-roles} on optimization, not
merely interface, grounds.

\section{\texorpdfstring{\rev{Controlled Comparison of Region-Conditioning Designs}}{Controlled Comparison of Region-Conditioning Designs}}
\label{app:roi-designs}
\begingroup\color{black}
This appendix gives the protocol and the full numbers behind Sec.~\ref{sec:exp-roi-designs}.

\noindent\textbf{Designs.} All four variants share the same architecture and differ only in how the
excess fidelity-need field is used. (i)~\emph{Field in the training loss only}: the field weights
the pointwise distortion during training and is not an input, so the trained codec has no field
interface at inference; it is the same-codec surrogate for region-weighted losses such as
PICO~\citep{tatwawadi2026pico}. (ii)~\emph{Field as a codec input}: the field is given to the
codec and scales the latent; there is no base/message split and no gate on the coded path.
(iii)~\emph{Channel split and gate}: the partition of Eq.~\ref{eq:latent-partition} with the
field-driven gate on the message group, supervised on the delivered reconstruction.
(iv)~\emph{Auxiliary decoder}: (iii) plus the training-only auxiliary decoder of
Sec.~\ref{sec:aux-decoder}, i.e.\ \flare{}. Every variant is finetuned from the same pretrained
model with the same rate weight, the same schedule, and the same loss, including the adversarial
term, which is not weakened inside the region for any of them.

\noindent\textbf{Protocol.} LPIPS, DISTS, and FID are defined on an image through feature maps
with spatial support, so shutting the surrounding image out of the measurement leaves no option but
to cut a patch and evaluate it there. Measuring an irregular region inside that patch brings the
same problem back, since every value would again draw on the pixels around it. We therefore make
the region itself a patch: the $128$-pixel block anchored at the field's peak ($4\times4$ cells of
the $32$-pixel gate grid). The side is $128$ pixels so that the block is a whole number of gate
cells and its area is comparable to the area the study field marks as active ($4.2\%$ of a Kodak
image). Region PSNR, LPIPS, and DISTS are computed on that crop
against the corresponding source crop, and region FID is the patch-FID over the same crops; region HF is the mean over images of the ratio of high-frequency energy
in the block to the source's; concentration is the region's share of the coded latent bits, floor
and message together, divided by its share
of the pixels. Rates are entropy-model estimates, and gated models are measured at a shared gate
threshold. Matched comparisons are read off the set-mean curves at a common rate, as plotted, not
per image. Design~(i) has no field input and therefore no dial, so it is trained at two rate
weights and interpolated linearly between the two operating points. Fig.~\ref{fig:roi-rd-inregion}
plots every region metric on that in-region rate axis.

\begin{table}[t]
  \centering\scriptsize\color{black}
  \setlength{\tabcolsep}{3.5pt}
  \caption{\textbf{In-region quality of four region-conditioning designs} (study set). The two
  blocks read every design's curve at a common total rate and at a common in-region rate.
  Concentration is the region's share of the bits over its share of the pixels, HF its
  high-frequency energy relative to the source.}
  \label{tab:roi-designs}
  \begin{tabular}{lcccccccc}
    \toprule
     & Total & In-region & Concen- & \multicolumn{5}{c}{Region}\\
    \cmidrule(l){5-9}
    Design & bpp & bpp & tration & PSNR & LPIPS & DISTS & FID & HF\\
    \midrule
    \multicolumn{9}{l}{\textit{Matched total rate ($0.0611$\,bpp)}}\\
    (i) field in the training loss only & 0.0611 & 0.0862 & $1.9\times$ & 23.82 & 0.263 & 0.241 & 213.8 & 0.28\\
    (ii) $+$ field as a codec input & 0.0611 & 0.3343 & $6.0\times$ & 28.62 & 0.099 & 0.167 & 143.4 & 0.60\\
    (iii) $+$ channel split and gate & 0.0611 & 1.0109 & $18.9\times$ & \textbf{30.60} & 0.031 & 0.102 & 70.2 & 0.77\\
    (iv) $+$ auxiliary decoder ($=$ \flare{}) & 0.0611 & 1.0436 & $19.6\times$ & 28.89 & \textbf{0.025} & \textbf{0.082} & \textbf{55.5} & \textbf{1.06}\\
    \midrule
    \multicolumn{9}{l}{\textit{Matched in-region rate ($0.40$\,bpp)}}\\
    (ii) $+$ field as a codec input & 0.0651 & 0.4000 & $6.7\times$ & \textbf{29.17} & 0.101 & 0.174 & 155.1 & 0.62\\
    (iii) $+$ channel split and gate & 0.0404 & 0.4000 & $11.3\times$ & 27.87 & 0.057 & 0.113 & 75.6 & 0.71\\
    (iv) $+$ auxiliary decoder ($=$ \flare{}) & 0.0393 & 0.4000 & $11.6\times$ & 26.98 & \textbf{0.046} & \textbf{0.104} & \textbf{67.6} & \textbf{0.94}\\
    \bottomrule
  \end{tabular}
\end{table}

\begin{table}[htbp]
  \centering\small\color{black}
  \setlength{\tabcolsep}{5pt}
  \caption{\textbf{Bit allocation as the field strength $a=\eta^{3}$ opens from $0$ to $1$} (study
  set, six dial settings). In-region and background bpp are the entropy-model bits of the cells
  inside and outside the region divided by the pixel count of that part. Design~(i) takes no field
  and is listed at its two operating points instead.}
  \label{tab:roi-alloc}
  \begin{tabular}{lccc c}
    \toprule
    Design & In-region bpp & Background bpp & Background & Concen-\\
     & ($\eta=0\rightarrow1$) & ($\eta=0\rightarrow1$) & change & tration\\
    \midrule
    (i) field in the training loss only & 0.0710 / 0.1347 & 0.0416 / 0.0898 & --- & $1.9$ / $1.6\times$\\
    (ii) $+$ field as a codec input & $0.0494\rightarrow0.4583$ & $0.0449\rightarrow0.0524$ & $+16.7\%$ & $7.3\times$\\
    (iii) $+$ channel split and gate & $0.0427\rightarrow1.1006$ & $0.0236\rightarrow0.0237$ & $+0.4\%$ & $19.6\times$\\
    (iv) $+$ auxiliary decoder ($=$ \flare{}) & $0.0414\rightarrow1.0441$ & $0.0226\rightarrow0.0223$ & $-1.3\%$ & $19.6\times$\\
    \bottomrule
  \end{tabular}
\end{table}

\noindent\textbf{Design~(i) in the matched in-region block.} Design~(i) is absent from the bottom
block of Table~\ref{tab:roi-designs}: its in-region rate stays below where the other three designs
already are at their first dial setting, so there is no common in-region rate to read it at. Its
region quality is the lowest throughout the range it does cover
(Fig.~\ref{fig:roi-rd-inregion}).

\noindent\textbf{Fidelity and perceptual orderings disagree.} At the matched in-region rate of
Table~\ref{tab:roi-designs}, design~(ii) reaches the highest in-region PSNR ($29.17$\,dB, against
$27.87$ for (iii) and $26.98$ for (iv)) while being the furthest behind on every perceptual metric
of the same region, so in-region PSNR alone does not order these designs.

\begin{figure}[htbp]
  \centering\color{black}
  \includegraphics[width=\linewidth]{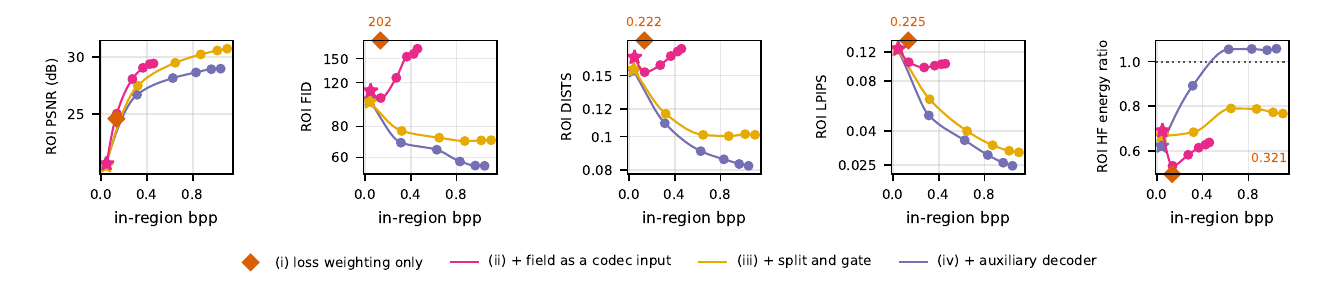}
  \caption{Study set: in-region quality against the rate spent inside the region.}
  \label{fig:roi-rd-inregion}
\end{figure}

\noindent\textbf{Bit allocation.} Table~\ref{tab:roi-alloc} separates the two things the field can
do. Only the ungated design (ii) lets the background rate grow with the field; once the latent is
split and gated, the dial can be opened to its maximum with the background essentially unchanged,
and the in-region rate spans more than an order of magnitude. Per unit of field strength, the
background rate moves by $0.0212$ of the in-region rate for (ii) and by $0.0003$ for (iii) and
$0.0002$ for (iv). This is the mechanism behind the concentration figures in
Table~\ref{tab:roi-designs}.

\begin{table}[htbp]
  \centering\small\color{black}
  \setlength{\tabcolsep}{4pt}
  \caption{\textbf{Auxiliary-decoder versus direct-output supervision under the sparse field},
  region metrics at each dial setting; each cell is \emph{auxiliary / direct}. Bold marks a value
  worse than the same model's value at the previous setting, where more rate in the region yields
  less perceptual quality.}
  \label{tab:aux-vs-direct-sparse}
  \begin{tabular}{lcccccc}
    \toprule
    & \multicolumn{2}{c}{Study set ($40$)} & \multicolumn{2}{c}{DIV2K val. ($100$)} & \multicolumn{2}{c}{CLIC 2020 test ($428$)}\\
    \cmidrule(r){2-3}\cmidrule(lr){4-5}\cmidrule(l){6-7}
    $\eta$ & FID & DISTS & FID & DISTS & FID & DISTS\\
    \midrule
    $0$ (no field) & 102.5 / 100.4 & 0.155 / 0.156 & 88.7 / 87.1 & 0.168 / 0.168 & 35.6 / 34.1 & 0.155 / 0.155\\
    $0.2$ & 68.8 / 76.7 & 0.109 / 0.116 & 61.9 / 65.8 & 0.115 / 0.121 & 24.3 / 25.3 & 0.106 / 0.111\\
    $0.4$ & 64.4 / 72.0 & 0.091 / 0.101 & 49.9 / 61.9 & 0.095 / 0.107 & 20.1 / 24.9 & 0.089 / 0.099\\
    $0.6$ & 57.8 / 69.8 & 0.086 / 0.100 & 46.8 / \textbf{62.0} & 0.089 / 0.104 & 18.8 / \textbf{26.0} & 0.082 / 0.098\\
    $0.8$ & 55.6 / \textbf{70.3} & 0.083 / \textbf{0.102} & 45.4 / \textbf{63.0} & 0.085 / \textbf{0.105} & 18.2 / \textbf{27.3} & 0.078 / \textbf{0.100}\\
    $1.0$ & 55.5 / \textbf{70.4} & 0.082 / 0.101 & 45.0 / \textbf{63.5} & 0.084 / 0.105 & 17.9 / \textbf{28.0} & 0.076 / 0.100\\
    \bottomrule
  \end{tabular}
\end{table}

\noindent\textbf{Auxiliary versus direct supervision.} Table~\ref{tab:aux-vs-direct-sparse} sweeps
the dial for the two supervisions under the sparse field. Auxiliary supervision improves both region
metrics monotonically on all three sets; direct output supervision reaches its best region FID at
$\eta=0.6$ on the study set and at $\eta=0.4$ on DIV2K and CLIC, and then gets worse as more rate
goes into the region. The reversal is therefore not specific to the study images.

\noindent\textbf{Outside the region.} Neither supervision moves the background or the whole image
as the dial opens. From $\eta=0$ to $1$ the background rate stays at $0.0226\!\rightarrow\!0.0223$
bpp for (iv) and $0.0236\!\rightarrow\!0.0237$ for (iii), background PSNR changes by at most
$0.08$\,dB and background LPIPS by at most $0.001$, and the two designs stay within $0.03$\,dB and
$0.003$ of each other throughout. Global DISTS improves slightly for both
($0.085\!\rightarrow\!0.081$ and $0.085\!\rightarrow\!0.080$) because the region's gain enters the
whole-image average. What separates the two supervisions is therefore confined to the requested
region.

\noindent\textbf{Large sets.} Figs.~\ref{fig:roi-rd-total-large} and~\ref{fig:roi-rd-inregion-large}
repeat the comparison on DIV2K validation ($100$ images) and CLIC 2020 test ($428$ images), on
both rate axes. The ordering of Table~\ref{tab:roi-designs} and the background behaviour of
Table~\ref{tab:roi-alloc} hold on both sets, and Table~\ref{tab:aux-vs-direct-sparse} tabulates
(iii) and (iv) there.

\begin{figure}[htbp]
  \centering\color{black}
  \begin{subfigure}[b]{\linewidth}
    \centering
    \includegraphics[width=\linewidth]{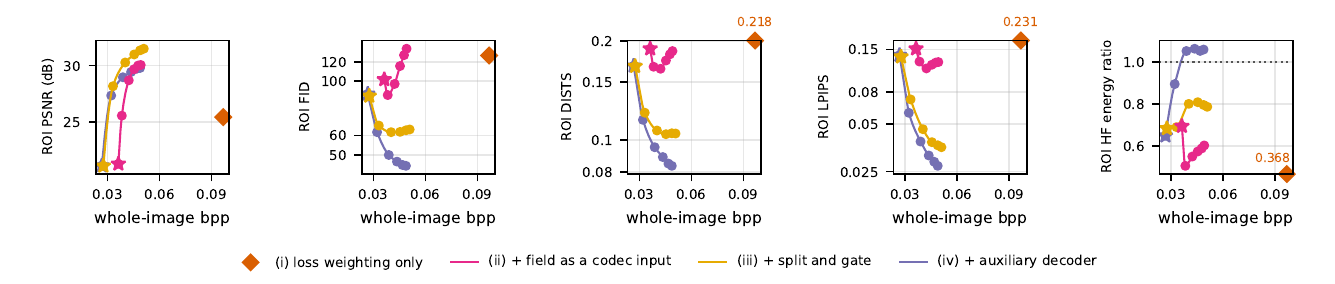}
    \caption{DIV2K validation ($100$ images)}
    \label{fig:roi-rd-total-div2k}
  \end{subfigure}\\[4pt]
  \begin{subfigure}[b]{\linewidth}
    \centering
    \includegraphics[width=\linewidth]{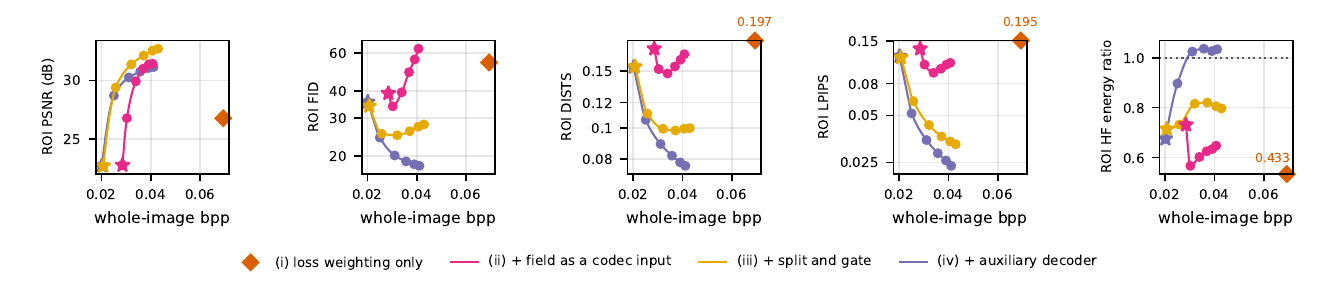}
    \caption{CLIC 2020 test ($428$ images)}
    \label{fig:roi-rd-total-clic}
  \end{subfigure}
  \caption{In-region quality against total rate on the two large sets.}
  \label{fig:roi-rd-total-large}
\end{figure}

\begin{figure}[htbp]
  \centering\color{black}
  \begin{subfigure}[b]{\linewidth}
    \centering
    \includegraphics[width=\linewidth]{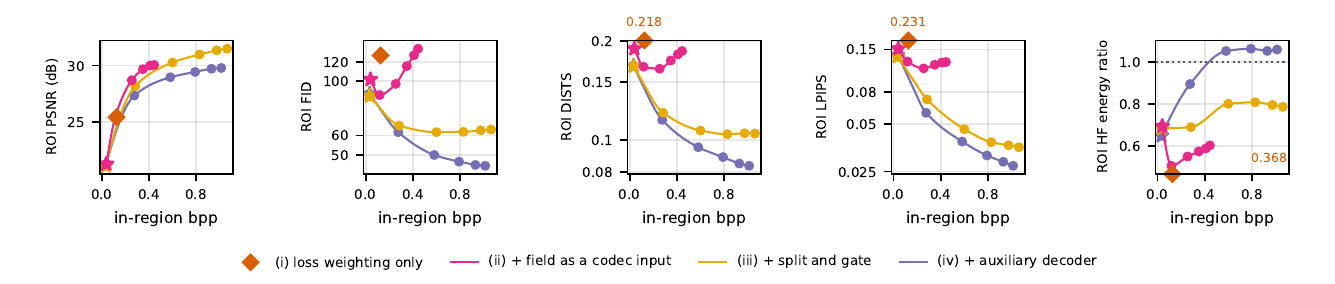}
    \caption{DIV2K validation ($100$ images)}
    \label{fig:roi-rd-inregion-div2k}
  \end{subfigure}\\[4pt]
  \begin{subfigure}[b]{\linewidth}
    \centering
    \includegraphics[width=\linewidth]{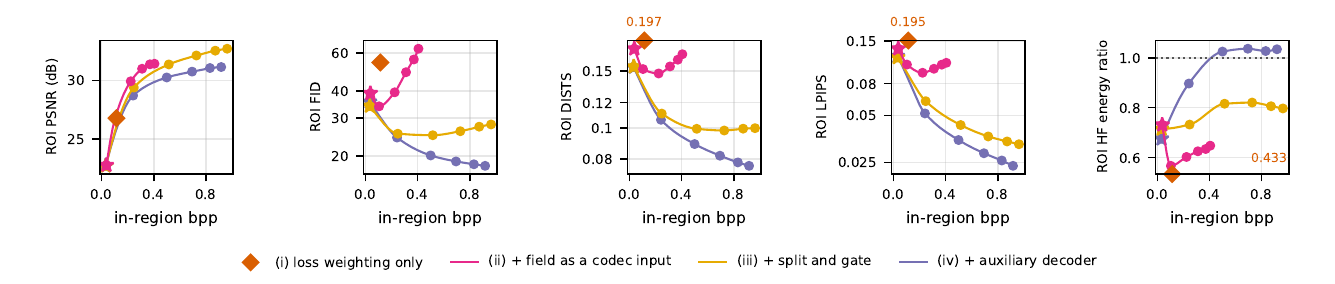}
    \caption{CLIC 2020 test ($428$ images)}
    \label{fig:roi-rd-inregion-clic}
  \end{subfigure}
  \caption{In-region quality against the rate spent inside the region, on the two large sets.}
  \label{fig:roi-rd-inregion-large}
\end{figure}
\endgroup

\section{\texorpdfstring{\rev{Comparison with a Public ROI Codec}}{Comparison with a Public ROI Codec}}
\label{app:croi}
\begingroup\color{black}

\noindent\textbf{Setup.} C-ROI~\citep{jin2025croi} is the one publicly available region-adaptive
codec whose rate range overlaps ours. It is trained with MSE and a rate term and takes a binary ROI
mask, so we give it the same region \flare{} used and compare at the same number of bits
\emph{inside} that region. For each study image and each of \flare{}'s five operating points, the
region is the active cells of that point's field, and \flare{}'s in-region rate is its likelihood
bits at those cells over the region's pixels. C-ROI's five released checkpoints give a ladder of
in-region rates on the same image and mask, and we log-interpolate it to \flare{}'s rate. Of the
$200$ (image, operating point) pairs, the $66$ whose rate the ladder brackets are reported; the
rest would require extrapolating C-ROI and are dropped. This comparison runs over all five
operating points, rather than the single one of Appendix~\ref{app:roi-designs}, because that is
what it takes to overlap C-ROI's range. The model compared here is the released \flare{}, not the
designs of Appendix~\ref{app:roi-designs}.

\noindent\textbf{Measurement.} The region metrics in Table~\ref{tab:croi} are computed on a
reconstruction composited with the source outside the region, so that neither codec's background
enters them, and the region is the field's active cells. Both differ from the $128$-pixel block
crop of Appendix~\ref{app:roi-designs}, so the numbers are not comparable between the two
appendices. High-frequency energy is measured over the bounding boxes of the active components.

\begin{table}[htbp]
  \centering\scriptsize\color{black}
  \setlength{\tabcolsep}{4pt}
  \caption{\flare{} and C-ROI at the same number of bits inside the same region ($40$ study
  images; pairs are (image, operating point) combinations whose rate C-ROI's checkpoint ladder
  brackets). HF is the region's high-frequency energy relative to the source.}
  \label{tab:croi}
  \begin{tabular}{lccccccccc}
    \toprule
    & & In-region & \multicolumn{2}{c}{Region PSNR} & \multicolumn{2}{c}{Region LPIPS}
      & \multicolumn{2}{c}{Region DISTS} & \\
    \cmidrule(lr){4-5}\cmidrule(lr){6-7}\cmidrule(lr){8-9}
    Operating point & Pairs & bpp & \flare{} & C-ROI & \flare{} & C-ROI & \flare{} & C-ROI
      & \flare{} / C-ROI HF\\
    \midrule
    $\lambda_{\mathrm{rate}}=32$ & 13 & 0.263 & 24.10 & 30.64 & 0.120 & 0.163 & 0.092 & 0.119 & 0.99 / 0.74\\
    $\lambda_{\mathrm{rate}}=16$ & 7  & 0.157 & 27.64 & 31.39 & 0.065 & 0.214 & 0.080 & 0.153 & 0.90 / 0.61\\
    $\lambda_{\mathrm{rate}}=8$  & 6  & 0.164 & 28.74 & 31.54 & 0.055 & 0.204 & 0.065 & 0.139 & 0.90 / 0.64\\
    $\lambda_{\mathrm{rate}}=4$  & 11 & 0.249 & 28.69 & 30.87 & 0.044 & 0.156 & 0.067 & 0.140 & 0.90 / 0.70\\
    $\lambda_{\mathrm{rate}}=2$  & 29 & 0.394 & 26.96 & 29.44 & 0.045 & 0.109 & 0.060 & 0.114 & 0.93 / 0.79\\
    \midrule
    All & 66 & 0.298 & 26.92 & \textbf{30.31} & \textbf{0.063} & 0.147 & \textbf{0.070} & 0.126 & \textbf{0.93} / 0.73\\
    \bottomrule
  \end{tabular}
\end{table}

\noindent\textbf{Result.} At the same in-region rate C-ROI is $3.4$\,dB higher in region PSNR and
behind on every perceptual measure of the same region (Table~\ref{tab:croi}): region LPIPS $0.147$
against $0.063$, region DISTS $0.126$ against $0.070$, and high-frequency energy $0.73$ of the
source against $0.93$. The split is consistent across pairs: C-ROI wins region PSNR on $66$ of
$66$, and region LPIPS, DISTS and high-frequency energy on $6$, $5$ and $3$ of them, all but one at
the lowest-rate operating point. This is the behaviour the ladder of
Appendix~\ref{app:roi-designs} shows for designs supervised on squared error alone, now in a codec
we did not train.

\begin{figure}[htbp]
  \centering\color{black}
  \includegraphics[width=\linewidth]{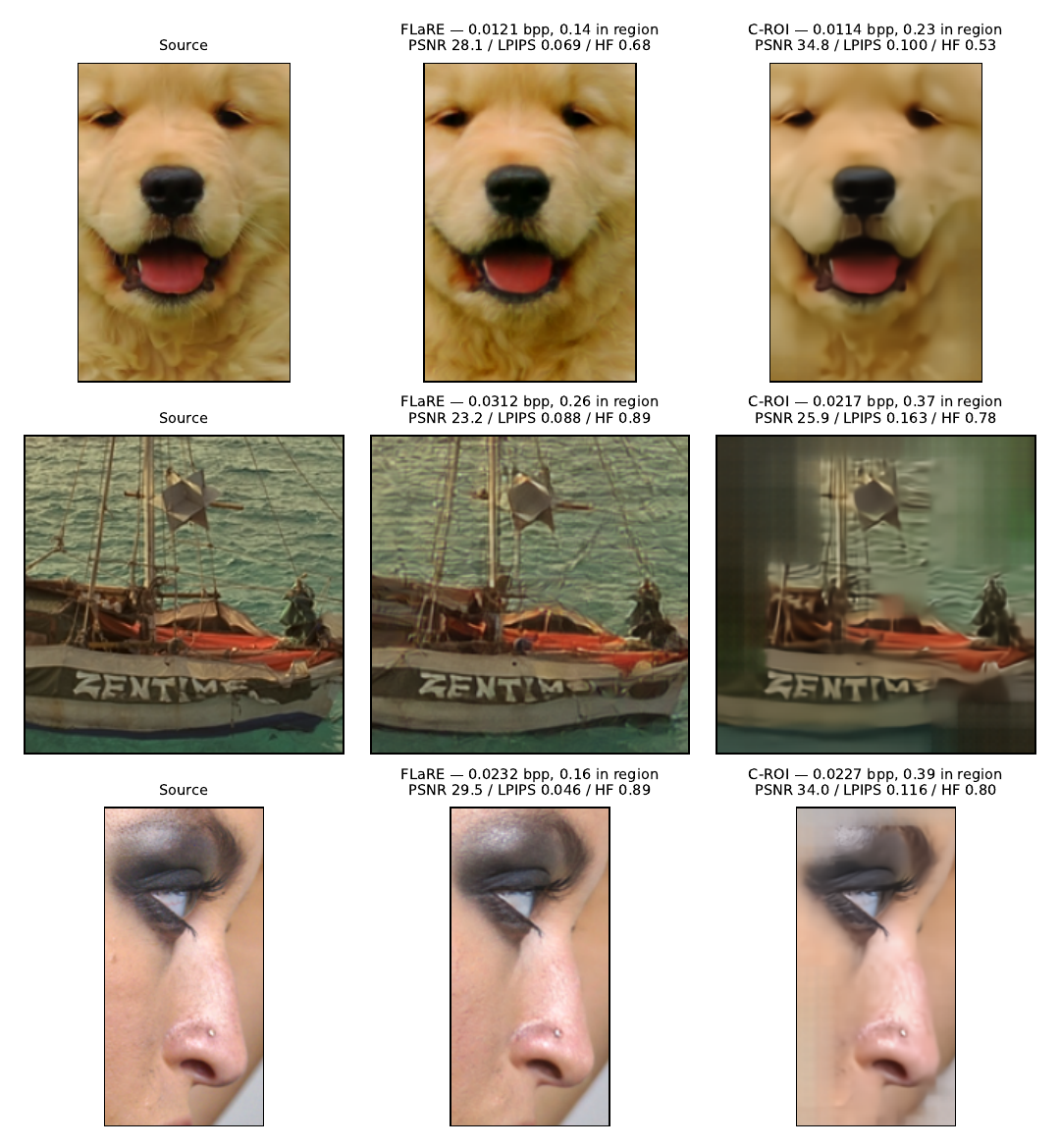}
  \caption{\flare{} and C-ROI at matched total payload rate, cropped to the box that encloses the region,
  so the crop also holds pixels outside it. Per panel: total bpp, bits per region pixel, and the
  region's PSNR / LPIPS / high-frequency energy.}
  \label{fig:croi-panel}
\end{figure}

\noindent\textbf{Background at equal total payload rate.} Matching the \emph{total payload} rate instead puts
C-ROI's remaining bits under pressure: its background falls to $13.1$ and $14.5$\,dB PSNR with
LPIPS $0.88$ and $0.79$ at the two study points, against $20.4$ and $23.4$\,dB and $0.25$ and
$0.15$ for \flare{}, whose background stays within $+0.01$ to $+0.04$ LPIPS of its own zero-excess
floor. An MSE codec with no realism objective has nothing to fall back on once its background
budget is spent.
\endgroup

\end{document}